%% file: KbarN_JuBo2026.tex
\documentclass[aps,prd,10pt,tightenlines,notitlepage,showpacs,nofootinbib,superscriptaddress,twocolumn,eqsecnum,raggedbottom,preprintnumbers,longbibliography]{revtex4-2}
\usepackage{bbm}
\usepackage{lmodern}
\usepackage{amsmath}
\usepackage{graphicx}
\usepackage{epsfig}
\usepackage{amssymb}
\usepackage{amsfonts}
\usepackage{dsfont}
\usepackage{mathtools}
\usepackage{mathrsfs}
\usepackage{rotating}
\usepackage{bigstrut}
\usepackage{morefloats}
\usepackage{multirow}
\usepackage{longtable}
\usepackage{dcolumn}
\usepackage{placeins}
\usepackage[normalem]{ulem}
\usepackage[dvipsnames]{xcolor}
\usepackage[utf8]{inputenc}
\usepackage{nicefrac} 
\usepackage{tabularx}
\usepackage[table]{xcolor}   
\usepackage{bigstrut} 
\usepackage{slashed}
\usepackage{hyperref}
\hypersetup{
	colorlinks	=true,
	urlcolor	=blue,
	linkcolor	=blue,
	citecolor	=blue,
	pdftitle	={},
	pdfauthor	={D.~R\"onchen, U.-G.~Mei{\ss}ner, M.~Mai, S. Rawat},
	pdfsubject	={KbarN}
	}
\allowdisplaybreaks[1]

\graphicspath{{figures/}{plots/}}
\newcommand{\be}{\begin{equation}}
\newcommand{\ee}{\end{equation}}
\newcommand{\ba}{\begin{eqnarray}}
\newcommand{\ea}{\end{eqnarray}}
\newcommand{\non}{\nonumber \\}
\newcommand{\po}{{\rm P}}
\newcommand{\npo}{{\rm NP}}

\renewcommand{\Re}{{\rm Re}}
\renewcommand{\Im}{{\rm Im}}
\newcommand{\MeV}{{\rm MeV}}

\newcommand{\gaf}{\gamma^{5}}

\begin{document}

\preprint{}

\title{Extension of the Jülich-Bonn dynamical coupled-channel approach to strangeness $S=-1$ reactions with a focus on the hyperon spectrum}

\author{D.~R\"onchen}
\email{d.roenchen@fz-juelich.de}
\affiliation{Institute for Advanced Simulation (IAS-4) and Cluster of Excellence ``Color meets Flavor'', Forschungszentrum J\"ulich, 
52425 J\"ulich, Germany}

\author{M.~Mai}
\affiliation{
Institut für Theoretische Physik, Justus-Liebig-Universität Gießen, 35392 Gießen, Germany}
\affiliation{
GSI Helmholtzzentrum für Schwerionenforschung GmbH, Planckstraße 1, 64291 Darmstadt, Germany}
\affiliation{The George Washington University, Washington, DC 20052, USA}

\author{Ulf-G.~Mei{\ss}ner}
\affiliation{Helmholtz-Institut f\"ur Strahlen- und Kernphysik (Theorie), Bethe Center for Theoretical Physics and Cluster of Excellence ``Color meets Flavor'',  Universit\"at Bonn, 53115 Bonn, Germany}

\author{S.~Rawat}
\affiliation{Lamarr Institute for Machine Learning and Artificial Intelligence, 
Universit\"at Bonn, 53115 Bonn, Germany}

\begin{abstract}
The J\"ulich-Bonn dynamical coupled-channel approach is extended to the strangeness $S=-1$ sector using SU(3) symmetry to connect to the Jülich-Bonn $\pi N$ model. The three channels $\bar K N$, $\pi\Lambda$ and $\pi\Sigma$ are analyzed simultaneously in a combined fit of $K^-p$ induced data from $\bar KN$ threshold up to a center-of-mass energy of $W=2$~GeV. In addition, updated values for threshold parameters from a kaonic hydrogen measurement are considered. The hyperon spectrum of $\Lambda^*$ and $\Sigma^*$ resonances, including the two-pole structure related to the $\Lambda(1405)$, is determined.
\end{abstract}

\pacs{
{11.80.Gw}, 
{13.75.Gx}. 
}

\maketitle

\section{Introduction}

In the field of non-strange light baryon spectroscopy a large experimental program of photon-induced reactions~\cite{Thiel:2022xtb} at different facilities around the world has significantly enhanced our knowledge of the spectrum in the last decades. New states like the $N(1900)3/2^+$ have been observed, for others the properties could be determined to a higher accuracy. Although the picture is certainly not established to full extent, especially in case of states at higher energies and with higher spin, the large experimental data base that includes high-quality data for many different polarization observables, offers analysis groups a solid foundation to extract the spectrum of excited states. In recent years, also a large amount of electroproduction data became available. Here, the interaction of a virtual photon with a nucleon target offers the possibility to access the $Q^2$ dependence of the amplitude, which is expected to provide a connection between the energy regime where the quarks are confined in hadrons and perturbative QCD~\cite{Ramalho:2023hqd,Burkert:2017djo}. The quantities of interest in that regard are the baryon transition form factors, which may shed light on the inner nature of a certain resonance. However, high-quality data alone are not sufficient to answer those questions. Well-defined transition form factors at the pole with realistic uncertainties instead of a Breit-Wigner parameterization are essential, as was recently noted in case of the Roper resonance $N(1440)1/2^+$~\cite{Wang:2024byt,Hanhart:2026hdi}.

The hyperon spectrum is still far from such an in-depth analyses of specific states. One exception is the low-energy regime with the two $J^P=1/2^-$ poles $\Lambda(1405)$ and $\Lambda(1380)$, for recent reviews see Refs.~\cite{Mai:2020ltx, Meissner:2020khl, Hyodo:2020czb}. This renowned two-pole structure~\cite{Meissner:2020khl} of two resonances in the same partial wave relatively close to each other has been the focus of many studies over the years, especially using unitarized chiral perturbation theory approaches (UCHPT)~\cite{Oller:2000fj, Doring:2010rd, Jido:2003cb, Hyodo:2011ur, Mai:2012dt, Ikeda:2012au, Feijoo:2018den, Mai:2020ltx, Bruns:2021krp, Lu:2022hwm, Sadasivan:2018jig, Sadasivan:2022srs}, for a review and connection to other formalisms see Ref.~\cite{Mai:2020ltx}. Note that Refs.~\cite{Doring:2010rd,Feijoo:2018den,Sadasivan:2022srs} also consider the $\Lambda(1670)$ and
Ref.~\cite{Sadasivan:2022srs}  studies the $\Sigma(1385)3/2^+$ resonance.  In contrast, the main task with regard to the complete spectrum remains the identification of significant states and the determination of their properties.  Much less three- or four-star states are listed by the Particle Data Group for the $\Lambda^*$'s and $\Sigma^*$'s compared to the nucleon resonances~\cite{ParticleDataGroup:2026mpi}. The ``missing resonance problem", that contrasts observed and predicted states, is even more severe than in the non-strange case~\cite{Loring:2001ky}.

More recently, studies employing Lattice QCD with pion masses close to the physical value to determine the hyperon spectrum have begun to emerge~\cite{BaryonScatteringBaSc:2023zvt, BaryonScatteringBaSc:2023ori, Sucunza:2026ifd}, concentrating mostly on the low-lying states. In particular, further lattice QCD studies also start to provide new insights into the structure of hyperons~\cite{Hall:2014gqa, Liu:2023xvy, BaryonScatteringBaSc:2023zvt, BaryonScatteringBaSc:2023ori, Sucunza:2026ifd}. Finite-volume spectra~\cite{BaryonScatteringBaSc:2023zvt, BaryonScatteringBaSc:2023ori, Sucunza:2026ifd} directly support the two-pole structure of the $\Lambda(1405)$. See also Refs.~\cite{Guo:2023wes, Ren:2024frr, Zhuang:2024udv, Pittler:2025upn} for further analyses of these lattice data.

See also Ref.~\cite{Conde-Correa:2026ydx} for a recent quark model calculation of some $\Lambda^*$ and $\Sigma^*$ states where only one $\Lambda(1405)$ pole is found.

The currently available experimental data in the strangeness $S=-1$ sector impede 
an accurate and unambiguous extraction of the spectrum. The role of $\pi N$ scattering for the $N^*$ and $\Delta^*$ spectrum is assumed by $\bar K N$ scattering for the $\Lambda^*$ and $\Sigma^*$ spectrum. Those kaon-induced data predominantly date back several decades and are partially inconsistent~\cite{Pittler:2025upn}. Moreover, they do not allow to investigate the lower-lying states like the $\Lambda(1405)$ directly, since they are sub-threshold with respect to the $\bar K N$ channel. In contrast to nucleon resonances, hyperon resonances cannot be produced in the photoproduction of a two-body meson-baryon final-state off a nucleon target. However, the photon-induced production of  two-mesons plus one baryon as, e.g., $\gamma p\to K^+\pi\Sigma$ and $\gamma p\to K^+ K^-p$ allows to access intermediate $\Lambda^*$ and $\Sigma^*$  states which subsequently decay to $\pi\Sigma$ or $K^-p$. One advantage of the three-body final state is that the additional kaon takes away momentum and, thus, provides experimental information on the energy regime below $\bar K N$ threshold. Modern photoproduction data are available, e.g., from CLAS at Jefferson Lab~\cite{moriya2013,moriya2013a,CLAS:2014tbc} or the BGOOD experiment in Bonn~\cite{BGOOD:2021sog} and have been analyzed e.g. in  UCHPT frameworks~\cite{mai2015,bruns2022,roca2013,roca2013a} but also in the more phenomenological model of the Bonn-Gatchina group~\cite{anisovich2021}. More photon-induced data are expected in the future, e.g. from the newly planned experiment INSIGHT@ELSA in Bonn, which will ideally provide also polarization data. The latter are extremely important for extracting resonance properties unambiguously. As stated in Ref.~\cite{anisovich2021} this is not possible based on the currently available photoproduction data for the full spectrum of hyperon resonances.
Another source of information for the sub-threshold states or even higher states are invariant mass spectra as measured recently by the J-PARC E31 collaboration~\cite{J-PARCE31:2022plu} in $K^-$-induced reactions on the deuteron or from $J/\Psi$ or $\Lambda_c$ decays by  BESII~\cite{BESIII:2023syz,BESIII:2026glf} and Belle~\cite{Belle:2022ywa}, respectively. Similarly, there are also (proposed) experiments at FAIR~\cite{Siebenson:2013rpa,HADES:2012csk,Wladyszewska:2026dwq, Messchendorp:2025men}.

Still, with regard to establishing the full resonance spectrum over the whole energy range, the two-body $\bar K N$ scattering data remain the most valuable source of information and are indispensable for a solid foundation as they provide a direct access to the intermediate resonance state without being afflicted by complex three-body dynamics. 
In the future, the K-Long facility at Jefferson Laboratory (JLab)~\cite{KLF:2020gai} will add to this data base.

Older~\cite{Armenteros:1969lza,Hemingway:1975uy,baillon1975,gopal1977} partial-wave analyses in terms of Breit-Wigner amplitudes, but also more recent purely phenomenological ones~\cite{zhang2013,zhang2013a,fernandez-ramirez2016,matveev2019,sarantsev2019} or field-theoretical studies~\cite{Keil:2000wr,Luo:2026yro} of the spectrum of $\Lambda^*$ and $\Sigma^*$ resonances are available. Owing to the difficult data situation, they yield partially very different results, although they are based on essentially the same experimental information. Models that go beyond a pure parameterization of the data in terms of partial-wave amplitudes by including theory constraints more rigorously can be of advantage in this situation. Especially well suited for this task are so-called dynamical coupled-channel (DCC) approaches~\cite{doring2026}. Those frameworks include constraints from unitarity and analyticity and are based on a dynamical scattering equation involving explicit momentum integration, preferably taking into account off-shell momenta. One example with application to the hyperon spectrum  is the DCC analysis of the ANL/Osaka group~\cite{Kamano:2014zba, Kamano:2015hxa, Kamano:2016djv}, which has also been extensively applied to the nucleon resonance sector~\cite{kamano2019}. 

In the present study we extend another DCC approach, the Jülich-Bonn (JüBo) model~\cite{Ronchen:2012eg}, to the strangeness $S=-1$ sector and analyze the available kaon-induced scattering data for the coupled-channel system $\bar K N$, $\pi\Lambda$, $\pi\Sigma$. The model is well-established and has been applied to the study of the $N^*$ and $\Delta^*$ spectrum in a number of studies, Ref.~\cite{Schneider:2025ndq} being the most recent photoproduction analysis.

\section{Theoretical formalism}

The $\bar KN$ system was already studied within a very early version of the Jülich meson-exchange model~\cite{Mueller-Groeling:1990uxr}. The main focus of this analysis was the energy range close to threshold and it aimed at describing the $\bar KN$ interaction analogous to the $KN$ interaction~\cite{Buettgen:1990yw}, relating the two systems by $G$-parity. Based on an effective Lagrangian it followed the methods of the Bonn potential for nucleon-nucleon scattering \cite{machleidt1987} to derive an interaction formulated in time-ordered perturbation theory (TOPT) which was iterated in a coupled-channel scattering equation. Special attention was given to including also fourth-oder contributions (``box diagrams") and Coulomb corrections in the one-photon exchange approximation. Being restricted to the threshold region, no explicit resonance diagrams were considered in the data description. Only an explicit $\Lambda(1670)$ state was tested and ruled not to be in conflict with the model's other findings. Also the sub-threshold $\Lambda(1405)$ was analyzed in detail, however, without extending the amplitude to complex energies and higher Riemann sheets and performing a pole analysis. This was carried out later in Ref.~\cite{Haidenbauer:2010ch} where it was found that the early $\bar KN$ model of Ref.~\cite{Mueller-Groeling:1990uxr} indeed featured  two $\Lambda(1405)$  poles.

The focus of the current work differs from Ref.~\cite{Mueller-Groeling:1990uxr}. We aim in particular at extracting the full spectrum of $\Lambda^*$ and $\Sigma^*$ states up to $W\sim 2$~GeV. We therefore do not attempt to extend the model of Ref.~\cite{Mueller-Groeling:1990uxr} but adapt the Jülich-Bonn model for $\pi N$ scattering~\cite{Ronchen:2012eg} to the strangeness $S=-1$ sector using SU(3) symmetry. Note, however, that the two models~\cite{Mueller-Groeling:1990uxr,Ronchen:2012eg} are based on the same foundations. While box diagrams and Coulomb corrections are neglected in the present analysis, we include all one-meson and one-baryon exchanges present in Ref.~\cite{Mueller-Groeling:1990uxr} and some that go beyond. Certain improvements as, e.g., a derivative coupling for pseudoscalar mesons in the Lagrangian are implemented.  Moreover we explicitly include $s$-channel resonance diagrams to account for excited hyperon states that are expected to play a dominant role in the extended energy range. While the Jülich-Bonn model cannot match the theoretical rigorousness of UCHPT calculations for low energies, our field-theoretical approach still respects constraints from chiral symmetry and allows to extrapolate below threshold to investigate the $\Lambda(1405)$ pole structure, and at the same time it covers a fairly large energy region including numerous resonances.

In the following we describe the construction of the scattering matrix $T_{\mu\nu}$, which is identical to the method applied in the Jülich-Bonn model for $\pi N$ scattering of Refs.~\cite{Ronchen:2012eg,Ronchen:2015vfa}. Technical details of the most recent version of the $\pi N$ model can also be found in the supplementary materiel of Ref.~\cite{Wang:2022osj} including details of the derivation of the interaction in TOPT.

\subsection{The coupled-channel scattering matrix}
\label{sec:scatmat}

The basic equation to describe the scattering process is a coupled-channel matrix equation of Lippmann-Schwinger type, which therefore respects unitarity. It includes an integration over off-shell momenta $p$ and iterates a pseudopotential $V$ formulated in TOPT. The scattering equation is solved in isospin and partial-wave basis and reads
\begin{eqnarray}
&&T_{\mu\nu}(q,p',W)=V_{\mu\nu}(q,p',W)\label{eq:LS}\\  
&&+\sum_{\kappa}\int\limits_0^\infty dp\,p^2\,V_{\mu\kappa}(q,p,W)G^{}_\kappa(p,W)\,T_{\kappa\nu}(p,p',W)\,, \nonumber
\end{eqnarray}
where the explicit references to isospin $I$ and partial-wave indices $L$ (orbital angular momentum) and $S$ (spin) have been neglected for convenience.  In Eq.~(\ref{eq:LS}) $\nu$, $\mu$ and $\kappa$ are channel indices and denote the incoming, outgoing and intermediate meson-baryon pairs, respectively. In the current study the channel space is restricted to $\bar KN$, $\pi\Lambda$ and $\pi\Sigma$, ignoring the effects of heavier $\eta \Lambda$, $\eta\Sigma$ and $K\Xi$ states.
Furthermore, $p'$, $q$ and $p$ are the moduli of the incoming, outgoing and intermediate three-momenta which may be on- or off-shell, while $W$ denotes the scattering energy in the center-of-mass system. The two-body propagator $G_{\kappa}$ is given by
\be
G_\kappa(p,W)=\frac{1}{W-E_a(p)-E_b(p)+i\epsilon}\,,
\label{eq:G}
\ee
with the two-body energies of the intermediate particles $a$ and $b$ in channel $\kappa$ given by $E_{a,b}=\sqrt{m_{a,b}^2+p^2}$.

As in many other approaches, the JüBo framework employs a so-called two-potential formalism. Here, one decomposes the scattering amplitude $T_{\mu\nu}$ into a pole part $T^\po_{\mu\nu}$  and non-pole part $T^\npo_{\mu\nu}$. The latter consists of a sum of $t$- and $u$-channel diagrams that represent the exchanges of known mesons and baryons building on the ideas of the Bonn potential~\cite{machleidt1987}. The former, $T^\po$, on the other hand, comprises a number of $s$-channel diagrams that induce poles in the complex energy plane on the unphysical Riemann sheet of $T_{\mu\nu}$ and are referred to as ``genuine" or ``bare" resonance diagrams. 
In contrast, the non-pole part is often referred to as ``background". This labeling is, however, misleading since the dynamical generation of poles induced by the interplay of certain $t$- and $u$-channel diagrams in the unitarized scattering equation is also possible~\cite{Doring:2009yv,Doring:2009bi}. In the $\pi N$ JüBo model this scenario is realized, e.g., in case of the Roper resonance $N(1440)1/2^+$~\cite{Schutz:1998jx,Krehl:1999km}, which is dynamically generated by the correlated $2\pi$ exchange with $\rho$ quantum numbers and strongly influenced by the $\sigma N$ channel~\cite{Ronchen:2012eg}. 
Therefore, the poles that constitute the baryon resonance spectrum have to be extracted from the full $T$-matrix.
For the embedding of the  $\sigma N$ channel in the full 3-body formalism see Ref.~\cite{Wu:2026xqj}. 

Nevertheless, the decomposition into pole and non-pole part is useful for technical reasons as $T^\po$ can be evaluated from $T^\npo$ by defining the following dressed resonance vertex functions $\Gamma_{\mu}$ and the resonance self-energy $\Sigma$~\cite{Ronchen:2015vfa}:
\begin{eqnarray}
\Gamma_{\mu;i}^c	&=&\gamma^c_{\mu;i}+\sum_\nu  \gamma^c_{\nu;i}\,G_\nu\,T_{\nu\mu}^\npo \ , \non
\Gamma_{\mu;i}^a	&=&\gamma^a_{\mu;i}+\sum_\nu  T_{\mu\nu}^\npo\,G_\nu\,\gamma^a_{\nu;i} \ , \non
\Sigma_{ij}		&=&\sum_\mu  \gamma^c_{\mu;i}\,G_\mu\,\Gamma^a_{j;\mu} \,,
\label{eq:dres_ver}
\end{eqnarray}
where the two-body propagator $G_\mu$ is the same as in Eq.~(\ref{eq:LS}, \ref{eq:G}). The upper indices $c$ and $a$ denote a creation or annihilation vertex and the lower indices $i$ and $j$ specify the resonance state in the case  that more than one genuine $s$-channel diagram is included in a given partial wave. Explicit expressions for the bare vertex functions $\gamma^{a,c}_{\mu}$ are given in Appendix~\ref{app:resvertex}. 
In the current form of the model we allow a maximum of two bare resonances per partial wave plus one phenomenological contact term~\cite{Ronchen:2015vfa}, which accounts for physics beyond the explicit parameterization in terms of $s$-, $t$- and $u$-channel exchange processes.  
While this contact term does not necessarily induce a pole and might thus be classified as a background contribution, the corresponding vertex functions are technically very similar to the resonance vertices to ensure the correct threshold behavior~\cite{Ronchen:2015vfa} and are therefore treated on the same footing. The pole part of the $T$-matrix in this (formally) three resonance case is then constructed as
\be
T^{\po}_{\mu\nu}=\Gamma^a_{\mu;i}\, D_{ij} \, \Gamma^c_{\nu;j}\,,
\label{eq:tpo}
\ee
where the $\Gamma^{a,c}_\mu$ are three-dimensional vectors with entries consisting of the dressed resonance ($i=1,2$) and contact term ($i=3$) vertex functions from Eq.~(\ref{eq:dres_ver}):
\begin{eqnarray}
\Gamma^a_\mu=(\Gamma^a_{\mu;1},\Gamma^a_{\mu;2},\Gamma^a_{\mu;3})\,, \quad
\Gamma^c_\mu=\left(
    \begin{matrix}
        \Gamma^c_{\mu;1}\\\Gamma^c_{\mu;2}\\\Gamma^c_{\mu;3}
    \end{matrix}
\right)\,.
\end{eqnarray}

\begin{table*}[t]
\caption{Angular momentum structure of the coupled channels up to total angular momentum $J=7/2$. The partial waves are conventionally denoted as $L_{I\,2J}$ with isospin $I$ and the orbital angular momentum $L$ in spectroscopic notation.}
\renewcommand{\arraystretch}{1.50}
\begin{tabular*}{\textwidth}{@{\extracolsep{\fill}}c|cc|cc|cc|cc|cc|cc|cc|cc}
\hline\hline
	$J^P=$
&\multicolumn{2}{c|}{$\frac{1}{2}^-$} & \multicolumn{2}{c|}{$\frac{1}{2}^+$} & \multicolumn{2}{c|}{$\frac{3}{2}^+$} & \multicolumn{2}{c|}{$\frac{3}{2}^-$} & \multicolumn{2}{c|}{$\frac{5}{2}^-$} & \multicolumn{2}{c|}{$\frac{5}{2}^+$} & \multicolumn{2}{c|}{$\frac{7}{2}^+$} & \multicolumn{2}{c}{$\frac{7}{2}^-$}\\ 
I=  & 0 & 1 & 0 & 1 & 0 & 1 & 0 & 1 & 0 & 1 & 0 & 1 & 0 & 1 & 0 & 1 \\
\hline
$\bar KN$ 			& $S_{01}$ & $S_{11}$ &$P_{01}$	&$P_{11}$ & $P_{03}$ & $P_{13}$ & $D_{03}$ & $D_{13}$ & $D_{05}$ & $D_{15}$ & $F_{05}$ & $F_{15}$ & $F_{07}$ & $F_{17}$ & $G_{07}$ & $G_{17}$					\bigstrut[t]\\
$\pi \Lambda$ 			& -               & $S_{11}$ &-		&$P_{11}$ & -		   & $P_{13}$ &-		& $D_{13}$ & -		     & $D_{15}$	&-	          & $F_{15}$ & -	      & $F_{17}$	& -		   & $G_{17}$		\\
$\pi \Sigma$ 			& $S_{01}$ & $S_{11}$ &$P_{01}$	&$P_{11}$ & $P_{03}$ & $P_{13}$ & $D_{03}$ & $D_{13}$ & $D_{05}$ & $D_{15}$	&$F_{05}$ & $F_{15}$ & $F_{07}$ & $F_{17}$	& $G_{07}$ & $G_{17}$				\bigstrut[b]\\
\hline\hline
\end{tabular*}
\label{tab:couplscheme}
\end{table*}

The resonance propagator is now a $3\times 3$ dimensional matrix of the form
\begin{eqnarray}
D^{-1}=\left(\begin{matrix}
W-m^b_1-\Sigma_{11}\!\!\!\!\!\!\!\!\!&&-\Sigma_{12}&&-\Sigma_{13}\\
-\Sigma_{21}     \!\!\!\!\!\!\!\!\!&&W-m^b_2-\Sigma_{22}&&-\Sigma_{23}\\
-\Sigma_{3 1}\!\!\!\!\!\!\!\!\!&&-\Sigma_{32} &&m_N-\Sigma_{33} 
\end{matrix}
\right)\,. \non 
\label{eq:3resprop}
\end{eqnarray}
where the entry for the contact term to contact term part is chosen as $(m_N-\Sigma_{33})$ with fixed nucleon mass $m_N$ to enable treating those terms technically on the same level as the resonance terms. 
In contrast, the bare masses $m^b_{1,2}$ are free parameters that are fitted to experimental data. In addition, the bare resonance vertex functions $\gamma^{a,c}_\mu$ (c.f. App.~\ref{app:resvertex}) contain bare coupling constants $f_b$ which are also fitted to the data. The advantage of the two-potential formalism is of practical nature allowing one to re-use the (computationally expensive) non-pole part if only the pole part parameters are varied.  Additionally, a matrix inversion, which is required for  $T^\npo$ as explained below, is not necessary.

In analogy to the nucleon $N(938)$,  the $\Lambda(1116)$ and $\Sigma(1193)$ ground states are included as bare $s$-channel states in the $P_{01}$ and $P_{11}$ partial waves, respectively, with their bare masses and couplings normalized so that the dressed quantities (pole position and residue) acquire the physically known values. We follow the same procedure as for the nucleon described in Sec.~2.2. of Ref.~\cite{Ronchen:2012eg} and in the Appendix of Ref.~\cite{Ronchen:2015vfa} for the case of two bare $s$-channel diagrams plus one phenomenological contact term. We use a physical $\Lambda$ ($\Sigma$) mass of 1115.683~MeV (1192.5~MeV)~\cite{ParticleDataGroup:2026mpi}. For simplicity, the $\Lambda$ pole is only allowed to couple to the $\pi\Sigma$ channel and the $\Sigma$ pole only to the $\pi\Lambda$ channel. The physical coupling constant for both ground states is related to the $\pi NN$ coupling of Ref.~\cite{Baru:2011bw} via SU(3) symmetry: $g_{\Lambda\Sigma\pi}=(2/\sqrt{3})\,g_{\pi NN}(1-\alpha_{\pi NN})$, with $\alpha_{\pi NN}=0.4$~\cite{Janssen:1996kx}.


In the meson exchange picture, the non-pole part $T^\npo$ of the scattering amplitude consists of $t$- and $u$-channel exchanges of known meson and baryons. Those diagrams form the non-pole potential $V^\npo$ which is untitarized in Eq.~(\ref{eq:LS}), i.e.,
\be
T^\npo_{\mu\nu}=V^\npo_{\mu\nu} + \sum_{\kappa}V^\npo_{\mu\kappa}G^{}_\kappa\,T^\npo_{\kappa\nu}\ .
\label{eq:tnpo}
\ee
Here, the momentum integral and explicit dependence on kinematic variables have been omitted to facilitate readability.

As in the $\pi N$ JüBo model, $V^\npo$ is constructed from interaction terms of an effective Lagrangian that respects constrains from chiral symmetry. In the present study, we use the same potentials as in the $\pi N$ JüBo model~\cite{Ronchen:2012eg,Wang:2022osj} and apply SU(3) flavor symmetry to relate the processes that are present in the $\bar KN$, $\pi\Lambda$, $\pi\Sigma$ system to the ones of the $\pi N$, $K\Lambda$, $K\Sigma$ system. The coupling constants at the different vertices are in general not free parameters of the model but fixed by SU(3) symmetry. Each vertex is accompanied by a phenomenological, momentum dependent form factor to account for the finite size of the hadrons and to ensure a sufficiently fast convergence of the momentum integral in Eq.~(\ref{eq:tnpo}). Those form factors include free parameters (cut-offs). 
Explicit expressions for the potential $V^\npo$ and the form factors together with a list of which meson and baryon exchange processes are considered in the present study are provided in Appendix~\ref{app:expot}.  Eq.~(\ref{eq:tnpo}) is inverted using the Haftel-Tabakin matrix inversion scheme~\cite{Haftel:1970zz}. The final amplitudes $T^\npo$ are transformed to the partial-wave $JLS$ basis used in the scattering equation~(\ref{eq:LS}) following standard projection techniques as in  Refs.~\cite{Krehl:1999km,gasparyan2003}. 

The $T$-matrix  is related to  the dimensionless partial-wave amplitude $\tau$  by a phase factor $\rho_\mu$:
\be
\tau_{\mu\nu}=-\pi\sqrt{\rho_\mu\,\rho_\nu}\,T_{\mu\nu},\quad\rho_{\mu}=\frac{k_{\mu}\,E_{\mu}\,\omega_{\mu}}{W}\,,
\label{eq:tau}
\ee
where $k_{\mu}\,(E_{\mu},\omega_{\mu})$ is the on-shell three-momentum (baryon energy, meson energy) of the initial or final meson-baryon state $\mu$.
To determine the resonance spectrum in terms of poles on the unphysical Riemann sheets, the amplitude it analytically continued using the 
formalism of Ref.~\cite{Doring:2009yv}. 


\section{Data base and numerical details}

\subsection{Data base}
\label{sec:data}

In the present analysis we consider almost all available scattering data for the reactions $K^-p\to K^-p$, $K^0 n$, $\pi^0\Lambda$, $\pi^-\Sigma^+$, $\pi^0\Sigma^0$, and $\pi^+\Sigma^-$ in the energy range from $\bar KN$ threshold to $W=$2~GeV. 
An overview of the data  is given in Tab.~\ref{tab:datarefs}. 
This data base consists predominantly of differential and total cross sections data. Some measurements on the recoil polarization $P$ are available, but not for all channels.  Unfortunately, no data on the spin rotation parameter $\beta$ exist at all. A complete experiment, i.e. a data set that would, from a mathematical point of view, allow an unambiguous determination of the amplitude comprises data on $d\sigma/d\Omega$, $P$ and $\beta$, measured to adequate accuracy. This makes the task of extracting partial waves and, subsequently the spectrum of resonance poles, from the current data base challenging. It is, e.g, very unfortunate that no polarization data for the $\bar K^0n$ final state are available, which are important to disentangle the isospin content in the $\bar K N$ channel. The same applies to the $\pi^+\Sigma^-$ final state in the $\pi\Sigma$ channel. 

Although total cross section data are, in general, not independent measurements but calculated from the differential cross sections, we include the data in the fit because they provide important constraints  at low energies close to the $\bar KN$ threshold, where no differential data is available. This applies especially to the $\pi \Lambda$ and $\pi\Sigma$ channels, where the first data sets for differential cross section are 100~MeV above the corresponding thresholds. Here we also consider the recent total cross sections measurements of the KLOE experiment~\cite{piscicchia2023}. In case of the $P$ data in the reaction $K^-p\to\pi^0\Sigma^0$, we follow the observation of the ANL/Osaka group~\cite{Kamano:2014zba} and  included the data by Prakhov et al.~\cite{Prakhov:2008dc}, but not the data of Manweiler et al.~\cite{Manweiler:2008zz} because the two data sets are inconsistent. Data on $P\times d\sigma/d\Omega$ are also included, see Ref.~\cite{armenteros1970}.

Due to inconsistent data, large discrepancies in the available numbers and likely underestimated uncertainties, we apply individual weights to the different data sets in the fitting procedure, as it is common practice in light baryon spectroscopy.

In addition to the kaon-induced scattering data we also include the recently updated values for the kaonic hydrogen energy shift and width by the SIDDHARTA Collaboration~\cite{Bazzi:2026zmc}, which we relate to the $\bar K N$ scattering length at threshold via the formula given in Ref.~\cite{Meissner:2004jr}.

\begin{table} 
\caption{Data references and number of data points included in the fit.}
\label{tab:datarefs}
\begin{center}
\renewcommand{\arraystretch}{1.4}
\begin{tabular*}{\linewidth}{l|l@{\extracolsep{\fill}}} 
\hline\hline
$K^-p\to$ \hspace{0.cm} & Observable (\# of data p.) \\
\hline
$K^-p$ & $d\sigma/d\Omega$ (4545)~\cite{mast1976,armenteros1970,Adams:1975mg,conforto1971,cameronNewHighStatistics1981,albrowElasticScatteringNegative1971,andersson-almehed1970,barber1976,griselin1975,daum1968,baxter1973}  \\
&$P$ (898)~\cite{ehrlich1977,albrowElasticScatteringNegative1971,bryant1980,andersson-almehed1970,daum1968} \\
& $\sigma_\text{tot}$ (178)~\cite{Schopper:1988vrx}  \\
& scattering length (2)~\cite{Bazzi:2026zmc}~~~~~~~~~~~~~~~~~~~~~~~~~~~~~~~~~~~\\
& \multicolumn{1}{r}{} total $K^-p$: 5623 \\ 
\hline

$\bar K^0n$ & $d\sigma/d\Omega$ (3210)~\cite{mast1976,armenteros1970,prakhov2009,alston-garnjost1978,armenteros1968,jones1975,cameronNewHighStatistics1981,confortoReactions096GeV1355GeV1976,griselin1975,litchfield1971}  \\ 
&  $\sigma_\text{tot}$ (238)~\cite{Schopper:1988vrx} \\
& \multicolumn{1}{r}{} total $\bar K^0n$: 3448 \\ 
\hline

$\pi^0\Lambda$ & $d\sigma/d\Omega$ (2132)~\cite{armenteros1970,prakhov2009,london1975,armenteros1968,cameronNewHighStatistics1981,confortoReactions096GeV1355GeV1976,griselin1975,berthon1970,debellefon1975} \\
 & $P$ (660)~\cite{armenteros1968,debellefon1975,prakhov2009,cameronNewHighStatistics1981,confortoReactions096GeV1355GeV1976}\\
& $P\times d\sigma/d\Omega$ (190)~\cite{armenteros1970} \\
&  $\sigma_\text{tot}$ (196)~\cite{piscicchia2023,Schopper:1988vrx} \\
& \multicolumn{1}{r}{} total $\pi^0\Lambda$: 3178 \\ 
\hline

$\pi^-\Sigma^+$ & $d\sigma/d\Omega$ (1882)~\cite{armenteros1970,armenteros1968,jones1975,cameronNewHighStatistics1981,confortoReactions096GeV1355GeV1976,griselin1975,berthon1970a}   \\ 
& $P$ (578)~\cite{armenteros1968,jones1975,cameronNewHighStatistics1981,confortoReactions096GeV1355GeV1976} \\
 & $P\times d\sigma/d\Omega$ (190)~\cite{armenteros1970} \\
 & $\sigma_\text{tot}$ (166)~\cite{Schopper:1988vrx}\\
 & \multicolumn{1}{r}{} total $\pi^-\Sigma^+$: 2816 \\ 
 \hline

$\pi^0\Sigma^0$ & $d\sigma/d\Omega$ (581)~\cite{armenteros1970,prakhov2009,london1975,baxter1973}\\
& $P$ (124)~\cite{prakhov2009} \\
& $P\times d\sigma/d\Omega$ (190)~\cite{armenteros1970}\\
& $\sigma_\text{tot}$ (126)~\cite{piscicchia2023,Schopper:1988vrx} \\
& \multicolumn{1}{r}{} total $\pi^0\Sigma^0$: 1021 \\ 
\hline

$\pi^+\Sigma^-$ & $d\sigma/d\Omega$ (1881)~\cite{armenteros1970,armenteros1968,jones1975,cameronNewHighStatistics1981,confortoReactions096GeV1355GeV1976,griselin1975,berthon1970a} \\ 
& $\sigma_\text{tot}$ (171)~\cite{Schopper:1988vrx} \\
& \multicolumn{1}{r}{} total $\pi^+\Sigma^-$: 2052 \\ 
\hline

\multicolumn{2}{r}{total number of data p.: 18138} \\
\hline\hline
\end{tabular*}
\end{center}
\end{table}

\subsection{Numerical details}
\label{sec:numerics}

In order to determine the partial-wave amplitudes and subsequently the resonance poles, we fit the theoretical amplitude of Sec.~\ref{sec:scatmat} to the experimental data. Explicit expressions for the calculation of observables in terms of the partial-wave amplitude $\tau_{\mu\nu}$ of Eq.~(\ref{eq:tau}), can be found in Sec.~2.5 of Ref.~\cite{Doring:2010ap}.
We include partial waves up to $J=7/2$, higher angular momentum are not needed to achieve a good data description.
Explicitly, the free parameters are the following:

\smallskip
\noindent
\textbf{$s$-channel parameters:} In order to achieve a good fit result, we include ten $I=0$ $s$-channel pole diagrams which come with three fit parameters each ($m^b$, $f^{\bar KN}_b$, $f^{\pi\Sigma}_b$) and twelve $I=1$ pole diagrams with four fit parameters each ($m^b$, $f^{\bar KN}_b$, $f^{\pi\Lambda}_b$, $f^{\pi\Sigma}_b$). In addition, the cut-off parameters in the form factors of the $\Lambda$ and $\Sigma$ ground state diagrams are free fit parameters. This amounts to 80 fit parameters in the $s$-channel sector.

\smallskip
\noindent
\textbf{Phenomenological contact term parameters:} Phenomenological contact terms are included in the parameterization of the amplitude as demanded by the data. In the $D_{03}$ partial waves the contact term is not switched on since it does not improve the $\chi^2$ and causes numerical instabilities in the minimization process. Altogether 38 fit parameters come from the contact term sector.

\smallskip
\noindent
\textbf{$t/u$-channel or ``background parameters":} For the non-pole or ``background" part, the free parameters are given by the cut-off parameters in the form factors, see Appendix~\ref{app:expot}. In addition, one coupling constant is not fixed from SU(3) symmetry but fitted to the data. We have 31 free parameters for the non-pole sector.


In total, 149 free model parameters were determined in fits to the experimental data. We perform a $\chi^2$ minimization on the supercomputer JURECA-DC~\cite{JURECA} of the Forschungszentrum Jülich. As in previous JüBo studies, we relied on the established optimization tool MINUIT~\cite{James:1975dr} to perform a $\chi^2$ minimization. In addition, we employed the Adam (Adaptive Moment Estimation) algorithm~\cite{Kingma:2014vow}, which estimates the parameter values based on the first moment (mean) and second moment (variance) of the gradients of the $\chi^2$ in parameter space. This tool  is widely used in deep learning models and especially suited for problems with a high-dimensional parameter space, see e.g., \cite{Sombillo:2021rxv,Sombillo:2021ifs,Sadasivan:2025kjj}. The integration of Adam was triggered by the observation that MINUIT was running inefficiently if a larger number of model parameters were optimized simultaneously. While Adam is able to converge to a much better minimum in such situations, it is also more costly because a numerical gradient has to be evaluated in each fit step.

\subsection{Uncertainty estimation}
\label{sec:uncertainties}

We estimate the uncertainties of the extracted resonance pole parameters by performing  re-fits to 20 independent pseudo-data sets obtained from a parametric bootstrap around the best-fit model values. The pseudo-data points are drawn from a normal distribution $\mathcal N(f(W_i,\theta_i),\sigma_i^2)$, with $f(W_i,\theta_i)$ being the model value for the observable in question at energy $W_i$ and scattering angle $\theta_i$, while $\sigma_i$ comprises the statistical and systematic experimental uncertainties added in quadrature. Often, no systematic uncertainties are quoted in the original publications of the data. In this case we assume a systematic uncertainty of 7\% for differential cross section and polarization data and 5\% for total cross sections.  
Note that we refrain from bootstrapping the experimental data directly due to inconsistencies among several data sets and unphysical polarization values exceeding  $\pm 1$. A direct bootstrap would increase those problems. 
To account for discrepancies between our best-fit values and the data, we inflate the variance $\sigma_i$ by a Birge factor $\sqrt{\chi^2/\text{$\#$ data points}}$ \cite{Birge:1932hlj}. 
A similar procedure to prevent the underestimation of parameter uncertainties by scaling with a Birge factor is applied, e.g., in Ref.~\cite{Abriola:2015ufa}. We use individual Birge factors for each observable and channel. The normal distribution is truncated to $[0,\infty)$ for total and differential cross-section data, and to $[-1,1]$ for recoil polarization data. 

From each of the re-fits we extract the pole positions and residues. The maximal deviation to the original fit is then quoted as uncertainty in Sec.~\ref{sec:resparm}.

\section{Fit results}

For better readability, figures showing the fit results together with experimental data are presented in Appendix~\ref{app:fit_results}.
In Figs.~\ref{fig:difsigkmpro1} to \ref{fig:difgsigpism2} we show the fit results of the differential cross sections for the reactions $K^-p\to K^-p$, $K^0 n$, $\pi^0\Lambda$, $\pi^-\Sigma^+$, $\pi^0\Sigma^0$, and $\pi^+\Sigma^-$, followed by the recoil polarization in Figs.~\ref{fig:polakmpro} to \ref{fig:polapi0s0} and $P\times d\sigma/d\Omega$ in Figs.~\ref{fig:pdsdopi0lam} to \ref{fig:pdsdopipsm}. 
The fit results of the total cross sections are presented in Fig.~\ref{fig:totcskmpro}. 

All in all we achieve an acceptable data description, although some deviations are unavoidable. 
As described in Sec.~\ref{sec:data}, the current data base is challenging: inconsistencies, lack of data for certain observables and underestimated error bars impede finding a well-balanced fit result. Certain features such as the sharp rise in the differential cross section of the $K^-p$ and $\bar K^0n$ final states around $W\sim 1520$~MeV (Figs.~\ref{fig:difsigkmpro1} and \ref{fig:difgsigk0n}) are represented only by a few data points in the $\chi^2$. The fit has to be forced into a good data description by applying high weights. The same applies to the 
$w$-shaped structures in $\bar K^0n$ and $\pi^+\Sigma^-$ around $W\sim 1820$~MeV (Figs.~\ref{fig:difgsigk0n} and \ref{fig:difgsigpism2}) which is due to $F$-wave contributions.

Note also that the field-theoretical formulation of DCC approaches like the present one is less flexible compared to predominantly phenomenological models.

\subsection{Partial-wave amplitudes}

\begin{figure}
\begin{center}
\includegraphics[width=0.971\linewidth]{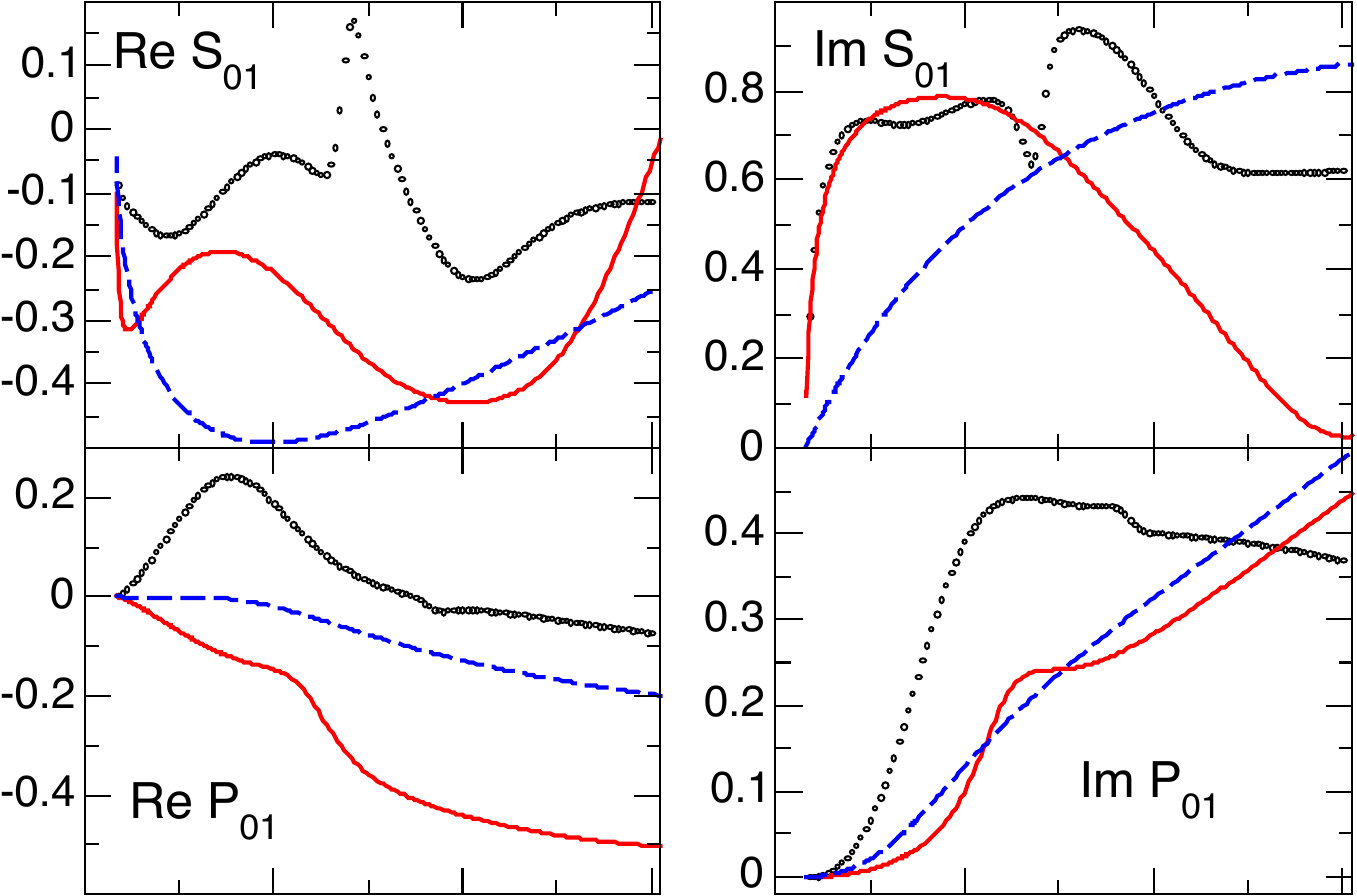}\\
\vspace*{-0.05cm}
\hspace*{0.11cm}\includegraphics[width=1\linewidth]{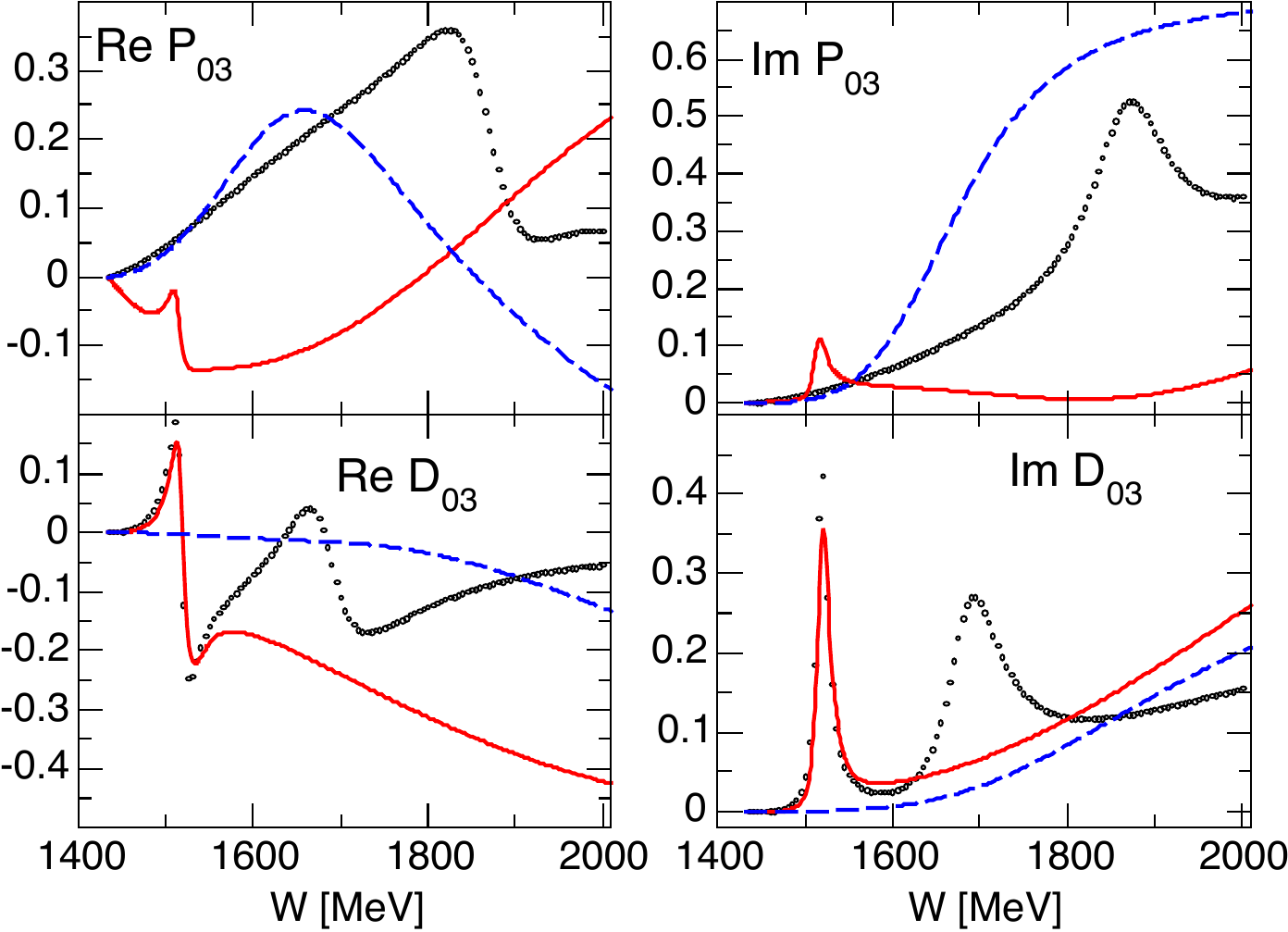}
\end{center}
\caption{Partial-wave amplitudes $\tau$ for the reaction $\bar KN\to\bar KN$ in isospin basis ($S_{01}$ to $D_{03}$ waves). Solid (red) lines: full result JüBo2026 (this solution); dashed (blue) lines: $\tau^\npo$ only. Dotted (black) lines: BnGa2019 fit~\cite{matveev2019}.}
\label{fig:tau0_1}     
\end{figure}

\begin{figure}
\begin{center}
\includegraphics[width=0.971\linewidth]{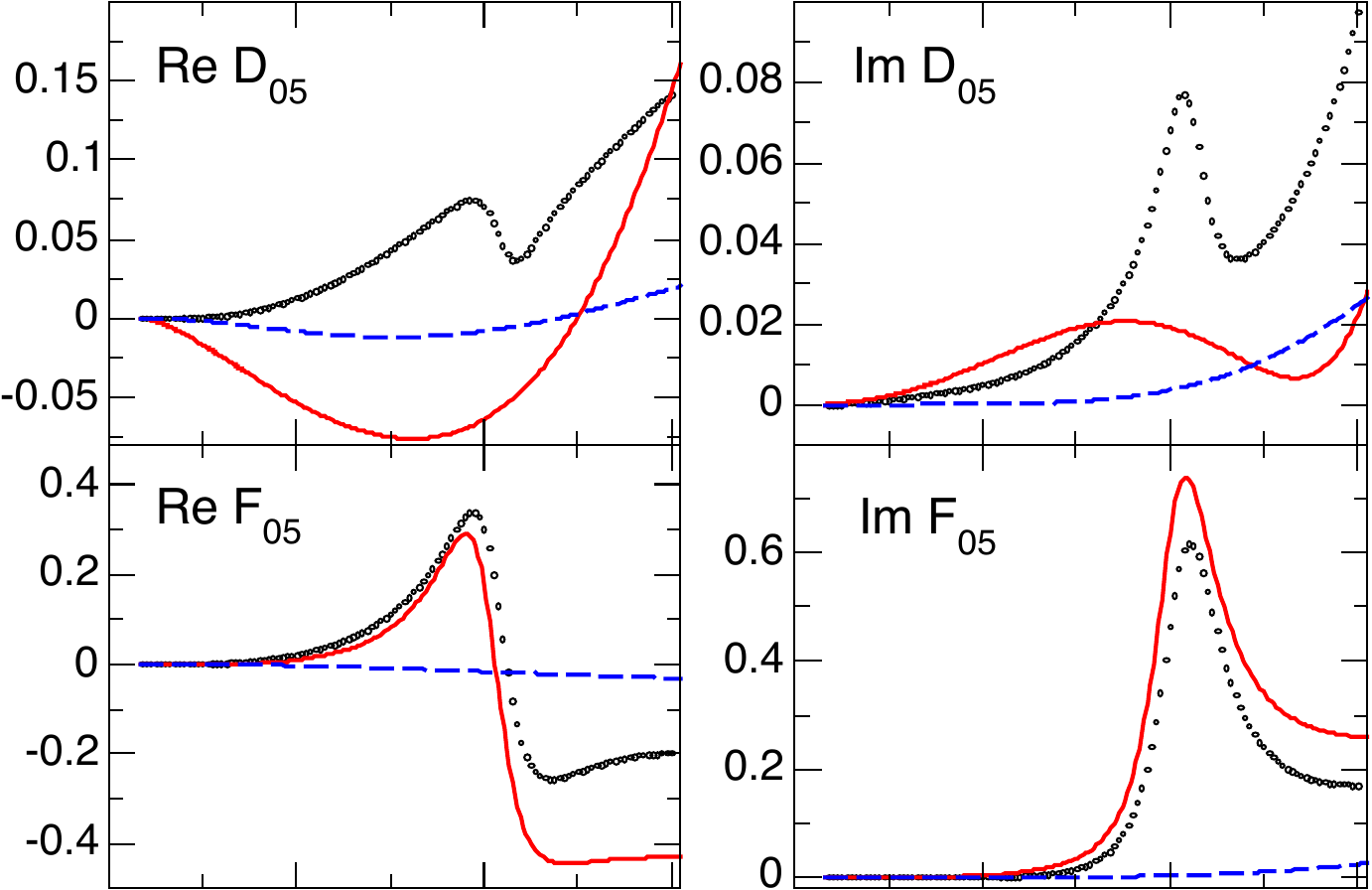}\\
\vspace*{-0.05cm}
\hspace*{0.11cm}\includegraphics[width=1\linewidth]{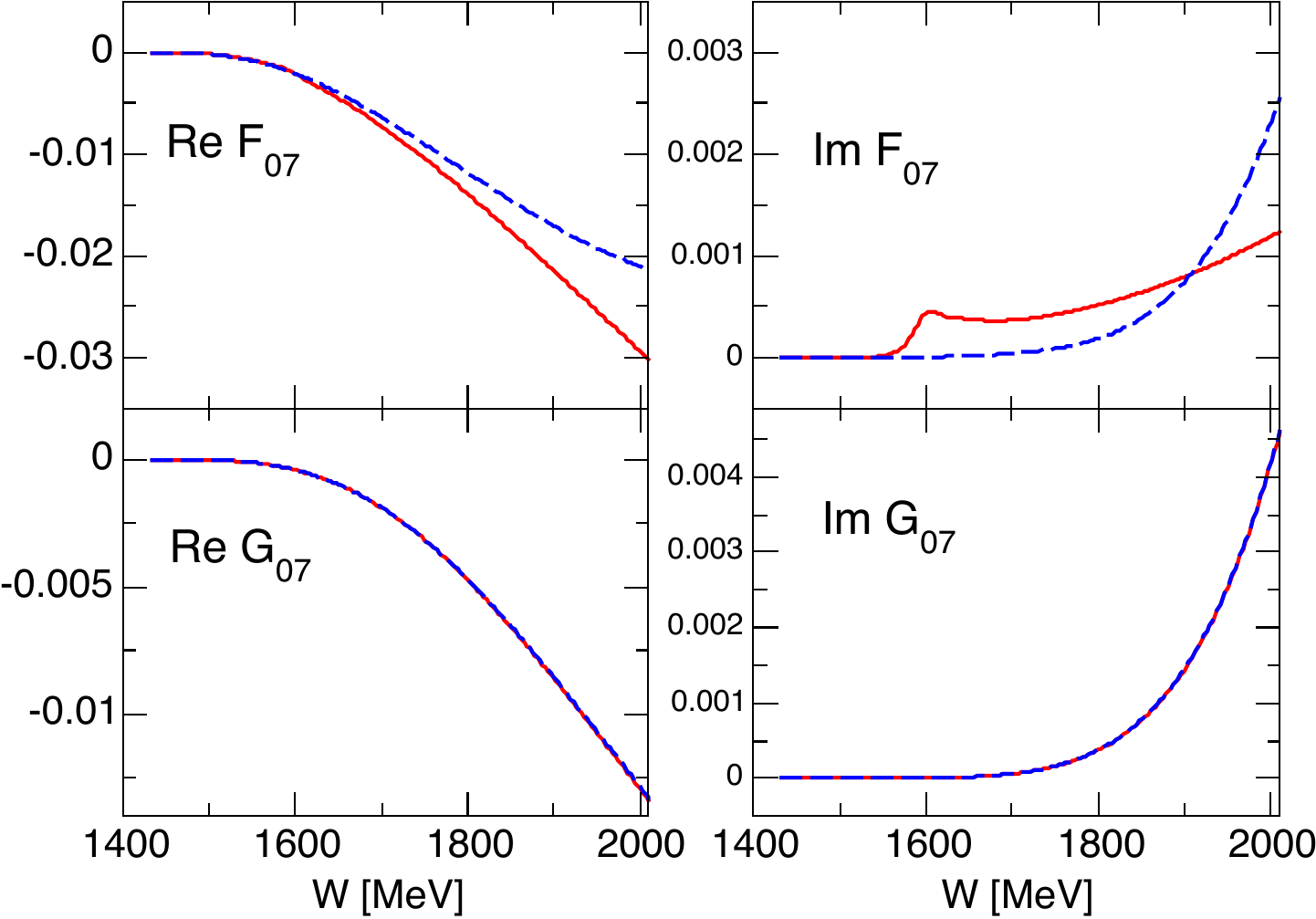}
\end{center}
\caption{Partial-wave amplitudes $\tau$ for the reaction $\bar KN\to\bar KN$ in isospin basis ($D_{05}$ to $G_{07}$ waves). Solid (red) lines: full result JüBo2026 (this solution); dashed (blue) lines: $\tau^\npo$ only. Dotted (black) lines: BnGa2019 fit~\cite{matveev2019}.}
\label{fig:tau0_2}     
\end{figure}

\begin{figure}
\begin{center}
\includegraphics[width=0.971\linewidth]{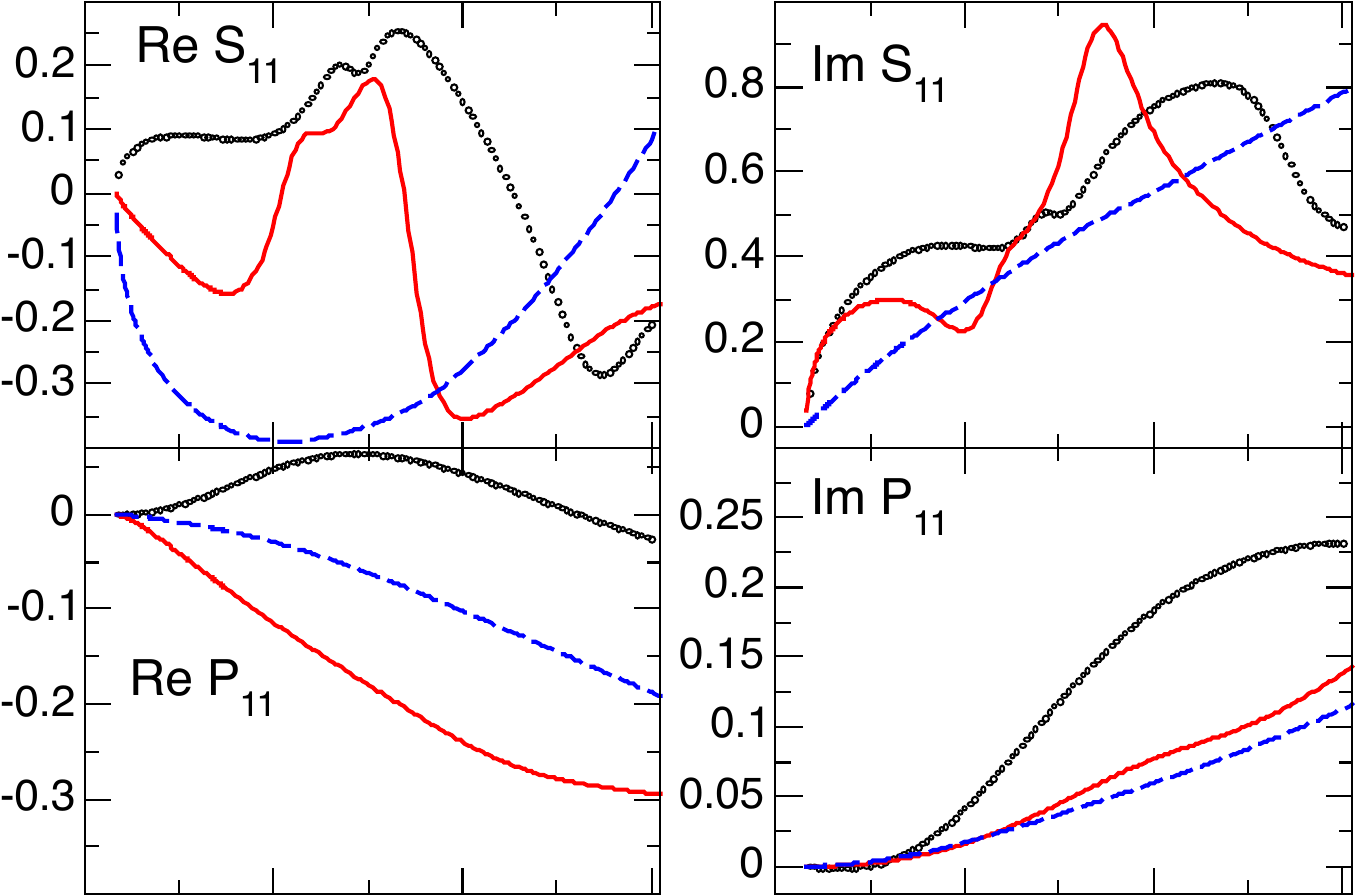}\\
\vspace*{-0.05cm}
\hspace*{0.15cm}\includegraphics[width=1\linewidth]{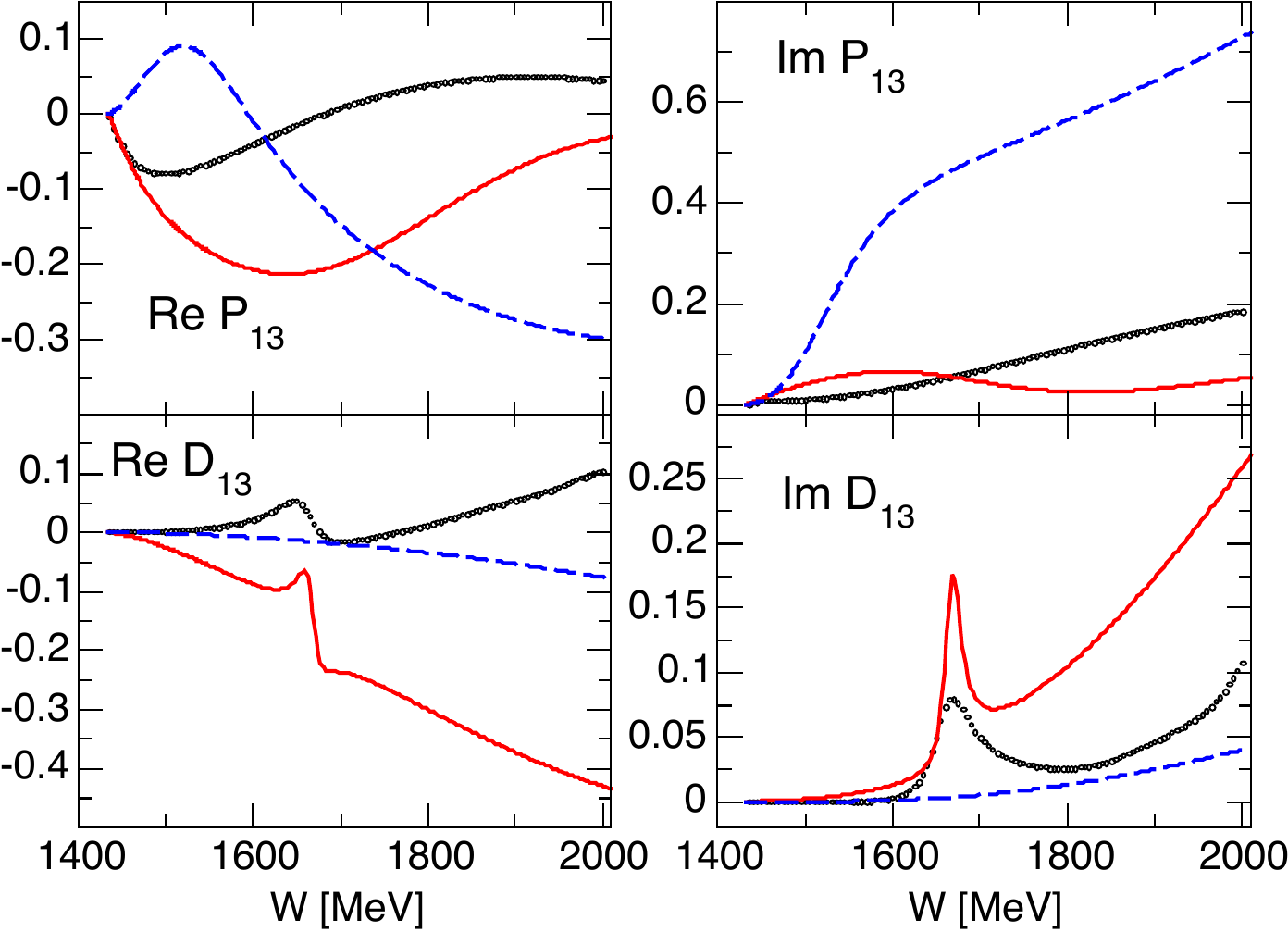}
\end{center}
\caption{Partial-wave amplitudes $\tau$ for the reaction $\bar KN\to\bar KN$ in isospin basis ($S_{11}$ to $D_{13}$ waves). Solid (red) lines: full result JüBo2026 (this solution); dashed (blue) lines: $\tau^\npo$ only. Dotted (black) lines: BnGa2019 fit~\cite{matveev2019}.}
\label{fig:tau1_1}     
\end{figure}

\begin{figure}
\begin{center}
\includegraphics[width=0.965\linewidth]{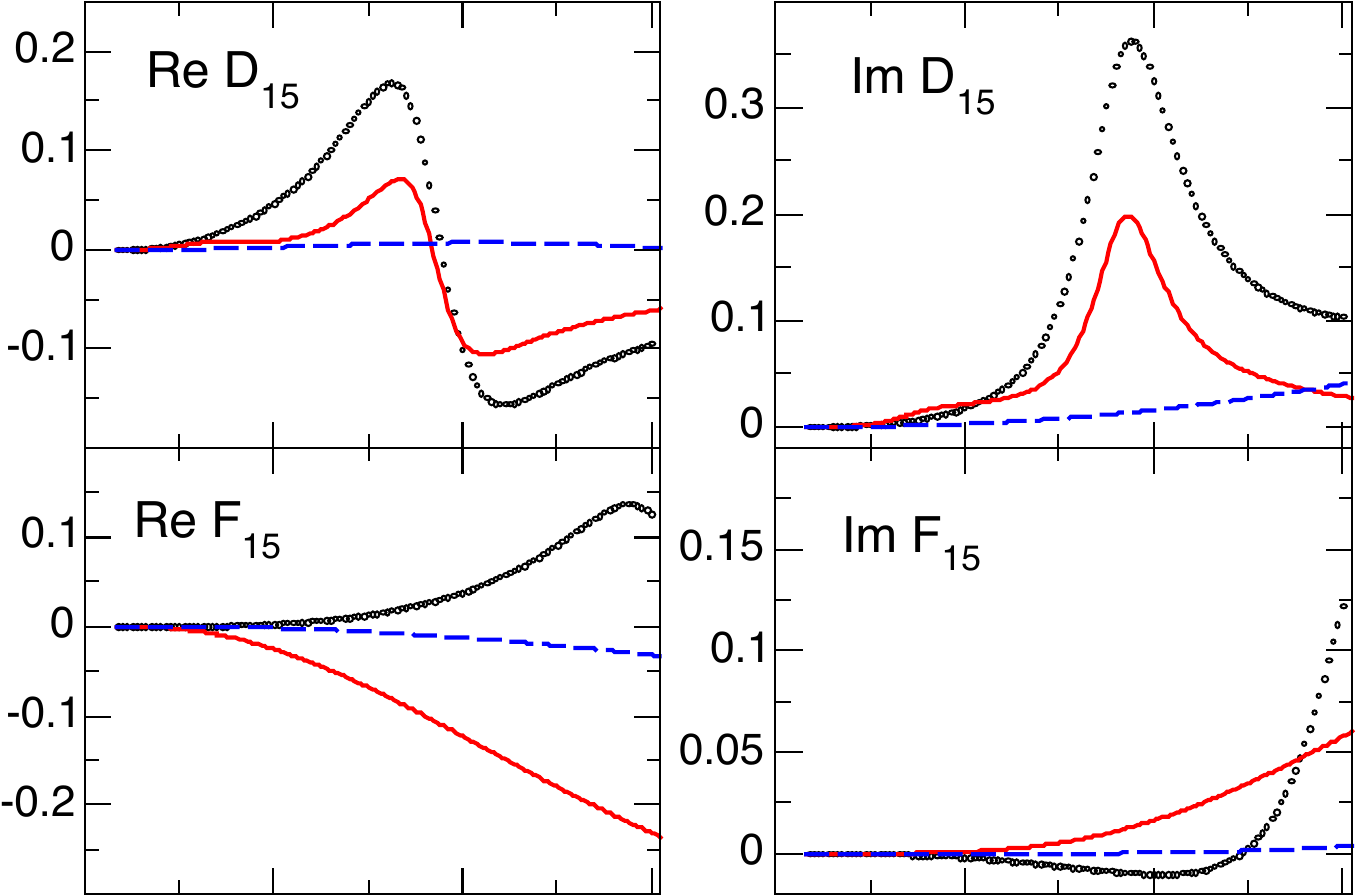}\\
\vspace*{-0.05cm}
\hspace*{0.cm}\includegraphics[width=1\linewidth]{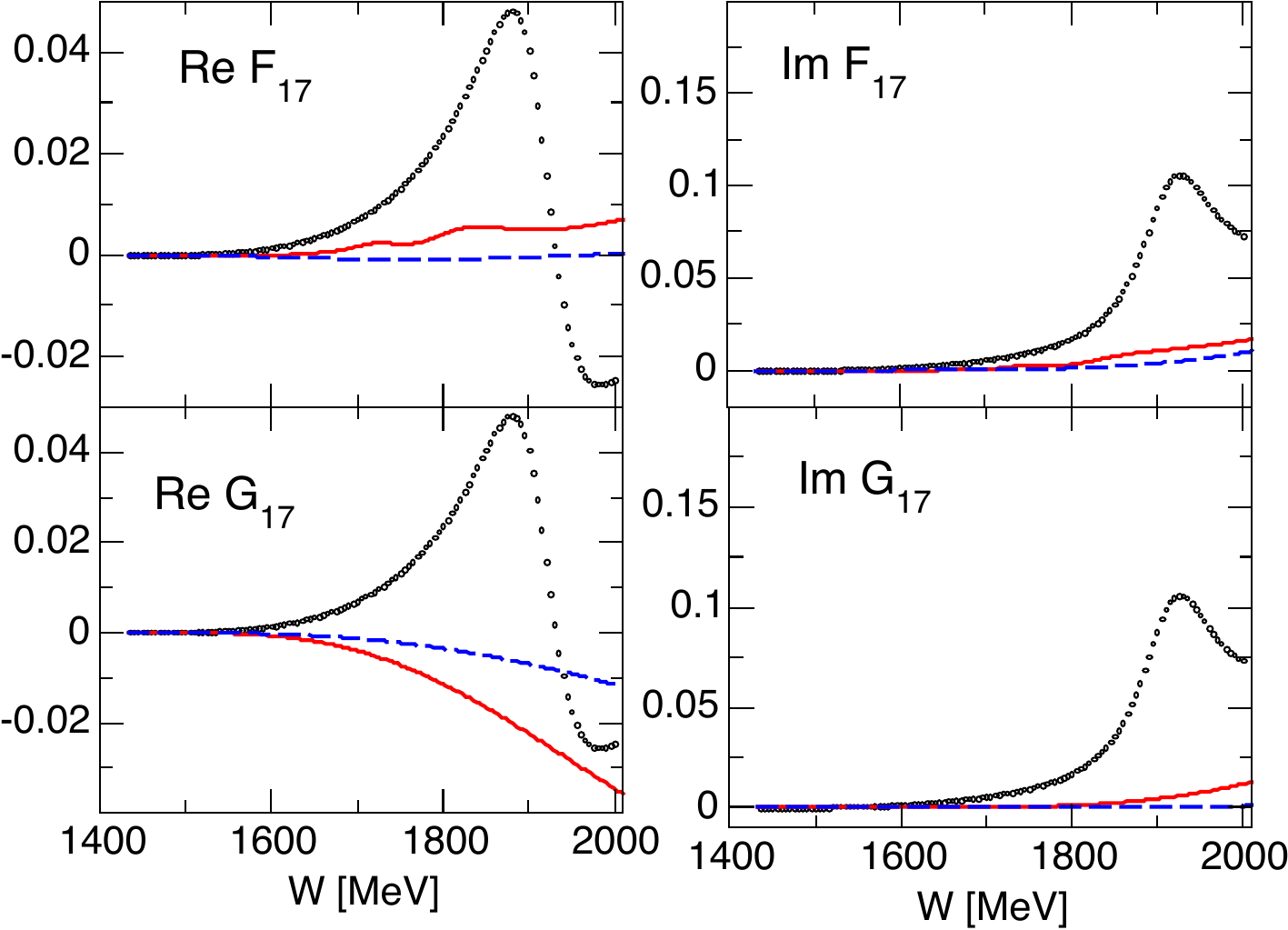}
\end{center}
\caption{Partial-wave amplitudes $\tau$ for the reaction $\bar KN\to\bar KN$ in isospin basis ($D_{15}$ to $G_{17}$ waves). Solid (red) lines: full result JüBo2026 (this solution); dashed (blue) lines: $\tau^\npo$ only. Dotted (black) lines: BnGa2019 fit~\cite{matveev2019}.}
\label{fig:tau1_2}     
\end{figure}

In Figs.~\ref{fig:tau0_1} to \ref{fig:tau1_2} we show the $\bar KN$ elastic partial-wave amplitudes $\tau$ from Eq.~(\ref{eq:tau}) together with the amplitudes from the Bonn-Gatchina analysis~\cite{matveev2019}. While some partial waves are very similar in the two fits, e.g. the $F_{05}$, $D_{15}$ or the $D_{03}$ at lower energies, the majority shows apparent differences. One reason is of course that the BnGa analysis includes more inelastic channels than our analysis, which also impacts the $\bar KN$ results via the channel coupling. On the other hand, one should not expect a fundamental agreement as for the $\pi N$ partial-wave amplitudes since in the latter case both analyses use the GWU/SAID amplitudes~\cite{Workman:2012hx} as input. In the case of $\bar KN$ scattering, the incomplete data base allows for ambiguous solutions. Note that we impose no preconceived assumptions on the number of partial waves or the number of poles for a given $J^P$ configuration.
Amplitudes for the $\bar KN\to\pi\Lambda$ and $\pi\Sigma$ channels are presented online, furthermore all amplitudes can be downloaded in numerical form~\cite{Juelichmodel:online}.


\subsection{Scattering length}

The SIDDHARTA collaboration recently published updated values for the kaonic hydrogen $1s$ energy level shift and width~\cite{Bazzi:2026zmc}. Those quantities can be related to the $K^-p$ scattering length via the modified Deser-type relation~\cite{Meissner:2004jr}
and provide important constraints for the threshold region of the scattering amplitude and low-energy states such as the $\Lambda(1405)$~\cite{Mai:2020ltx}.

Including the new SIDDHARTA point~\cite{Bazzi:2026zmc} in our fit via the Deser-type relation, we obtain a $K^-p$ scattering lengths of 
\begin{eqnarray*}
a_{K^-p}=(-0.64^{+0.08}_{-0.12}+i\,0.92^{+0.08}_{-0.10})~\text{fm}\,,
\end{eqnarray*}
which compares well with  calculations based on unitarized CHPT as, e.g., in Refs.~\cite{Mai:2012dt,Ikeda:2012au}.

The contributions from $I=0$ and $I=1$ are
\begin{eqnarray*}
a_{\bar KN}(I=0)&=&(-1.25^{+0.12}_{-0.14}+i\,1.40^{+0.19}_{-0.23})~\text{fm}\,, \\
a_{\bar KN}(I=1)&=&(-0.024^{+0.03}_{-0.10}+i\,0.44^{+0.13}_{-0.04})~\text{fm}  \,.
\end{eqnarray*}
The agreement with UCHPT results for the isospin decomposed values is slightly poorer, which is not surprising as no $\bar K^0n$ threshold data are available 
which would be necessary to disentangle the isospin content. 
We refrain from quoting predictions for the scattering lengths of the $\pi\Lambda$ and $\pi\Sigma$ channels since no data close to the corresponding threshold energies are included in the fit. Those predictions would therefore be unreliable.

\section{Resonance spectrum for $\Lambda^*$ and $\Sigma^*$ states}
\label{sec:resparm}

In this section we discuss the poles found on the unphysical Riemann sheet in the present fit solution and compare them to the states listed by the Particle Data Group (PDG)~\cite{ParticleDataGroup:2026mpi} or to other analysis group's findings. 
Note that the parameterization of our model does not rely on any preconceived knowledge of the number or position of the resonance poles but solely on the experimental data; in particular, our fit is agnostic with regard to the PDG listings. Some states are even dynamically generated, i.e. they arise from coupled-channel dynamics rather than being introduced as explicit $s$-channel resonances via Eqs.~(\ref{eq:dres_ver}) and (\ref{eq:tnpo}).

A dedicated statistical analysis to estimate the significance of certain resonances is conceptually and numerically demanding and beyond the scope of the current analysis. The limited data basis impedes this endeavor even further. In the present work, we restrict ourselves to including as few $s$-channel poles as necessary to achieve an acceptable data description and we regard poles that moved deep into the complex energy plane as less significant.

\begin{figure*}[hpbt]
\includegraphics[width=0.99\linewidth]{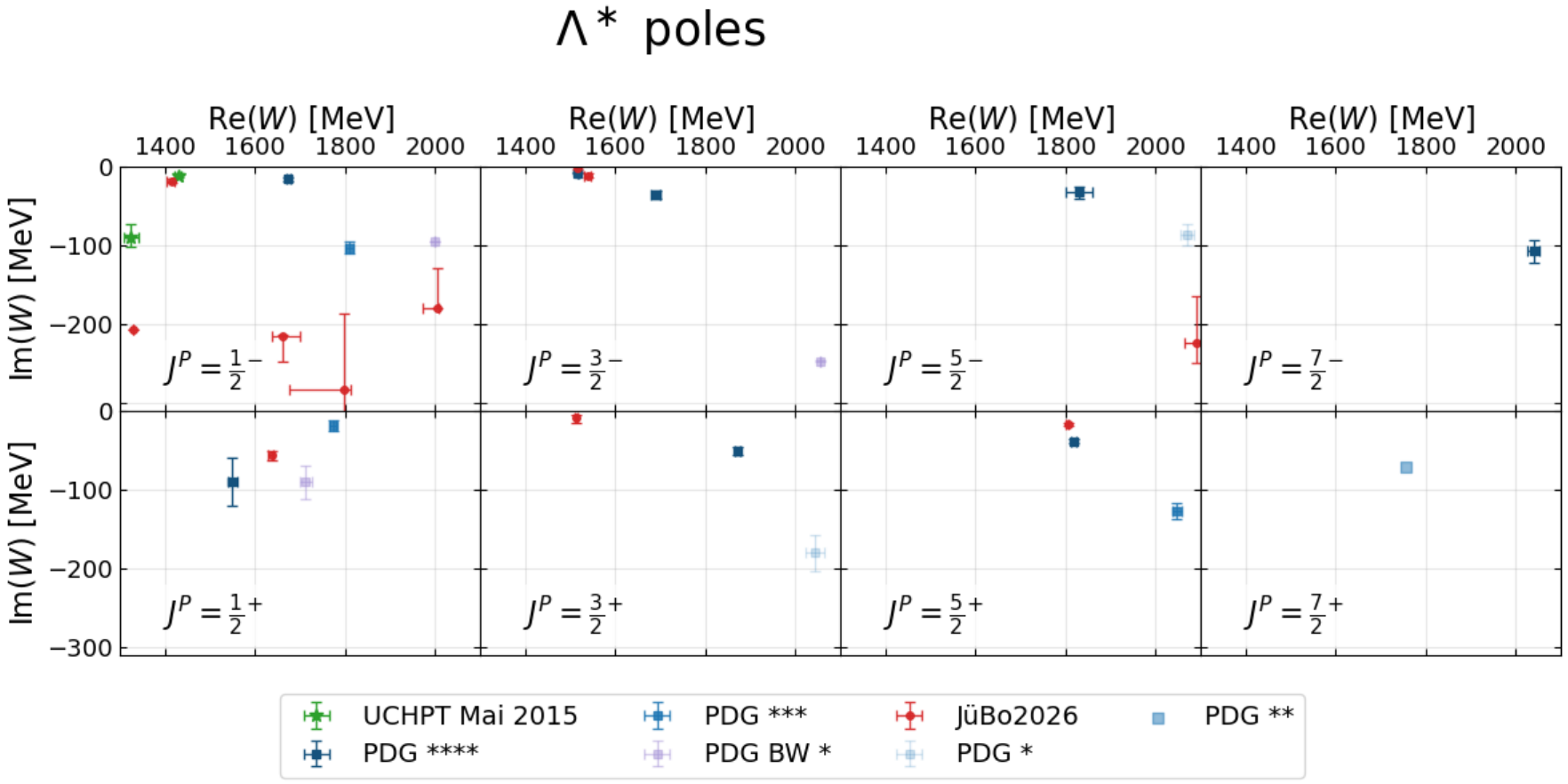}
\caption{Pole positions for $\Lambda^*$ resonances in the present study (red), in the UCHPT calculation of Ref.~\cite{mai2015} (green) and in the PDG~\cite{ParticleDataGroup:2026mpi} (blue, with different shading indicating the star rating or a Breit-Wigner state).\\
}
\label{fig:lam_res}
\end{figure*}

\begin{figure*}[hpbt]
\includegraphics[width=0.99\linewidth]{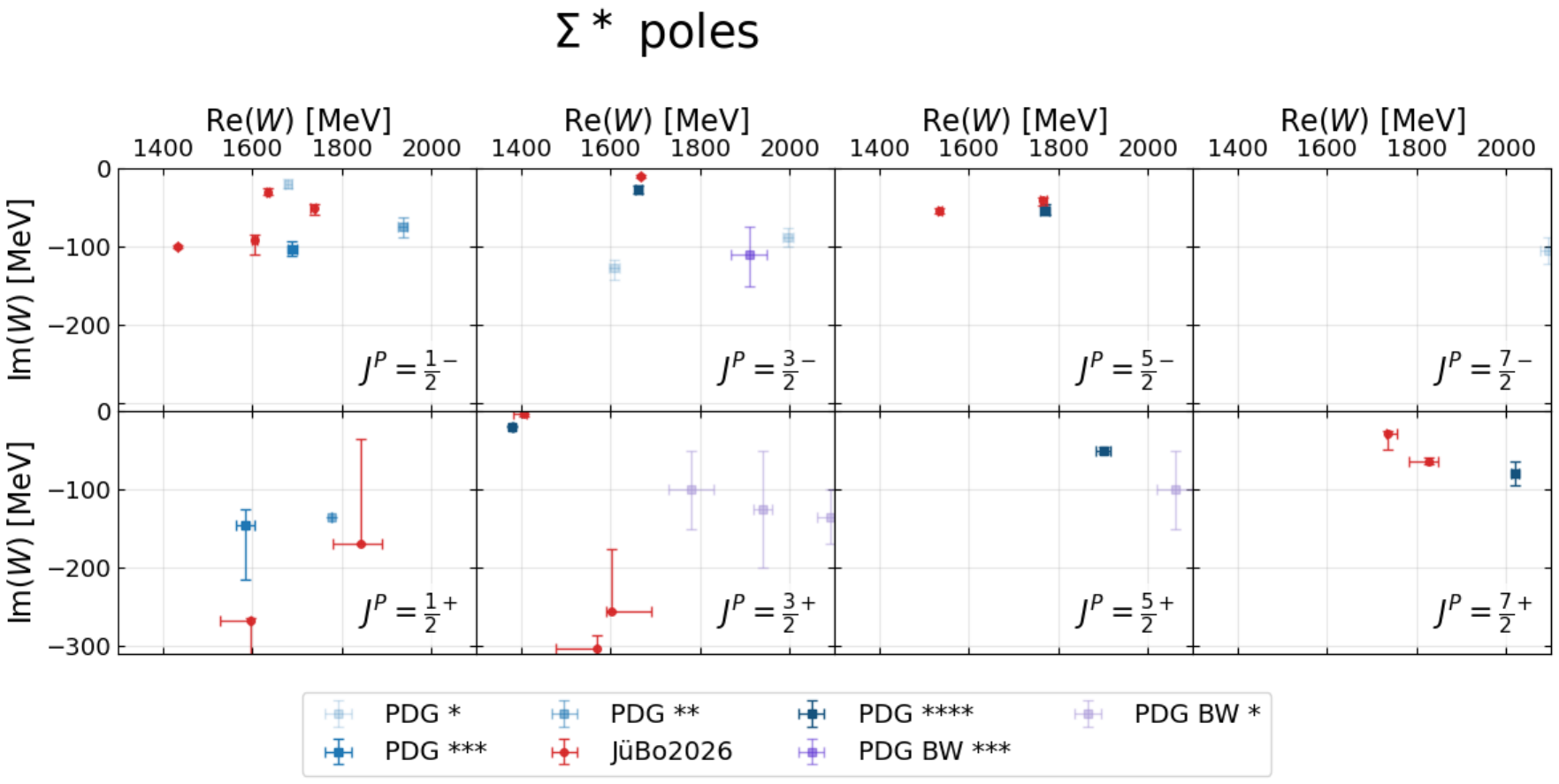}
\caption{Pole positions for $\Sigma^*$ resonances in the present study (red) and in the PDG~\cite{ParticleDataGroup:2026mpi} (blue, with different shading indicating the star rating or a Breit-Wigner state).}
\label{fig:sig_res}
\end{figure*}

In Tab.~\ref{tab:poles1} we list all poles found in the present study, except for those with a very large imaginary part. 
Figs.~\ref{fig:lam_res} and \ref{fig:sig_res} show a visual representation of the resonances in the complex plane up to $-{\rm Im}W<300$~MeV together with PDG values. The majority of the states rated with 4 or 3 stars by the PDG is also found in our analysis, albeit the agreement in the pole position is often only qualitative. Some of the more established states are not seen: $\Lambda(1810)1/2^+$ ***, $\Lambda(1830)5/2^-$ ****, $\Lambda(2100)7/2^-$ ****, $\Lambda(2110)5/2^+$ ***, and $\Sigma(1910)3/2^-$ ***. 
In addition, we observe resonances that cannot be associated with a PDG state. 

In the following we discuss the individual states in detail, starting with the poles below the $\bar KN$ threshold.

\begin{table*} 
\caption{Pole positions $W_0$ (width $\Gamma_{\rm tot}$ defined as $-2\Im\,W_0$) of the $I=0$ (left) and $I=1$ (right) resonances from this study (JüBo2026) together with the PDG estimates and star rating~\cite{ParticleDataGroup:2026mpi} or, if no estimate is provided, the pole position listed ``above the line". States labeled by ``PDG(n/a)" are not identified with a PDG state. 
}
\centering
\renewcommand{\arraystretch}{1.2}
\begin{tabularx}{\textwidth}{ll|ll!{\vrule width 1.5pt}ll|lll} 
\hline\hline
&Solution
&$\Re\,W_0/\MeV$~~~
&$-2\Im\,W_0/\MeV$~~~~~~
& 
&  Solution
& $\Re\,W_0/\MeV$~~~
& $-2\Im\,W_0/\MeV$~~~~~~
\\[5pt]
\hline\hline
$\Lambda(1380)$1/2$^-$&J\"uBo2026&$1320^{+3}_{-8}$&$454^{+5}_{-12}$
&$\Sigma({1600})$1/2$^-$&J\"uBo2026&$1606^{+6}_{-7}$&$183^{+38}_{-14}$\\
&PDG(**)&--&--&&PDG(n/a)&--&--\\
\cline{2-4}\cline{6-8}
$\Lambda(1405)$1/2$^-$&J\"uBo2026&$1415^{+7}_{-10}$&$37^{+2}_{-7}$
&$\Sigma(1620)$1/2$^-$&J\"uBo2026&$1635^{+2}_{-2}$&$61^{+6}_{-8}$\\
&PDG(****)&--&--&&PDG(*)&$1680\pm8$&$39\pm11$\\
\cline{2-4}\cline{6-8}
$\Lambda(1670)$1/2$^-$&J\"uBo2026&$1661^{+39}_{-23}$&$431^{+64}_{-4}$
&$\Sigma(1750)$1/2$^-$&J\"uBo2026&$1740^{+3}_{-11}$&$103^{+15}_{-11}$\\
&PDG(****)&$1674\pm4$&$32\pm4$&&PDG(***)&$1689\pm11$&$206\pm18$\\
\cline{2-4}\cline{6-8}
$\Lambda(1800)$1/2$^-$&J\"uBo2026&$1797^{+16}_{-120}$&$565^{+99}_{-95}$&&&&&\\
&PDG(***)&$1809\pm9$&$205\pm16$&&&&\\
\cline{2-4}
$\Lambda(2000)$1/2$^-$&J\"uBo2026&$2005^{+4}_{-32}$&$360^{+0}_{-104}$&&&&&\\
&PDG(*)&2000&--&&&\\
\noalign{\hrule height 1pt}
$\Lambda(1600)$1/2$^+$&J\"uBo2026&$1637^{+3}_{-8}$&$113^{+13}_{-11}$
&$\Sigma(1660)$1/2$^+$&J\"uBo2026&$1597^{+0}_{-68}$&$534^{+155}_{-5}$\\
&PDG(****)&$1550\pm10$&$180\pm60$&&PDG(***)&$1585\pm20$&$290^{+140}_{-40}$\\
\cline{2-4}\cline{6-8}
&&&
&$\Sigma(1880)$1/2$^+$&J\"uBo2026&$1843^{+46}_{-63}$&$338^{+0}_{-268}$\\
&&&&&PDG(**)&--&--\\
\noalign{\hrule height 1pt}
$\Lambda({1510})$3/2$^+$&J\"uBo2026&$1514^{+2}_{-4}$&$17^{+14}_{-7}$
&$\Sigma(1385)$3/2$^+$&J\"uBo2026&$1405^{+7}_{-21}$&$8.0^{+5.0}_{-0.2}$\\
&PDG(n/a)&--&--&&PDG(****)&1381&40\\
\cline{2-4}\cline{6-8}
&&&
&$\Sigma({1570})$3/2$^+$&J\"uBo2026&$1568^{+0}_{-90}$&$605^{+78}_{-34}$\\
&&&&&PDG(n/a)&--&--\\
\cline{6-8}
&&&
&$\Sigma({1600})$3/2$^+$&J\"uBo2026&$1603^{+88}_{-14}$&$511^{+0}_{-159}$\\
&&&&&PDG(n/a)&--&--\\
\noalign{\hrule height 1pt}
$\Lambda(1520)$3/2$^-$&J\"uBo2026&$1517.6^{+1.0}_{-0.7}$&$2.9^{+0.8}_{-0.4}$
&$\Sigma(1670)$3/2$^-$&J\"uBo2026&$1667.0^{+2.0}_{-0.6}$&$19^{+4}_{-4}$\\
&PDG(****)&$1517.5\pm0.4$&$15.3\pm0.9$&&PDG(****)&$1662^{+13}_{-7}$&$55\pm10$\\
\cline{2-4}\cline{6-8}
$\Lambda(1690)$3/2$^-$&J\"uBo2026&$1540^{+7}_{-8}$&$22^{+4}_{-4}$&&&&\\
&PDG(****)&$1690\pm10$&$70\pm10$&&&\\
\noalign{\hrule height 1pt}
$\Lambda(2080)$5/2$^-$&J\"uBo2026&$2092^{+14}_{-26}$&$475^{+52}_{-119}$
&$\Sigma({1530})$5/2$^-$&J\"uBo2026&$1534^{+6}_{-2}$&$109^{+6}_{-9}$\\
&PDG(*)&$2070\pm15$&$172\pm28$&&PDG(n/a)&--&--\\
\cline{2-4}\cline{6-8}
&&&
&$\Sigma(1775)$5/2$^-$&J\"uBo2026&$1764^{+9}_{-6}$&$82^{+12}_{-7}$\\
&&&&&PDG(****)&$1770\pm10$&$110\pm20$\\
\noalign{\hrule height 1pt}
$\Lambda(1820)$5/2$^+$&J\"uBo2026&$1805^{+2}_{-4}$&$34^{+4}_{-4}$
& & & & \\
&PDG(****)&$1818\pm7$&$77^{+3}_{-2}$&& & & \\
\noalign{\hrule height 1pt}
&&&
&$\Sigma({1730})$7/2$^+$&J\"uBo2026&$1735^{+22}_{-3}$&$57^{+41}_{-6}$\\
&&&&&PDG(n/a)&--&--\\
\cline{6-8}
&&&
&$\Sigma(2030)$7/2$^+$&J\"uBo2026&$1827^{+21}_{-44}$&$128^{+6}_{-9}$\\
&&&&&PDG(****)&$2020\pm10$&$160\pm30$\\
\cline{6-8}
&&&
&$\Sigma(2100)$7/2$^-$&J\"uBo2026&$1618^{+7}_{-8}$&$917^{+4}_{-10}$\\
&&&&&PDG(*)&$2093\pm16$&$210\pm35$\\
\noalign{\hrule height 1pt}
\end{tabularx}
\label{tab:poles1}
\end{table*}


\subsection{Poles below $\bar KN$ threshold}

In the current analysis, we include only kaon induced scattering data with two-body final states which naturally start only above the $\bar K N$ threshold. Data for angular distributions are available only from $\sim 30$~MeV above threshold for the $K^-p$, $\bar K^0n$ final states, in case of the $\pi\Lambda$ and $\pi\Sigma$ channels, the lowest data sets start even $\sim 100$~MeV above threshold. While the total cross section data were taken closer to the $\bar K N$ threshold, the data have very large uncertainties. It is therefore difficult for a data driven approach such as the Jülich-Bonn model to determine resonance parameters of states in this energy region, where no, or only very few experimental data is considered. Nonetheless, the field-theoretical, Lagrangian based formulation of the model, that respects chiral symmetry, allows an extrapolation to this energy range. The values for the low-energy poles found in the present analysis cannot match the theoretical rigorousness of, e.g., unitarized CHPT calculations, and the actual uncertainties are likely larger than the ones determined with the method described in Sec.~\ref{sec:uncertainties}. In the present study we find the following poles below the $\bar KN$ threshold:

The much debated two-pole structure of the $\Lambda(1405)$~\cite{Meissner:2020khl,Mai:2020ltx} in the $I(J^P)=0(1/2^-)$ partial wave is also present in our model as it was already in the early Jülich $\bar K N$  model of Ref.~\cite{Mueller-Groeling:1990uxr}. In the latter study, where no bare $s$-channel poles were included, the $\Lambda(1405)$ is a quasi-bound $\bar KN$ state dynamically generated by a combined effect of $\omega$, $\rho$ and scalar-meson exchanges~\cite{Haidenbauer:2010ch}. The pole position was quoted there as $W_0=1435.8 - i\,25.6$~MeV.  A second pole, the $\Lambda(1380)$, is also present~\cite{Haidenbauer:2010ch}, it is situated close to the $\pi\Sigma$ threshold with a large imaginary part: $W_0=1334.3-i\,62.3 $~MeV~\cite{Haidenbauer:2010ch}.

In the present JüBo model,  the higher pole, i.e. the $\Lambda(1405)1/2^-$ lies at $1415-i18.5$~MeV and is close to, e.g., the UCHPT calculations of Ref.~\cite{mai2015} and agrees with the J-PARC results of Ref.~\cite{J-PARCE31:2022plu} 
within uncertainties. The lower pole $\Lambda(1380)1/2^-$, however, is far too broad with a pole position of $1320-i227$~MeV. This is no surprise given that this pole is further away from the considered data and difficult to determine in general~\cite{Borasoy:2005ie,Borasoy:2006sr}. We expect to achieve more accurate values once the analysis is extended to include data on the $\pi\Sigma$ invariant mass distribution, e.g. from photoproduction reactions~\cite{moriya2013a,moriya2013}. In UCHPT frameworks, the Weinberg-Tomozawa term drives the generation of the $\Lambda(1380)$ and $\Lambda(1405)$ resonances, though the mass and width of the lower state are more affected by higher-order corrections, see e.g.~\cite{Mai:2020ltx}. In the present analysis we find that the $\Lambda(1380)$ is dynamically generated predominantly by the $\rho$ exchange in the $\pi\Sigma$ channel, but also the $K^*$ and the $K^*_0$ exchange in $\bar KN\to\pi\Sigma$ play a certain role. In contrast, the $\Lambda(1405)$ is strongly influenced by one of the two bare $s$-channel pole diagrams included in the $S_{01}$ partial wave, but still dynamically generated with large contributions from the $f_0$ and $a_0$ exchanges in $\bar KN$. The $s$-channel pole responsible for the $\Lambda(1670)$ ``pulls"  the $\Lambda(1405)$ to its  final pole position at $1415-i18.5$~MeV, in remarkable agreement with Ref.~\cite{J-PARCE31:2022plu}. We emphasize here, that within the Jülich-Bonn DCC approach the term ``dynamically generated" is in the first instance only a technical aspect which refers to a state being largely generated by the $T^\npo$ part. In a complex model such as the present one, with many different ingredients that make the full amplitude, most poles are influenced by a combination of individual  components. Whether a predominantly dynamically generated state is a composite one, e.g. a molecule, can be investigated with the spectral density function approach~\cite{Baru:2003qq}, which was extended to coupled channels and applied in the JüBo DCC approach in Refs.~\cite{Wang:2023snv,Wang:2025ecf}. One of the findings of Ref.~\cite{Wang:2023snv} is, e.g., that the $N(1535)1/2^-$, although beeing induced by a bare $s$-channel pole in JüBo, tends to be a composite state, not contradicting UCHPT calculations~\cite{Kaiser:1995cy,Nieves:2001wt,Inoue:2001ip,Bruns:2010sv}.

We also see indications for a pole in the $I=1$, $J^P=1/2^-$ partial wave around $1432-i100$~MeV with a strong coupling to the $\pi\Lambda$ channel. This pole was first reported in the pioneering UCHPT calculations of Refs.~\cite{Oller:2000fj,Jido:2003cb} and recently observed experimentally by the Belle Collaboration~\cite{Belle:2022ywa} in the $\pi\Lambda$ invariant mass distribution from $\Lambda_c$ decays. See also  Refs.~\cite{Li:2024tvo,Lin:2025pyk,Li:2025yad} for examples of more recent theoretical studies of the $\Sigma(1430)1/2^-$. In our study, this pole is dynamically generated and moved right under the $\bar KN$ threshold. Its imaginary part is therefore difficult to determine precisely and we refrain from listing this pole in Tab.~\ref{tab:poles1}. Note that the Belle Collaboration does not exclude the possibility of a $\bar KN$ cusp effect instead of a resonance pole~\cite{Belle:2022ywa}.
Still, the most recent UCHPT study~\cite{Pittler:2025upn} including recent finite-volume lattice QCD results does also find a pole at $(1.430-i0.281)$~GeV.

In the $I=1$, $J^P=3/2^+$ partial wave, one of the two bare $s$-channel poles moved below threshold. Although the mass is too high and the width too narrow compared to the well established PDG values, we identify this state with the $\Sigma(1385)3/2^+$. We believe that the pole values will change once we include data from the corresponding energy range in our fits.

\subsection{Poles above $\bar KN$ threshold}

\noindent
\underline{$I(J^P)=0(1/2^-)$~}
Two bare $s$-channel diagrams and one phenomenological contact term are included in the $S_{01}$ partial wave. We observe three resonant states above the $\bar KN$ threshold, besides the sub-threshold states discussed in the previous section. While we find a pole in the mass range of the well-established $\Lambda(1670)1/2^-$, the state is much too broad in our current analysis and has large uncertainties. This is likely due to the missing $\eta\Lambda$ channel: Several groups, e.g. BnGa~\cite{sarantsev2019} attributes a strong $\eta\Lambda$ coupling of the $\Lambda(1670)$. Similarly in the ANL/Osaka model~\cite{Kamano:2015hxa}, where it is responsible for the sharp peak in the $K^-p\to\eta\Lambda$ total cross section. The $\Lambda(1670)1/2^-$ is induced by a bare $s$-channel state in our model. We therefore expect the width to be reduced once we include the $\eta\Lambda$ channel in our analysis since $s$-channel poles are typically strongly influenced by data.

The $\Lambda(1800)$1/2$^-$ is dynamically generated in the present fit, mainly by the $\rho$ exchange in $\pi\Sigma\to\pi\Sigma$ in combination with the phenomenological contact term in the $S_{01}$ partial wave. When switching off one of these diagrams, the pole vanishes or moves deep into the complex plane, whereas the other poles in this partial wave stay more or less stable, except for the $\Lambda(1380)$1/2$^-$ which also vanishes when $\rho$ is turned off in $\pi\Sigma$. Compared to the PDG values, the width of our $\Lambda(1800)$ is too large, but also has large uncertainties.  

The pole identified with the $\Lambda(2000)$1/2$^-$ is strongly related to one of the two bare $s$-channel states in the current study. The $\Lambda(2000)1/2^-$, which has only a 1-star rating in the PDG tables, was also seen by the Kent group~\cite{zhang2013a} and by  Ikeno {\it et al.}~\cite{Ikeno:2026zpv} at $2200-i200$~MeV with a strong coupling to $\eta\Lambda$. We expect to be able to provide further evidence for this state once we extend our analysis to the latter channel.

\medskip

\noindent
\underline{$I(J^P)=1(1/2^-)$~} 
In this partial wave  the current solution features two bare $s$-channel states and one phenomenological contact term. However, four poles are found: the already discussed $\Sigma(1430)$ and three poles in the energy range from $W=1600$~MeV to $W=1740$~MeV with moderate imaginary parts. The lowest pole, which we call $\Sigma(1600)1/2^-$ is induced by one of the $s$-channel diagrams and not associated with any PDG state. The pole at $W_0=1635-i31$~MeV with small uncertainties is dynamically generated and strongly influenced by the contact term, while the pole at $W_0=1740-i51$~MeV, also with moderate uncertainties, is again a genuine $s$-channel pole. This state is assigned to the 3-star $\Sigma(1750)1/2^-$. While it matches its nominal mass, the PDG pole values $W_0/\MeV=1689\pm 11-i103\pm 9$ are quite different. The pole at $W_0=1635\,\MeV$ could be associated with the $\Sigma(1620)1/2^-$ which currently is only rated with one star by the PDG.

Comparing the $J^P=1/2^-$ poles for both isospins with the PDG states we observe that our $I=0$ are very broad, while the PDG states are narrow. In contrast to that, our $I=1$ states are relatively narrow, the PDG states are not. This suggests that the inclusion of more and better data from mixed-isospin channels might help to clarify the situation. Especially useful would be polarization data for the $K^-p$ and $\bar K^0n$ final states. For the former channel the $P$ data start only 200~MeV above threshold, while for the latter channel there exist no polarization data at all.

\medskip

\noindent
\underline{$I(J^P)=0(1/2^+)$~} 
In the $P_{01}$ partial wave we observe one resonance pole, the $\Lambda(1600)$. With a mass of 1637~MeV it is heavier than the PDG values. The width, however, agrees with the PDG within uncertainties: $113^{+13}_{-11}$~MeV in our study compared to $180\pm 60$~MeV PDG value. The only other pole in this partial wave in our analysis is the $\Lambda$ ground state at 1115.68~MeV which is included as an explicit $s$-channel diagram. The 3-star $\Lambda(1810)1/2^+$ is not seen. According to the PDG listings, this state couples predominantly to channels not included in the present study.

\medskip

\noindent
\underline{$I(J^P)=1(1/2^+)$~} 
The $\Sigma$ ground state is built in as an explicit $s$-channel state in this partial wave and renormalized to generate a pole at its physical mass of 1192.5~MeV as described in Sec.~\ref{sec:scatmat}. Note that the influence of this pole on the data description is very limited as it is far below the considered energy region. 
The same applies to the $\Lambda$ ground state pole. We include a second bare $s$-channel diagram which manifests as a pole at $1843-i 169$~MeV with rather large uncertainties, c.f Tab.~\ref{tab:poles1}. This state could be associated with the $\Sigma(1880)$ listed by the PDG but rated with only two stars since the parameters of this resonance show a wide variation between different analyses. 
In addition, we see another, dynamically generated, pole in the $P_{11}$ wave, which we identify with the three star $\Sigma(1660)$. While the real part of our analysis matches the PDG value, our state is broader. Note however, that the $\Sigma(1660)$ as well as the $\Sigma(1880)$ carry large uncertainties, in the PDG tables as well as in our analysis. Extending our analysis to further channels and the inclusion of more accurate data may help reduce these uncertainties.

\medskip

\begin{figure}
\begin{center}
\includegraphics[width=0.49\linewidth]{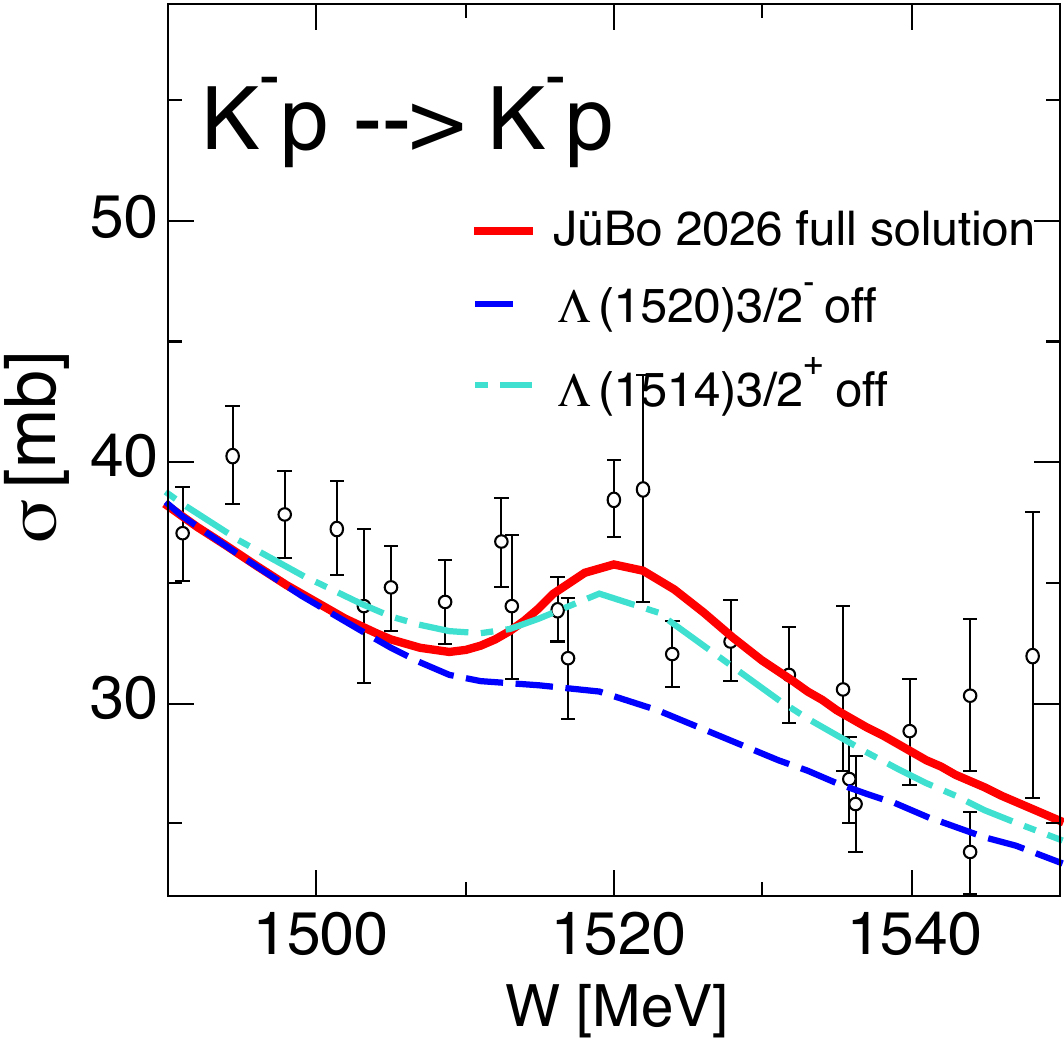}
\includegraphics[width=0.49\linewidth]{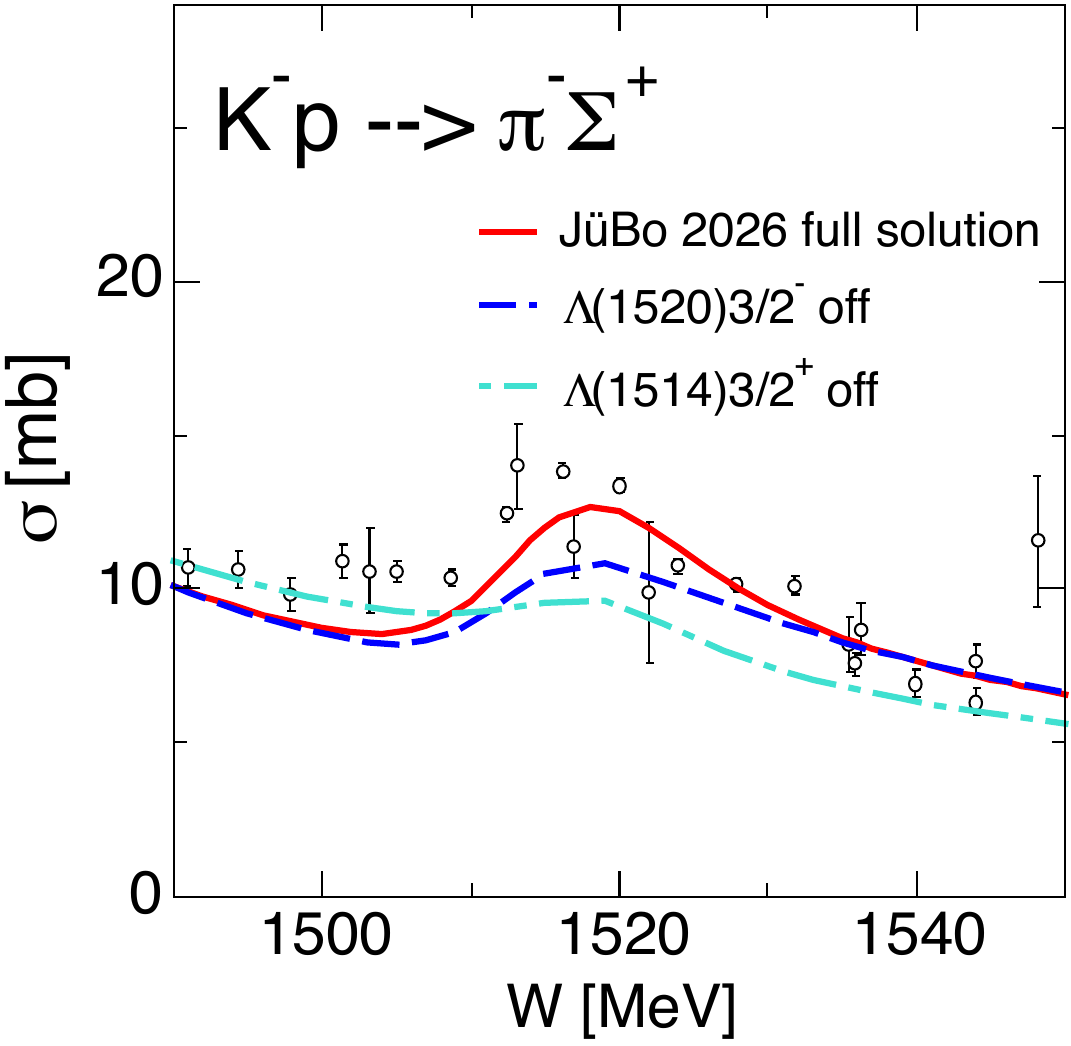}
\end{center}
\caption{Total cross sections at selected energies. Data as in Fig.~\ref{fig:totcskmpro}.}
\label{fig:totcsp03d03off}     
\end{figure}

\noindent
\underline{$I(J^P)=0(3/2^+)$~} 
We include two bare $s$-channel poles in the $P_{03}$ wave. While both are visible as poles, one has moved deep into the complex plane ($-\Im\,W_0> 500\,\MeV$), limiting its influence on the physical region. With a mass of $1959$~MeV and rather large uncertainties, this state may correspond to the $\Lambda(1890)3/2^+$ listed by the PDG. The planned extension of the channel space of our model will likely provide more conclusive results. The other pole is situated at $W_0=1514^{+2}_{-4}-i8.5^{+7}_{-4}$~MeV, i.e. in the very energy region of the well-established $\Lambda(1520)3/2^-$. 
As can be seen in Fig.~\ref{fig:totcsp03d03off}, the $P_{03}$ pole has strong influence on the peak in the total cross section of the $\pi\Sigma$ channels at $W\sim 1520$~MeV, but is negligible in $\bar KN$. For the latter channel this role is taken by the $\Lambda(1520)$ in the $D_{03}$ wave. 
A dedicated study on whether the $\Lambda(1520)$ with an increased $\pi\Sigma$ coupling could also be able to generate the peak in the $\bar KN\to\pi\Sigma$ channel is left for the future. At this stage, we can therfore not claim strong evidence for the existence of the $P_{03}$ pole at $1514$~MeV. Note that also the PDG does not list a $I(J^P)=0(3/2^+)$ pole in this energy range.
\medskip

\noindent
\underline{$I(J^P)=1(3/2^+)$~} 
In the $P_{13}$ partial wave, two bare $s$-channel states and one phenomenological contact term are included in the fit. As described above, one of the two $s$-channel states moved below the $\bar KN$ threshold to form the $\Sigma(1385)3/2^+$, which is remarkable since no data from the corresponding energy range are included in the fit. The other $P_{13}$ $s$-channel diagram induces the pole at $W_0/\MeV=1603^{+88}_{-14}-i 256^{+0}_{-80}$. 
In addition, we see a third pole in this partial wave at $\Re\,W_0=1568$~MeV, which is, however, quite broad (605~MeV). Besides the established $\Sigma(1385)$ only three 1-start states at higher energies are mentioned by the PDG and only Breit-Wigner parameters are available. It is difficult to identify the two ``above-threshold" poles of our analysis with any of those PDG states. The comparatively large uncertainties of our pole values indicate that they are up to changes once we extend the model to further meson-baryon channels.

\medskip

\noindent
\underline{$I(J^P)=0(3/2^-)$~} 
The $D_{03}$ partial wave features two resonance poles originating from two bare $s$-channel diagrams. The first state is the well-known $\Lambda(1520)3/2^-$ for which we obtain an excellent agreement with the PDG value of the mass: $1517.6^{+1.0}_{-0.7}$~MeV in our study compared to $1517.5\pm 0.4$~MeV PDG. Our width, however, is significantly smaller: $2.9^{+0.8}_{-0.4}$~MeV compared to $15.3\pm 0.9$~MeV PDG value. As in other analyses~\cite{matveev2019}, this state is primarily responsible for the $u$-shape form of the differential cross section data in $K^-p\to K^-p$, $\bar K^0n$ around $W=1520$~MeV (Figs.~\ref{fig:difsigkmpro1}, \ref{fig:difgsigk0n}) and for the peak in the total cross section (Figs.~\ref{fig:totcsp03d03off}, \ref{fig:totcskmpro}).
The second $D_{03}$ state in the current fit moved to lower energies compared to other analyses. Located at $\Re\,W=1540$~MeV it further supports the $u$-shape form of the data distribution which is still present but less pronounced than at $W=1520$~MeV. 

\medskip

\noindent
\underline{$I(J^P)=1(3/2^-)$~} 
Two bare $s$-channel poles are included in the $D_{13}$ partial wave and the 4-star $\Sigma(1670)3/2^-$ is found with fair agreement with the PDG values, although the width is only half the size. No further poles are observed for $\Im\,W< 400$~MeV, i.e. the second bare state moved deep into the complex plane and  cannot be identified with the $\Sigma(1910)3/2^-$, nor can we confirm the existence of any of the low-rated $D_{13}$ resonances listed by the PDG.

\medskip

\noindent
\underline{$I(J^P)=0(5/2^-)$~} 
The pole content in the $D_{05}$ partial wave in our analysis differs from other analyses. We see no indications of the 4-star $\Lambda(1830)5/2^-$ but find a broad pole with larger uncertainties in the mass range of the $\Lambda(2080)5/2^-$, which was first observed in the BnGa analysis of Ref.~\cite{sarantsev2019}. It is, however, significantly broader than the PDG state.

\medskip

\noindent
\underline{$I(J^P)=1(5/2^-)$~} 
The 4-star $\Sigma(1775)5/2^-$ has strong influence in the $\pi\Lambda$ channel. This was also found in the ANL/Osaka~\cite{Kamano:2015hxa} and BnGa~\cite{sarantsev2019} analyses. Our pole position is close to the PDG value.
We include a second bare $s$-channel pole in this partial wave which improves the fit result around $W=1530$ to $1600$~MeV for the $\pi\Lambda$ and $\pi\Sigma$ channels. This pole, situated at $W_0/\MeV=1534^{+6}_{-2}-i 105^{+3}_{-5}$, has no PDG equivalent.

\medskip

\noindent
\underline{$I(J^P)=0(5/2^+)$~} 
We find the 4-star $\Sigma(1820)5/2^+$ at a similar pole position as other groups: $W_0=1805^{+2}_{-4}-i17^{+2}_{-2}$~MeV in our analysis compared to $W_0=1818\pm 7-i39^{+2}_{-1}$~MeV in the PDG tables. We observe the same behavior as pointed out by the BnGa group~\cite{matveev2019}: the $\Sigma(1820)5/2^+$ induces the $w$-like distribution of the $\bar K^0n$ differential cross section over a broad energy range around $W=1810$~MeV. No additional states are found in this partial wave.

\medskip

\noindent
\underline{$I(J^P)=1(5/2^+)$~} 
We include one bare $s$-channel state in the $F_{15}$ partial wave, but the pole moved deep into the complex plane and its identification with the $\Sigma(1915)$5/2$^+$ would be speculative. According to the PDG tables, the coupling of the latter resonance to the channels considered by us is rather small, which could explain the deviating pole position in the present study. The 3-star $\Lambda(2110)5/2+$ is not found in our analysis, but it is also slightly above the considered energy region.
\medskip

\noindent
\underline{$I(J^P)=0(7/2^+, \,7/2^-)$~} 
No resonances are found, while the impact of bare $s$-channel poles in the $F_{07}$ and $G_{07}$ partial wave was tested, but rejected by the fit: no significant improvement in the data description could be observed. However, this does not rule out the existence of resonances in those partial waves, e.g. the 4-star $\Lambda(2100)7/2-$, since they might be significant once the model is extended to higher energies.
\medskip

\noindent
\underline{$I(J^P)=1(7/2^+)$~} 
The $F_{17}$ partial wave is interesting insofar as one of the two observed poles is dynamically generated. The two poles lie in the same energy range at $\Re\,W_0=1735\,\MeV$ and $1827$~MeV with moderate imaginary parts and moderate uncertainties.  We identify the higher pole with the 4-star $\Sigma(2030)7/2^+$ because it has a similar width. The $F_{17}$ wave has some influence on the forward (backward) angles of the $\pi\Sigma$ ($\pi\Lambda$) differential cross sections in the energy range of 1700 to 1900~MeV.

\medskip

\noindent
\underline{$I(J^P)=1(7/2^-)$~} 
While we include one bare $s$-channel pole in the $G_{17}$ wave, it has moved deep into the complex plane. Thus, at the current stage, we cannot claim further evidence for the significance of the 1-star $\Sigma(2100)7/2^-$.

\section{Conclusion}
We have extended the Jülich-Bonn dynamical coupled-channel model to the strangeness $S=-1$ sector. Adapting the theoretical formalism of the $\pi N$ model to $\bar KN$ reactions using SU(3) symmetry, we have performed a combined analysis of the reactions $K^-p\to K^-p$, $\bar K^0n$, $\pi^0\Lambda$, $\pi^-\Sigma^+$, , $\pi^0\Sigma^0$ and $\pi^+\Sigma^-$ considering differential and total cross section plus recoil polarization data. In addition, we included the recent update of the kaonic hydrogen energy shift and width from the SIDDHARTA experiment to determine the $K^-p$ scattering length. We achieve good agreement with unitarized CHPT calculations. Based on the fit result we have determined the $\Lambda^*$ and $\Sigma^*$ resonance spectrum up to $J=7/2$ and $W< 2$~GeV in terms of pole positions on the unphysical Riemann sheet of the scattering amplitude. While we obtain comparable values for some states, others differ significantly, reflecting the incomplete data base. We have also searched for poles below the $\bar KN$ threshold, i.e. in an energy region that is not covered by experimental data in the current study. As in many other studies, we see two states in the $I(J^P)=0(1/2^-)$ partial wave: the $\Lambda(1405)$ and the $\Lambda(1380)$. In addition we also observe a state in the $I(J^P)=1(1/2^-)$ wave, which we identify with the $\Sigma(1430)$ predicted by unitarized CHPT studies.

In a future update of the present study, we plan to extend the model to further channels as, e.g., $\eta\Lambda$, $\eta\Sigma$ or $K\Xi$, and energies beyond $W=2$~GeV and to include photoproduction data covering the $\Lambda(1405)$ energy range.

\acknowledgments
We thank Zhi-Hui Guo for his contribution to the project in the early stages. We thank Christoph Hanhart for valuable discussions.
The authors gratefully acknowledge computing time on the supercomputer JURECA~\cite{JURECA} at Forschungszentrum J\"ulich under grant no. ``baryonspectro". 
This work is supported  by the Deutsche Forschungsgemeinschaft (DFG, German Research Foundation) as part of the CRC 1639 NuMeriQS–project no.~511713970, by the DFG and NSFC through the Sino-German CRC 110 and under Germany's Excellence Strategy - EXC 3107/1 - 533766364.
Further support by the CAS through a President’s International Fellowship Initiative (PIFI) (Grant No. 2018DM0034) is acknowledged. 
This work is also supported by the Deutsche Forschungsgemeinschaft (DFG, German Research Foundation) – 491111487.
The work of MM was further funded through the Heisenberg Programme by the Deutsche Forschungsgemeinschaft (DFG, German Research Foundation) – 532635001

\clearpage
\appendix
\input{_appendix}

\clearpage
\bibliography{bib_KbarN_JuBo}


\end{document}

%% file: _appendix.tex
\section{Fit results}
\label{app:fit_results}

\begin{figure}
\includegraphics[width=0.482\textwidth]{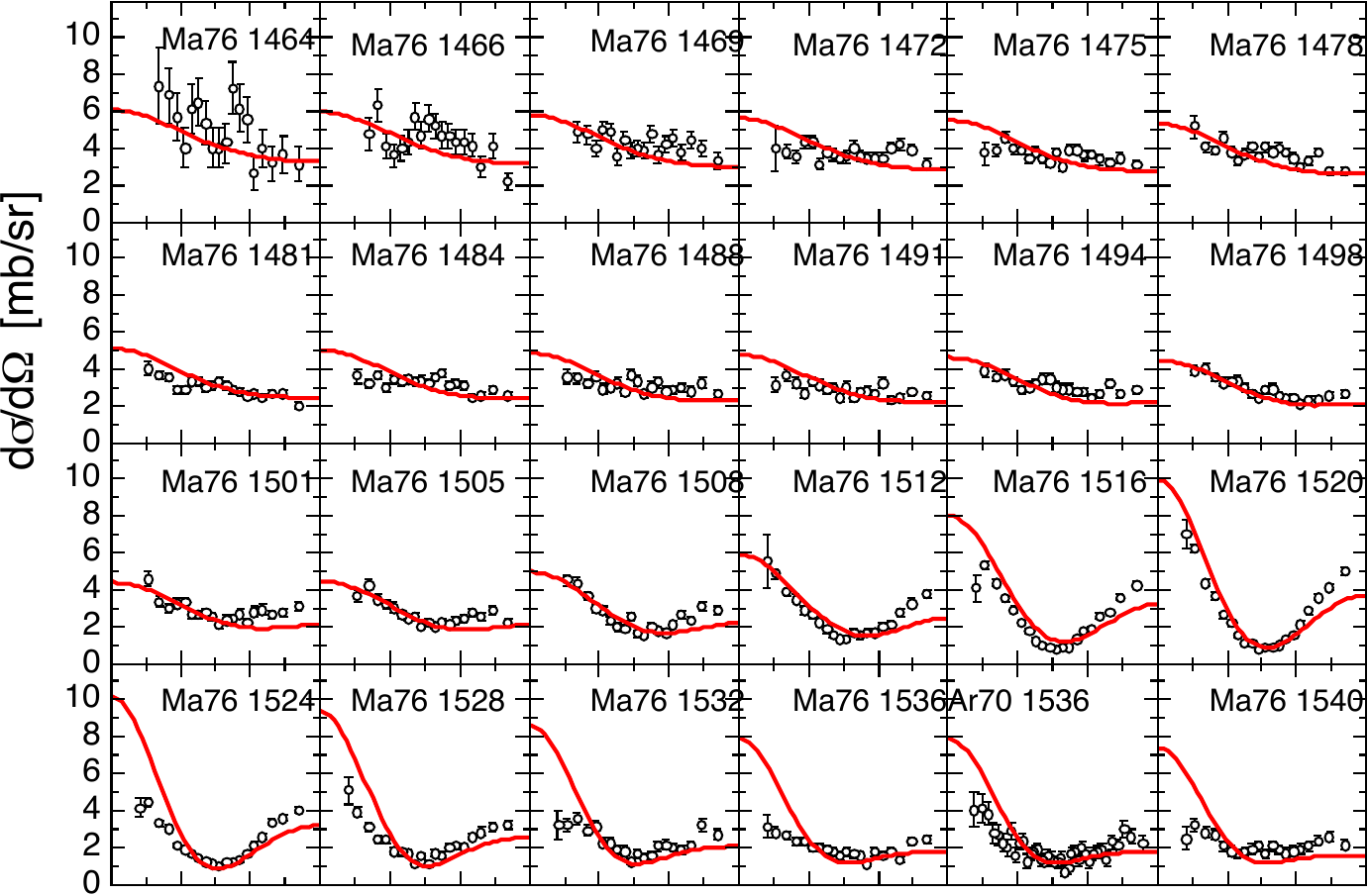}\\
\vspace*{-0.13cm}
\includegraphics[width=0.482\textwidth]{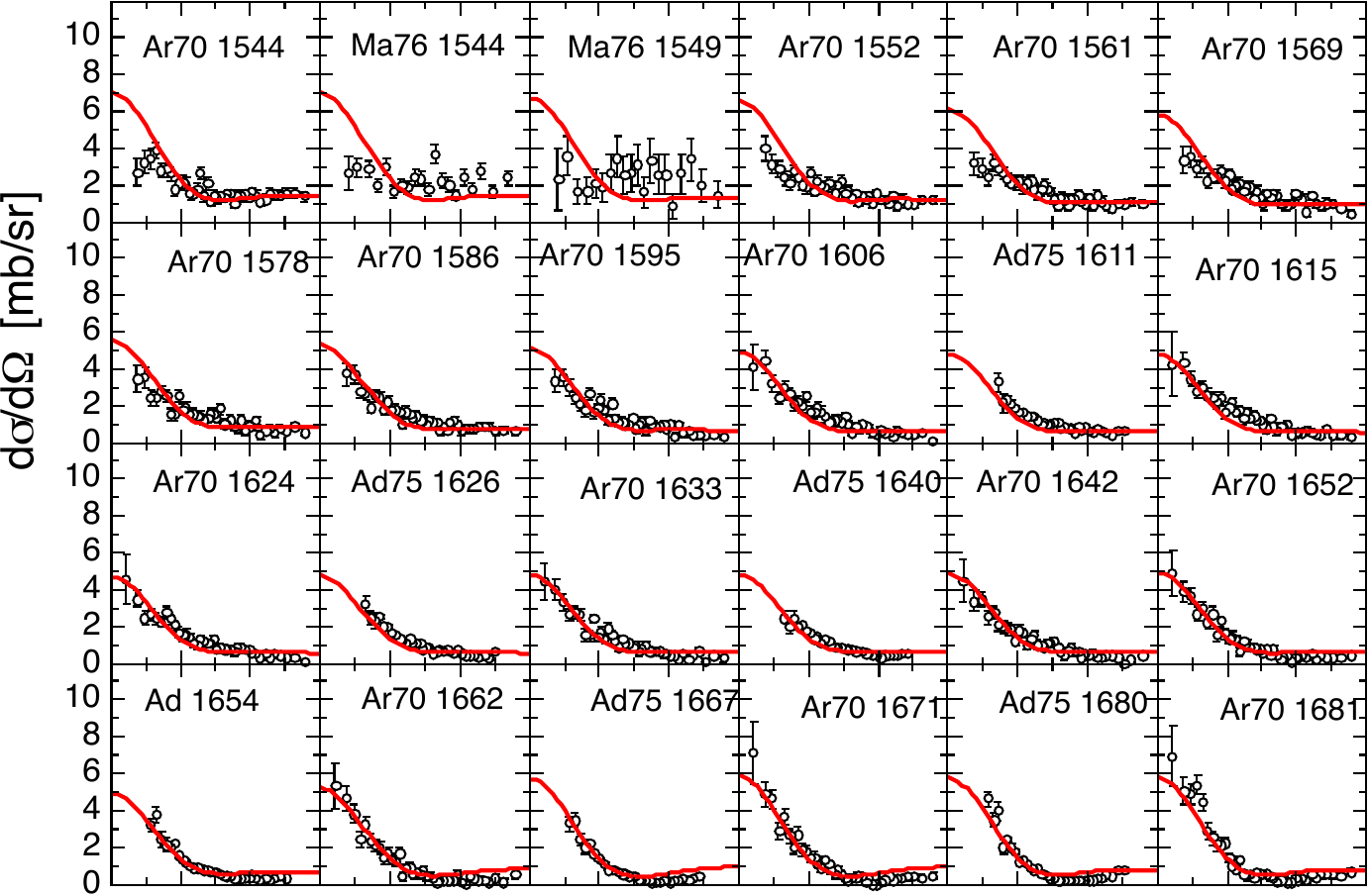}\\
\vspace*{-0.13cm}
\includegraphics[width=0.482\textwidth]{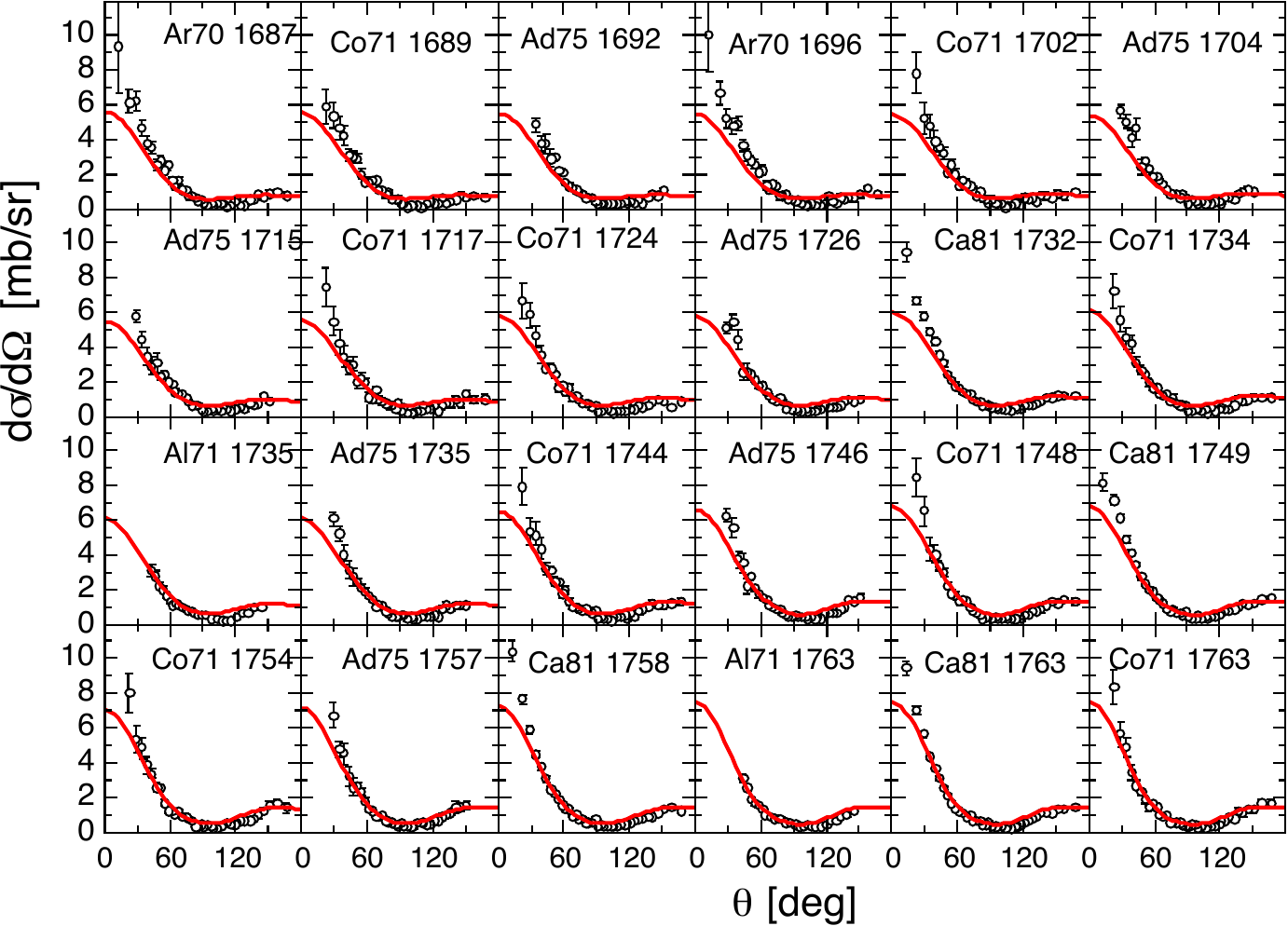}
\caption{Differential cross section for the reaction $K^-p\to K^-p$. The numbers in the individual plots denote the scattering energy $W$ in MeV. Data: Ma76~\cite{mast1976}, Ar70~\cite{armenteros1970}, Ad75~\cite{Adams:1975mg}, Co71~\cite{conforto1971}, Ca81~\cite{cameronNewHighStatistics1981}, Al71~\cite{albrowElasticScatteringNegative1971}, Alm70~\cite{andersson-almehed1970}, Ba76~\cite{barber1976}, Gr75~\cite{griselin1975}, Da68~\cite{daum1968},  Bax73~\cite{baxter1973}.  } 
\label{fig:difsigkmpro1}     
\end{figure}

\begin{figure}
\hspace*{0.02cm}\includegraphics[width=0.48\textwidth]{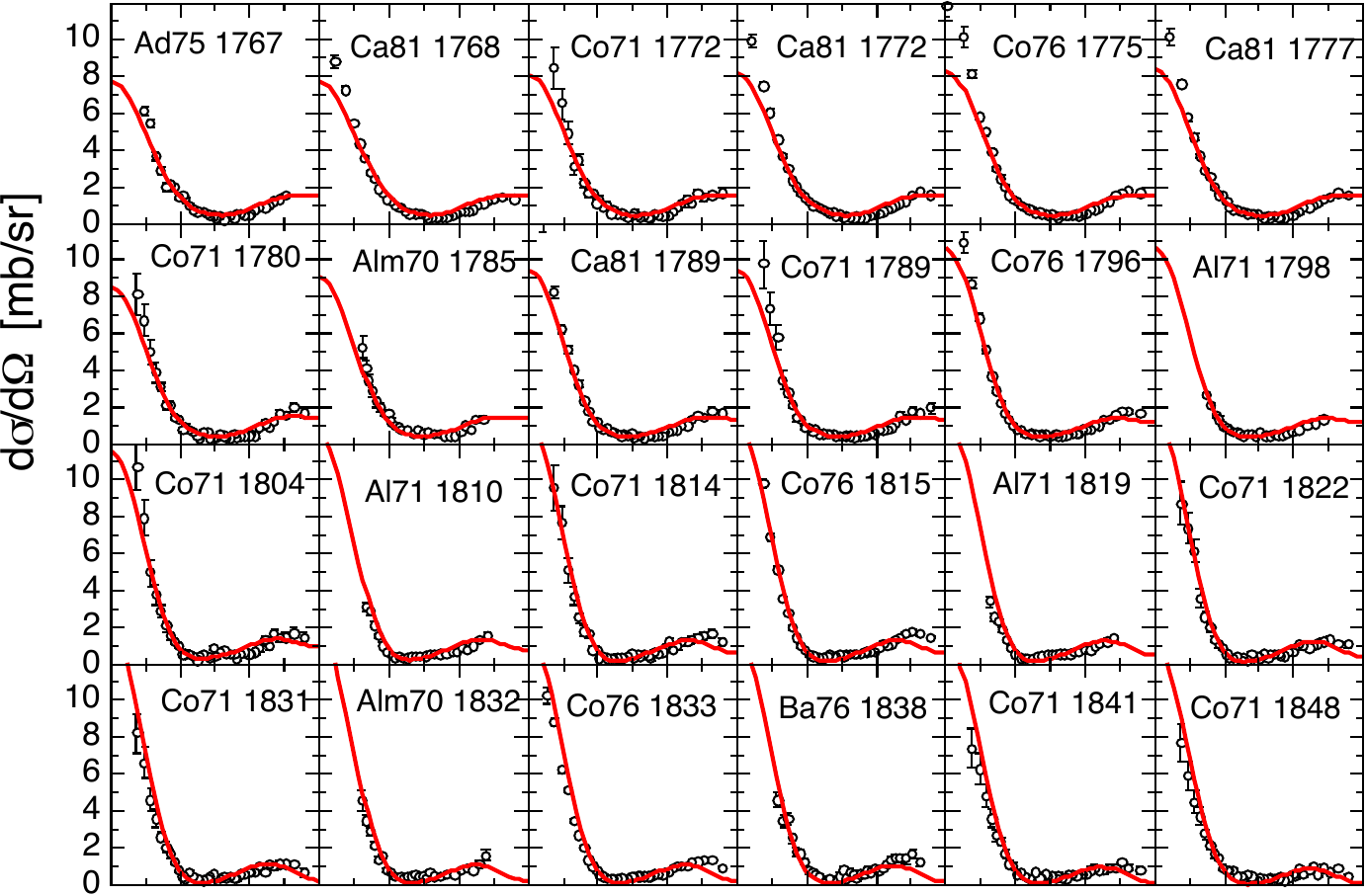}\\
\vspace*{-0.13cm}
\hspace*{0.02cm}\includegraphics[width=0.48\textwidth]{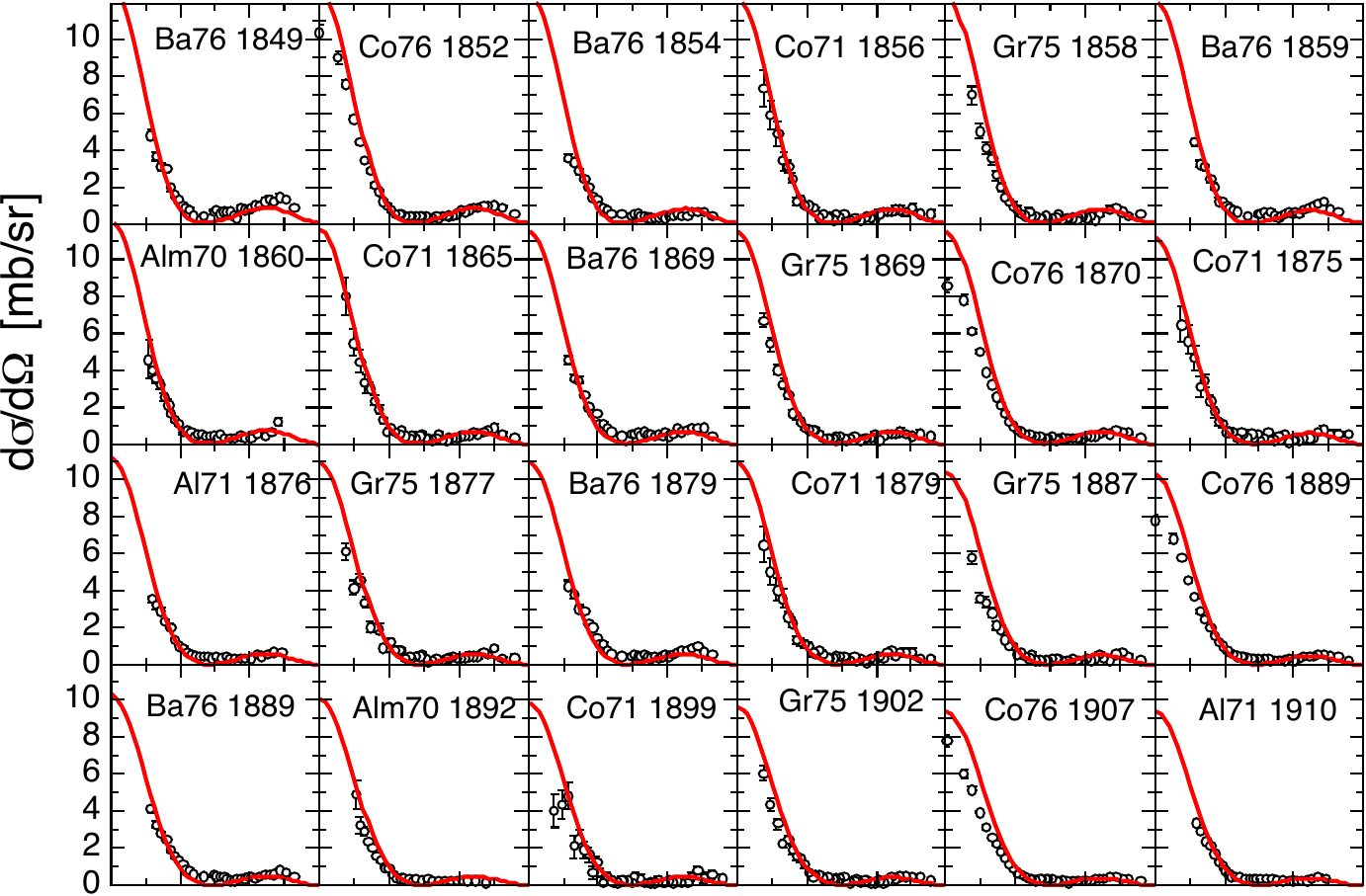}\\
\vspace*{-0.13cm}
\hspace*{0.02cm}\includegraphics[width=0.48\textwidth]{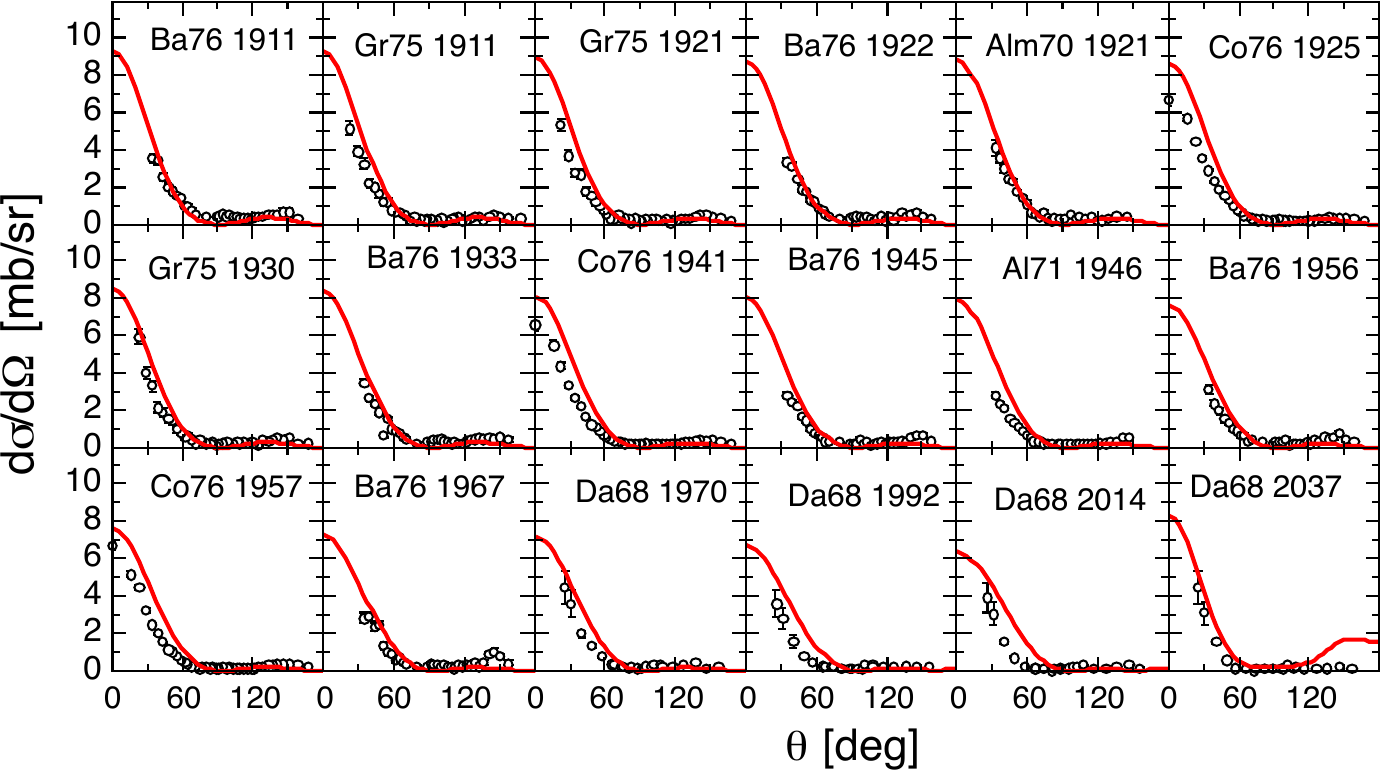}\\
\caption{Differential cross section for $K^-p\to K^-p$ cont. The numbers in the individual plots denote the scattering energy $W$ in MeV. Only data up to $W\leq 2$~GeV are included in the fit. Data: c.f. Fig~\ref{fig:difsigkmpro1}.  } 
\label{fig:difsigkmpro2}     
\end{figure}

\begin{figure*}
 \includegraphics[width=0.482\textwidth]{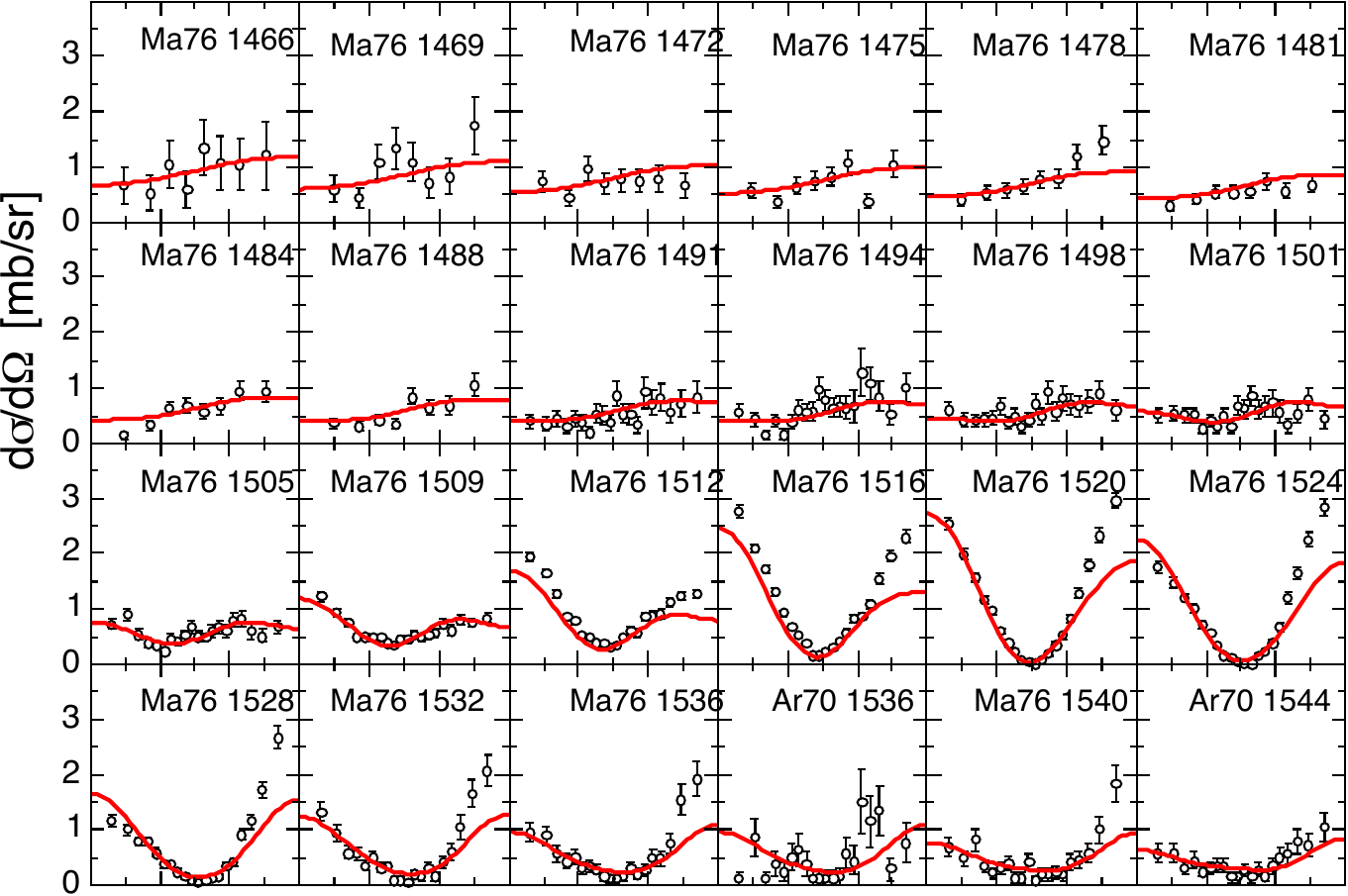}
 \hspace*{0.02cm}\includegraphics[width=0.48\textwidth]{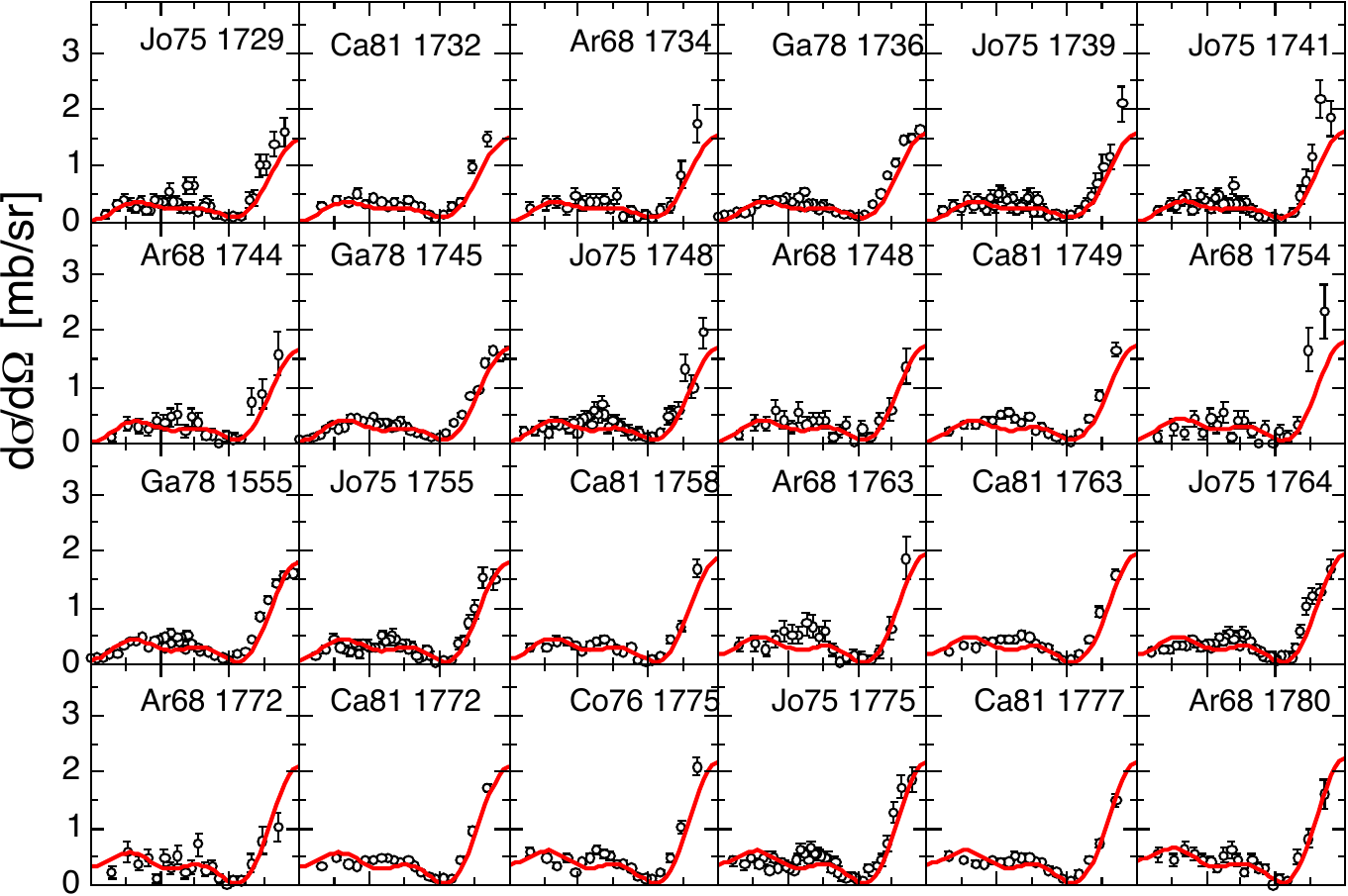}\\
 \vspace*{-0.13cm}
 \includegraphics[width=0.482\textwidth]{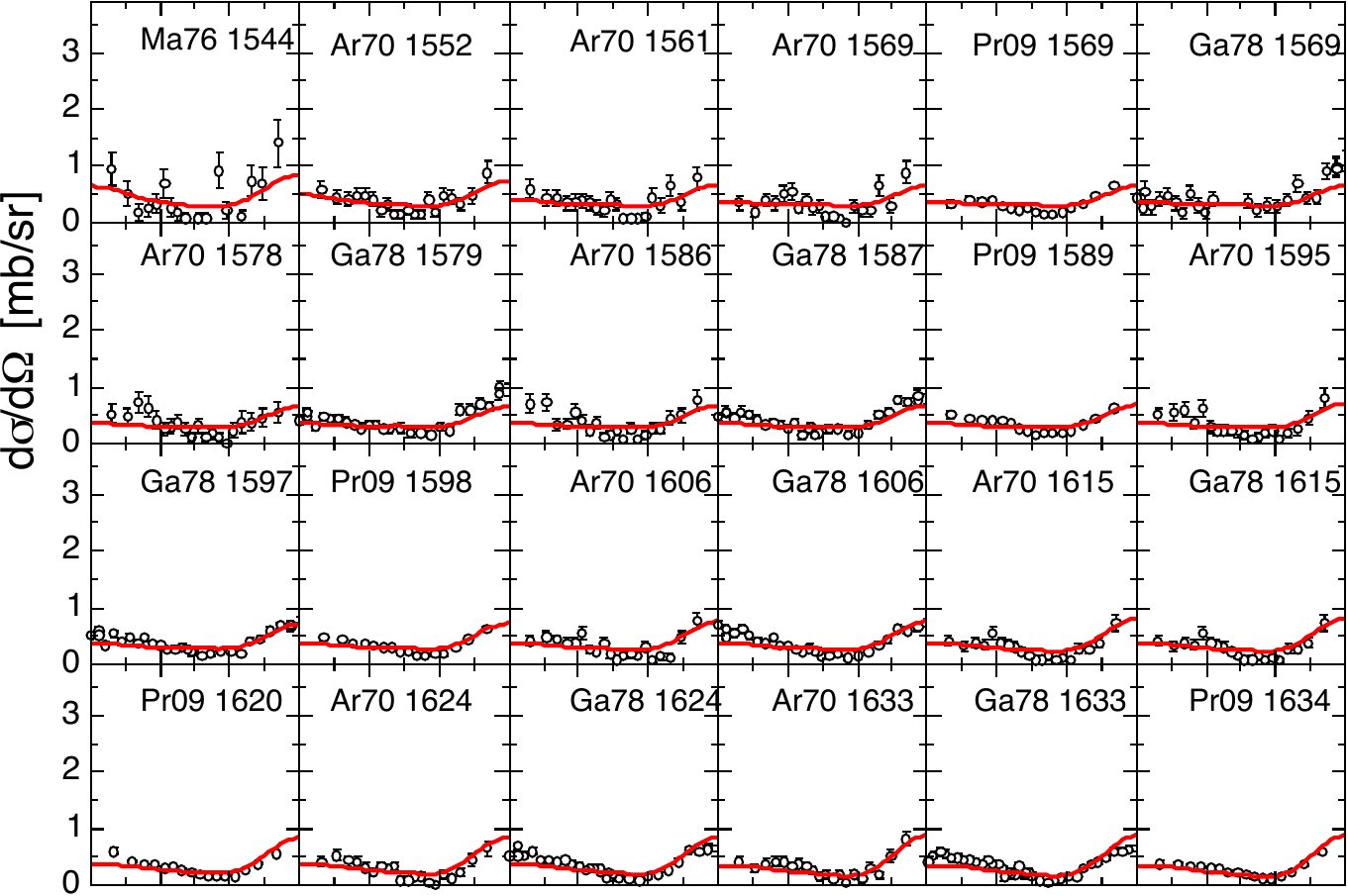}
 \hspace*{0.02cm}\includegraphics[width=0.48\textwidth]{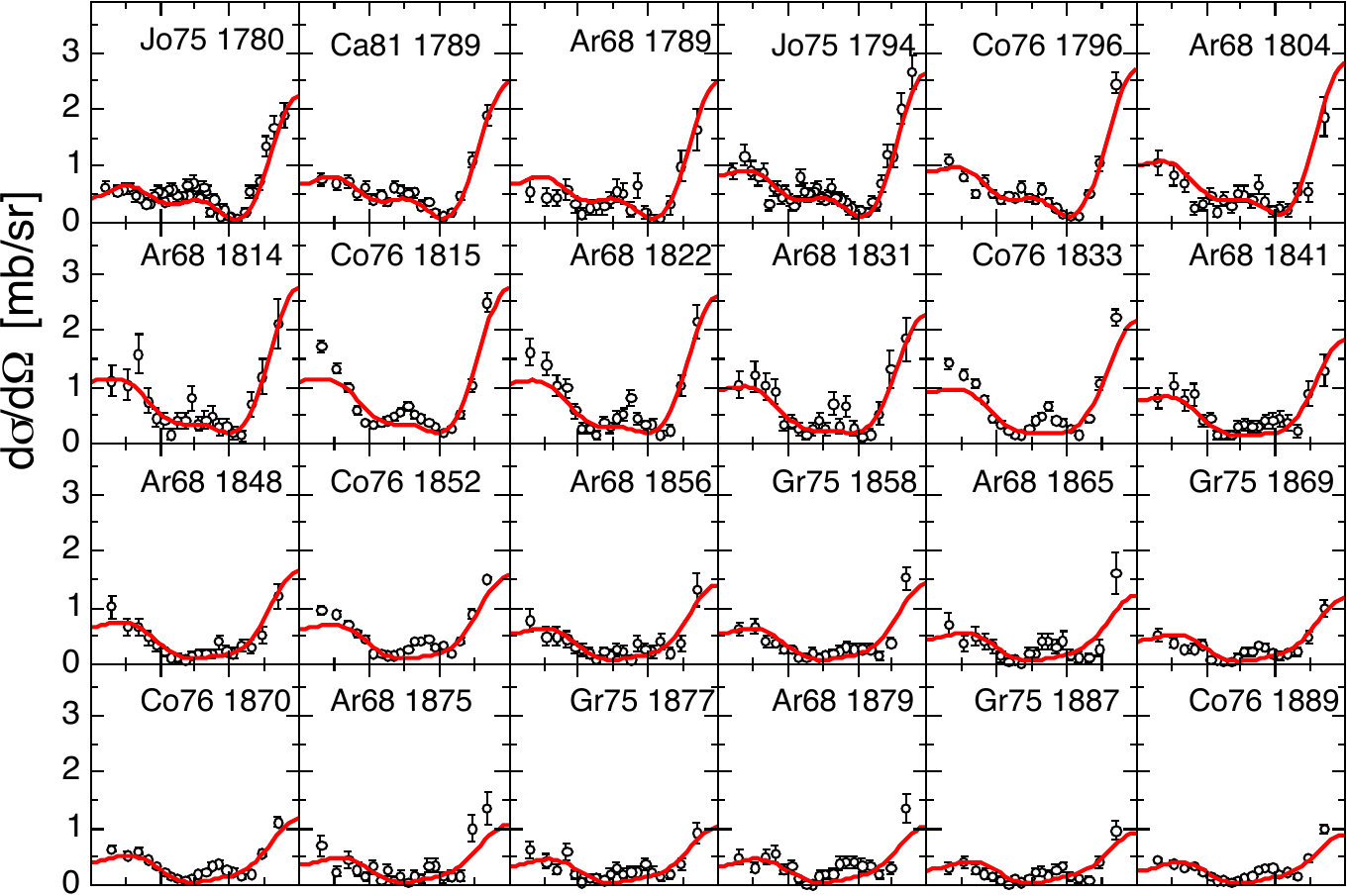}\\
 \vspace*{-0.13cm}
 \includegraphics[width=0.482\textwidth]{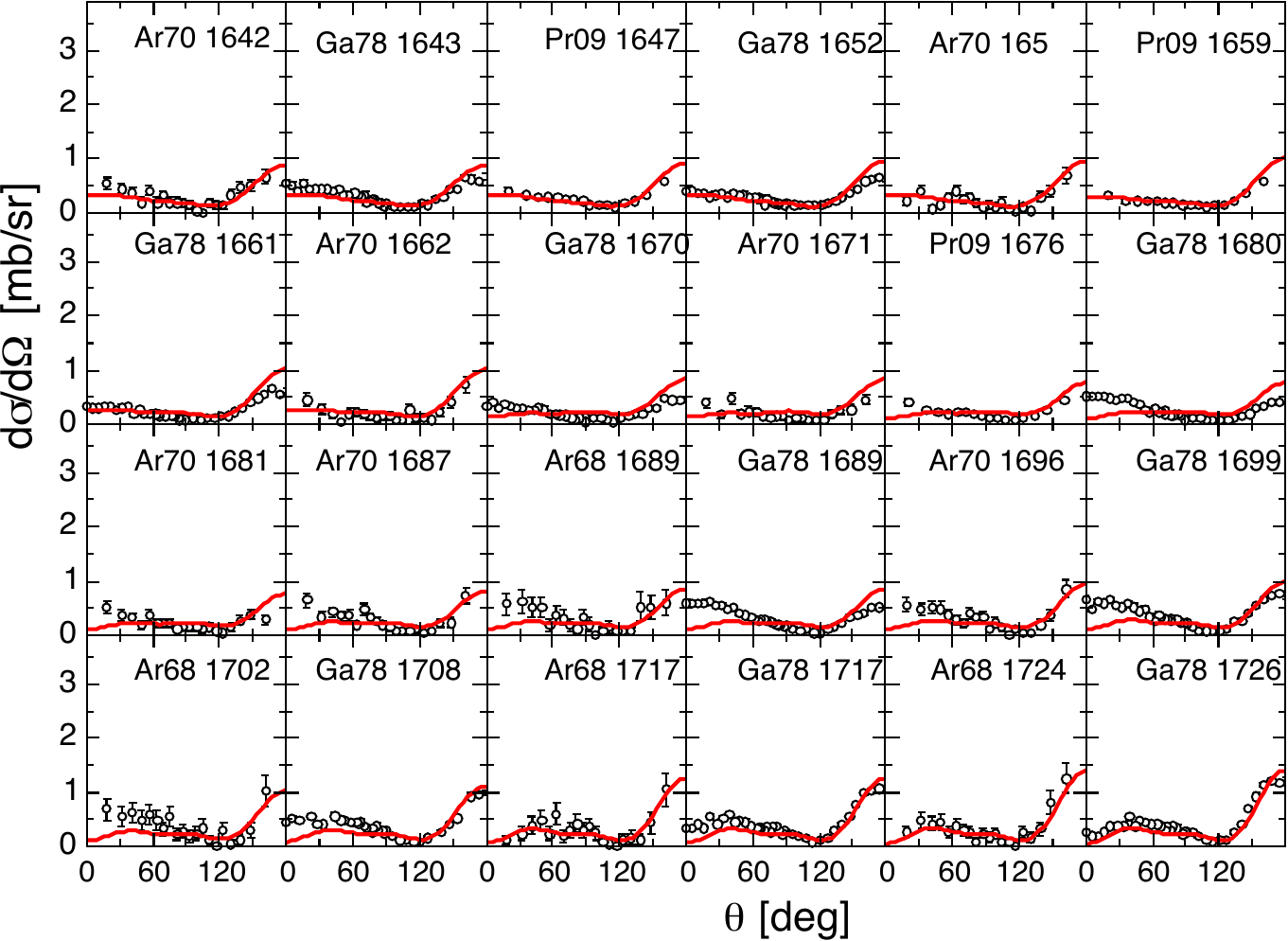}
 \hspace*{0.02cm}\includegraphics[width=0.48\textwidth]{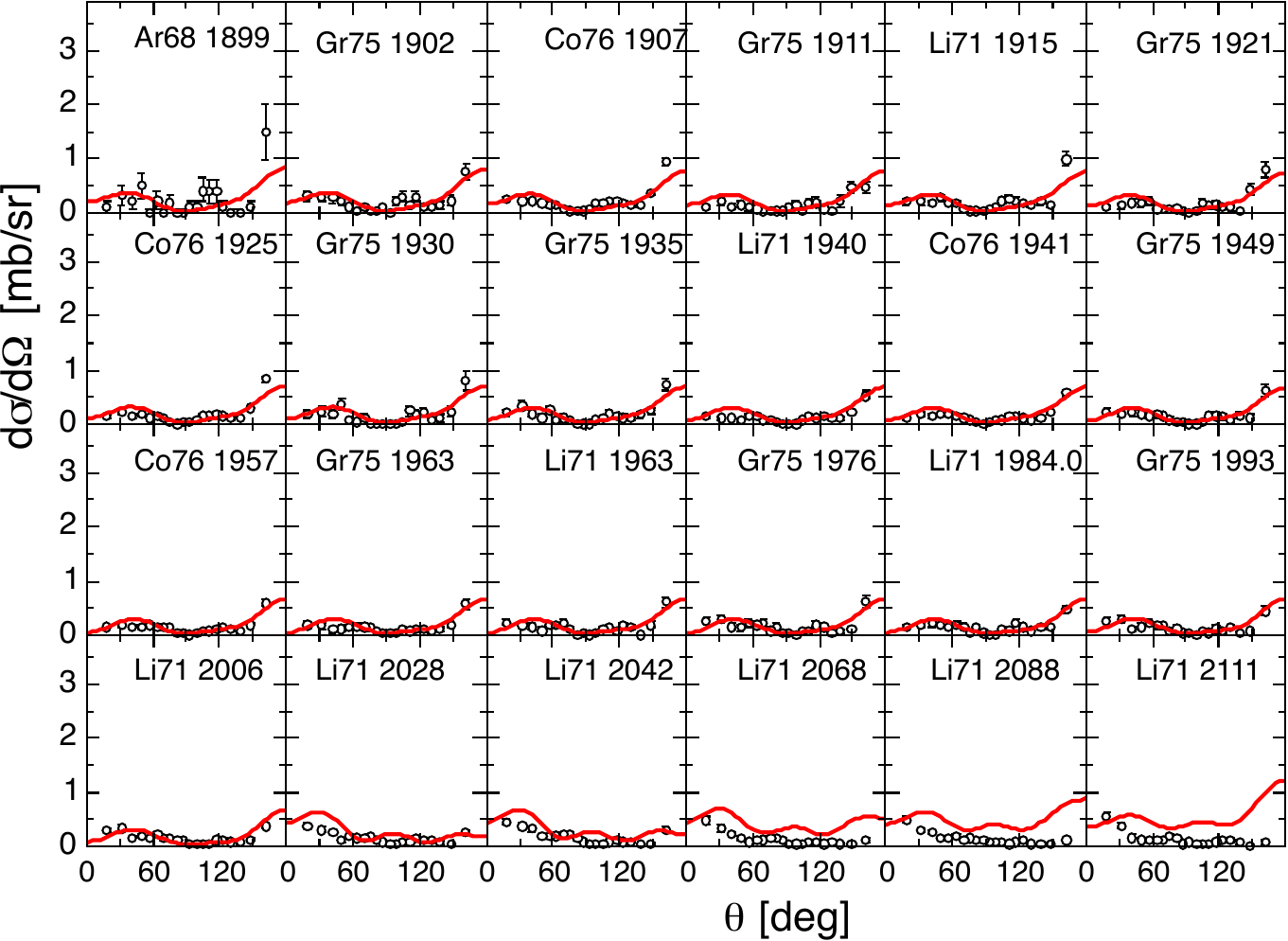}\\
 \caption{Differential cross section for $K^-p\to \bar K^0n$. The numbers in the individual plots denote the scattering energy $W$ in MeV. Only data up to $W\leq 2$~GeV are included in the fit. Data: Ma76~\cite{mast1976}, Ar70~\cite{armenteros1970}, Pr09~\cite{prakhov2009}, Ga78~\cite{alston-garnjost1978}, Ar68~\cite{armenteros1968}, Jo75~\cite{jones1975},  Ca81~\cite{cameronNewHighStatistics1981}, Co76~\cite{confortoReactions096GeV1355GeV1976}, Gr75~\cite{griselin1975}, Li71~\cite{litchfield1971}.        }
 \label{fig:difgsigk0n}     
 \end{figure*}

\begin{figure}
\begin{center}
\includegraphics[width=1\linewidth]{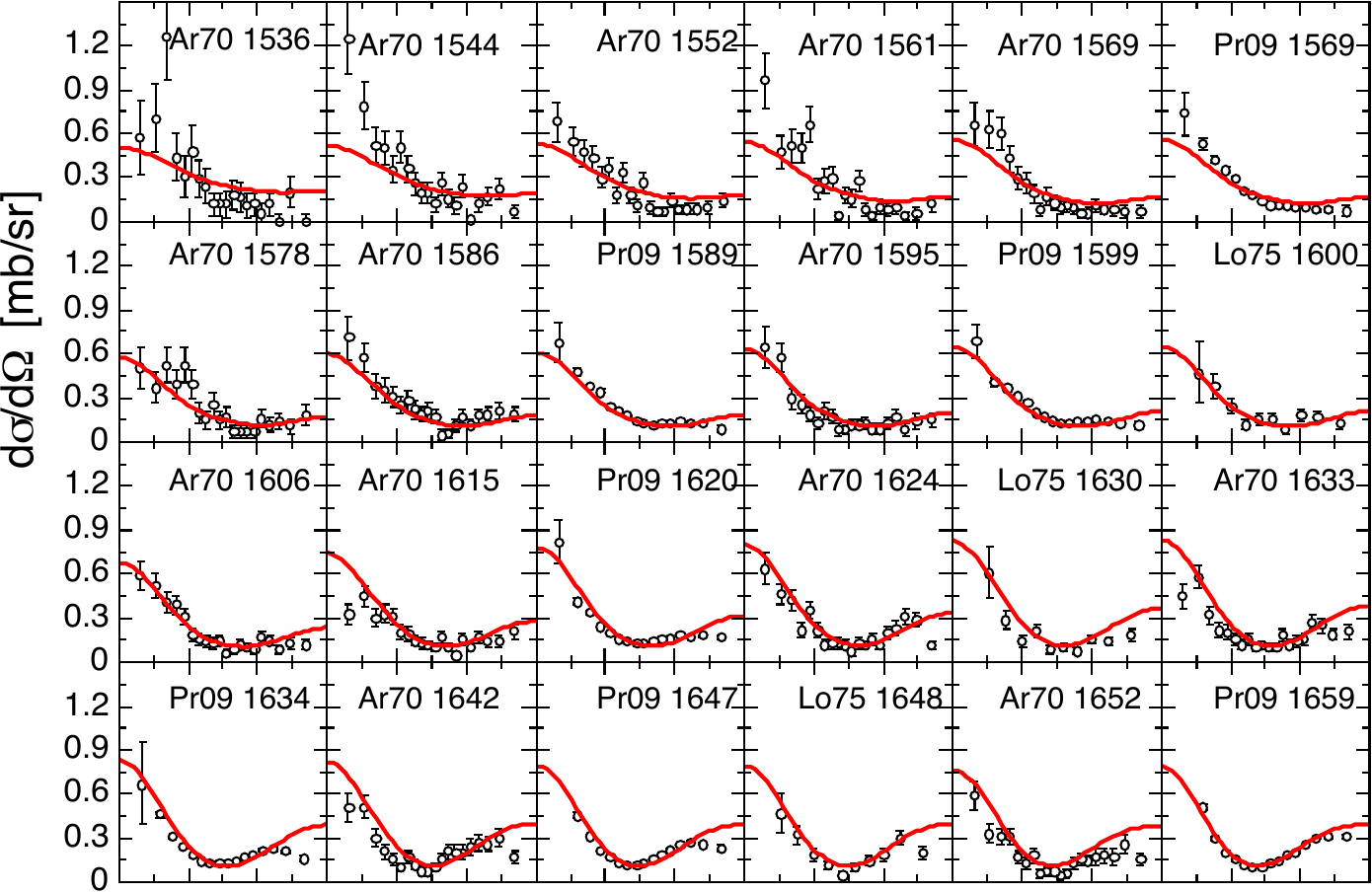}\\
\vspace*{-0.12cm}
\includegraphics[width=1\linewidth]{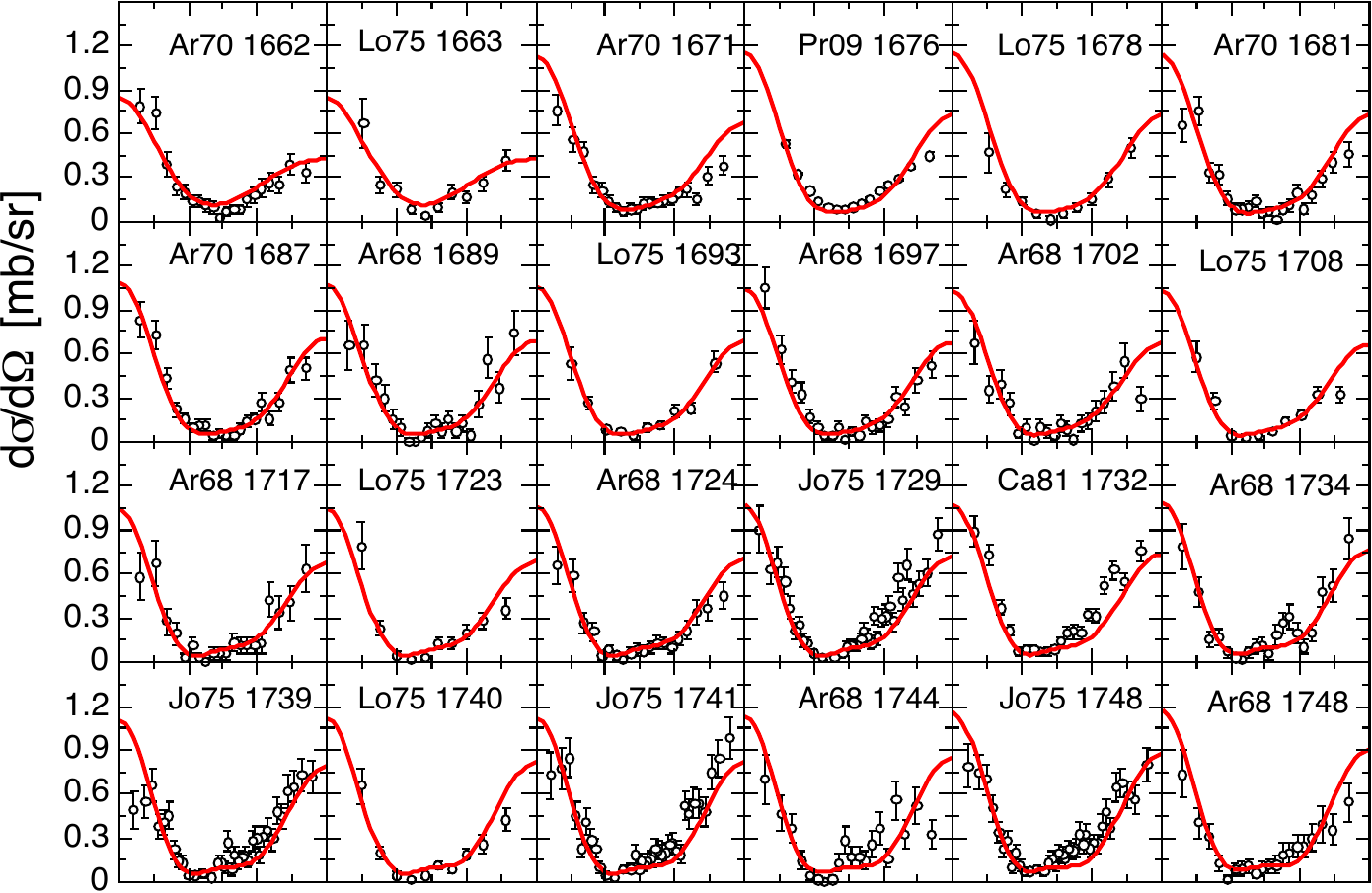}\\
\vspace*{-0.12cm}
\includegraphics[width=1\linewidth]{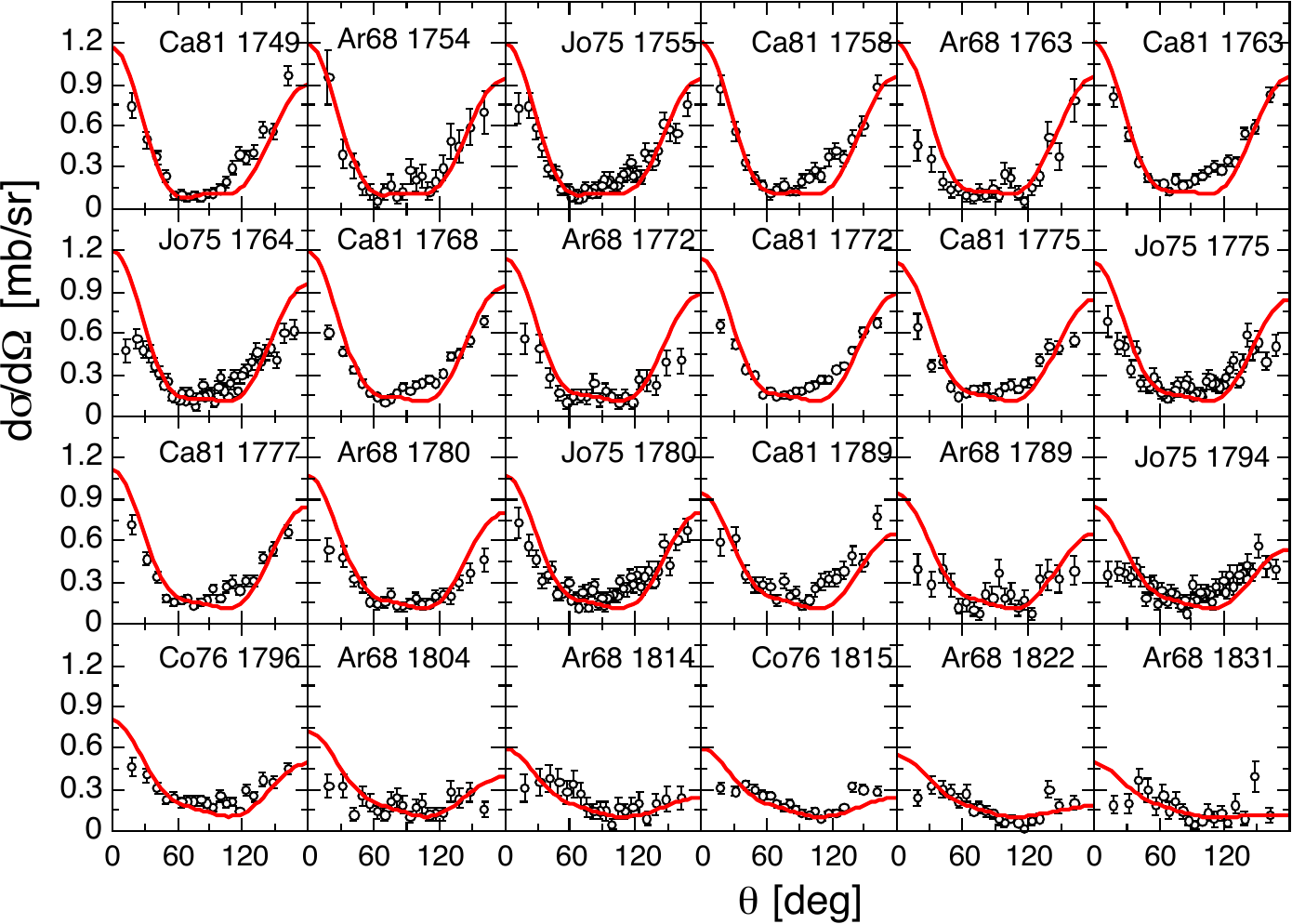}
\end{center}
\caption{Differential cross section for $K^-p\to \pi^0\Lambda$. The numbers in the individual plots denote the scattering energy $W$ in MeV. Data: Ar70~\cite{armenteros1970}, Pr09~\cite{prakhov2009}, Lo75~\cite{london1975}, Ar68~\cite{armenteros1968}, Ca81~\cite{cameronNewHighStatistics1981}, Co76~\cite{confortoReactions096GeV1355GeV1976}, Gr75~\cite{griselin1975}, Ber70~\cite{berthon1970}, Be75~\cite{debellefon1975}.   }
\label{fig:difsigpi0l1}     
\end{figure}

\begin{figure}
\begin{center}
\includegraphics[width=1\linewidth]{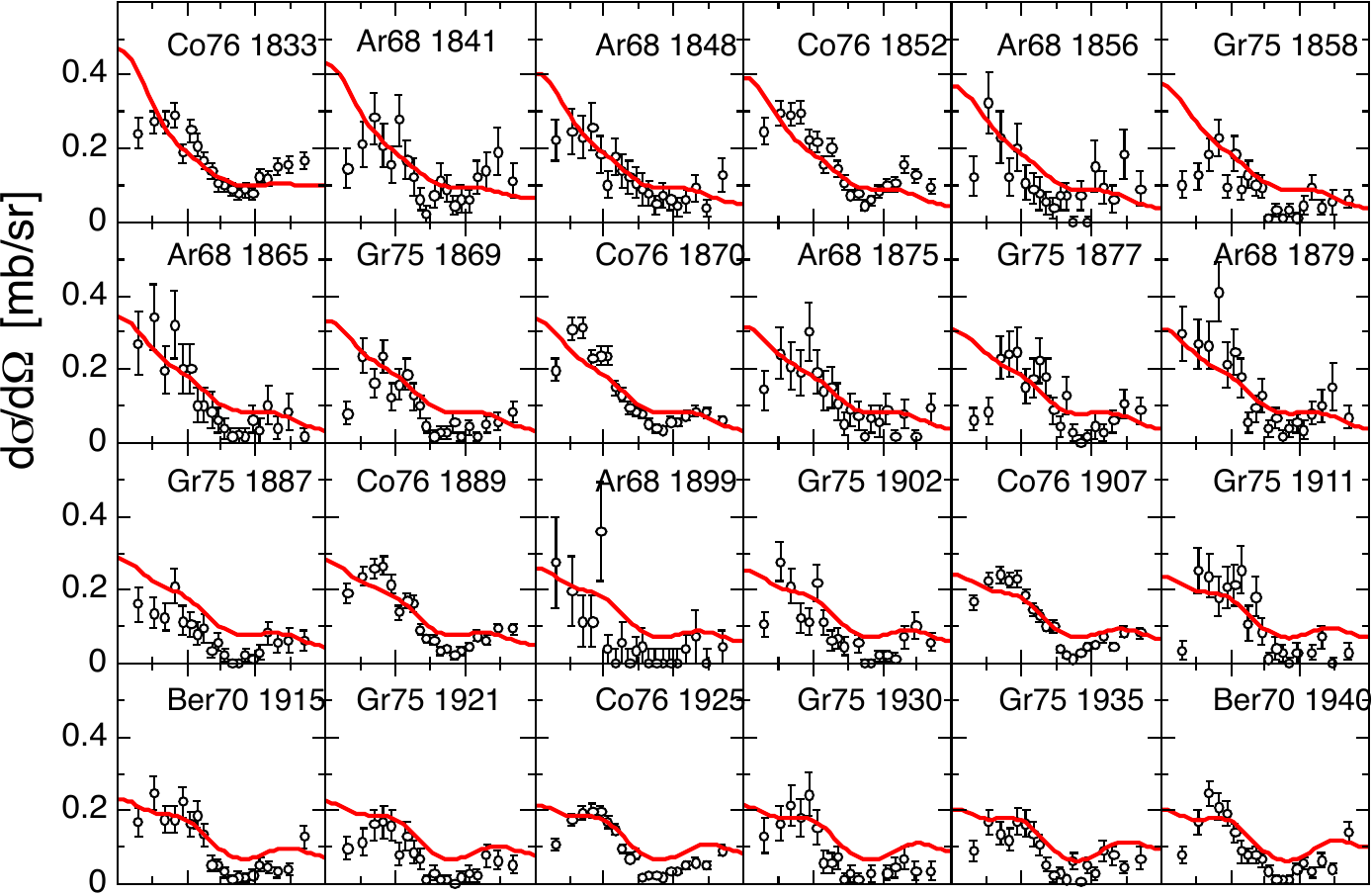}\\
\vspace*{-0.12cm}
\includegraphics[width=1\linewidth]{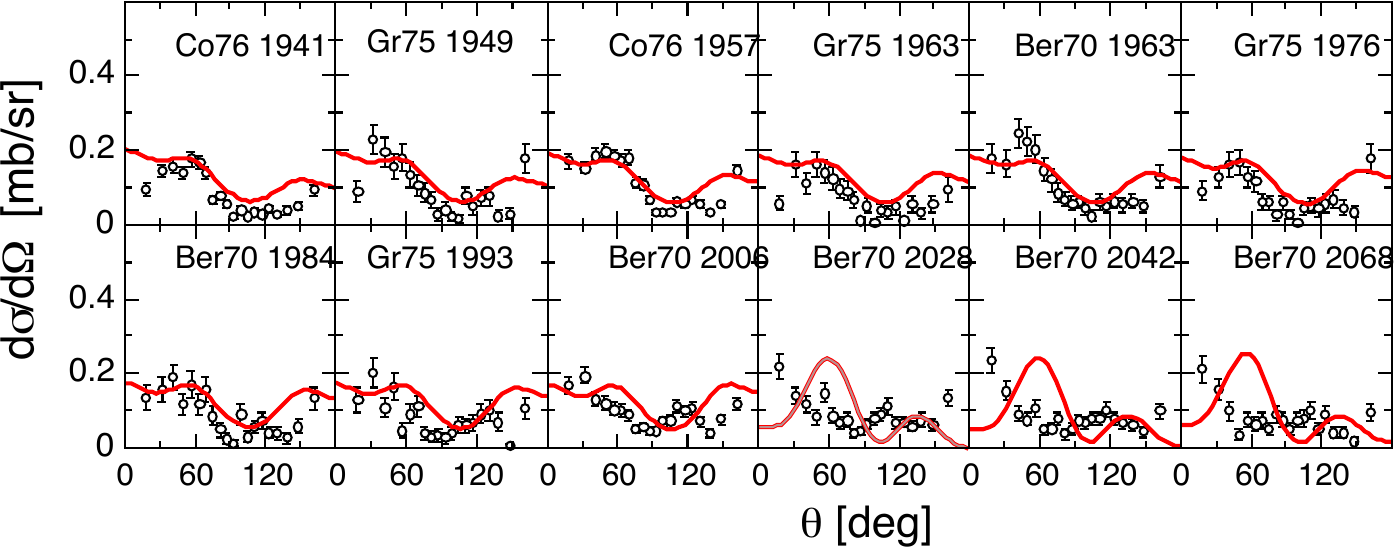}
\end{center}
\caption{Differential cross section for $K^-p\to \pi^0\Lambda$ cont. The numbers in the individual plots denote the scattering energy $W$ in MeV. Only data up to $W\leq 2$~GeV are included in the fit. Data: c.f. Fig~\ref{fig:difsigpi0l1}.}
\label{fig:difsigpi0l2}     
\end{figure}

\begin{figure}
\begin{center}
\includegraphics[width=1\linewidth]{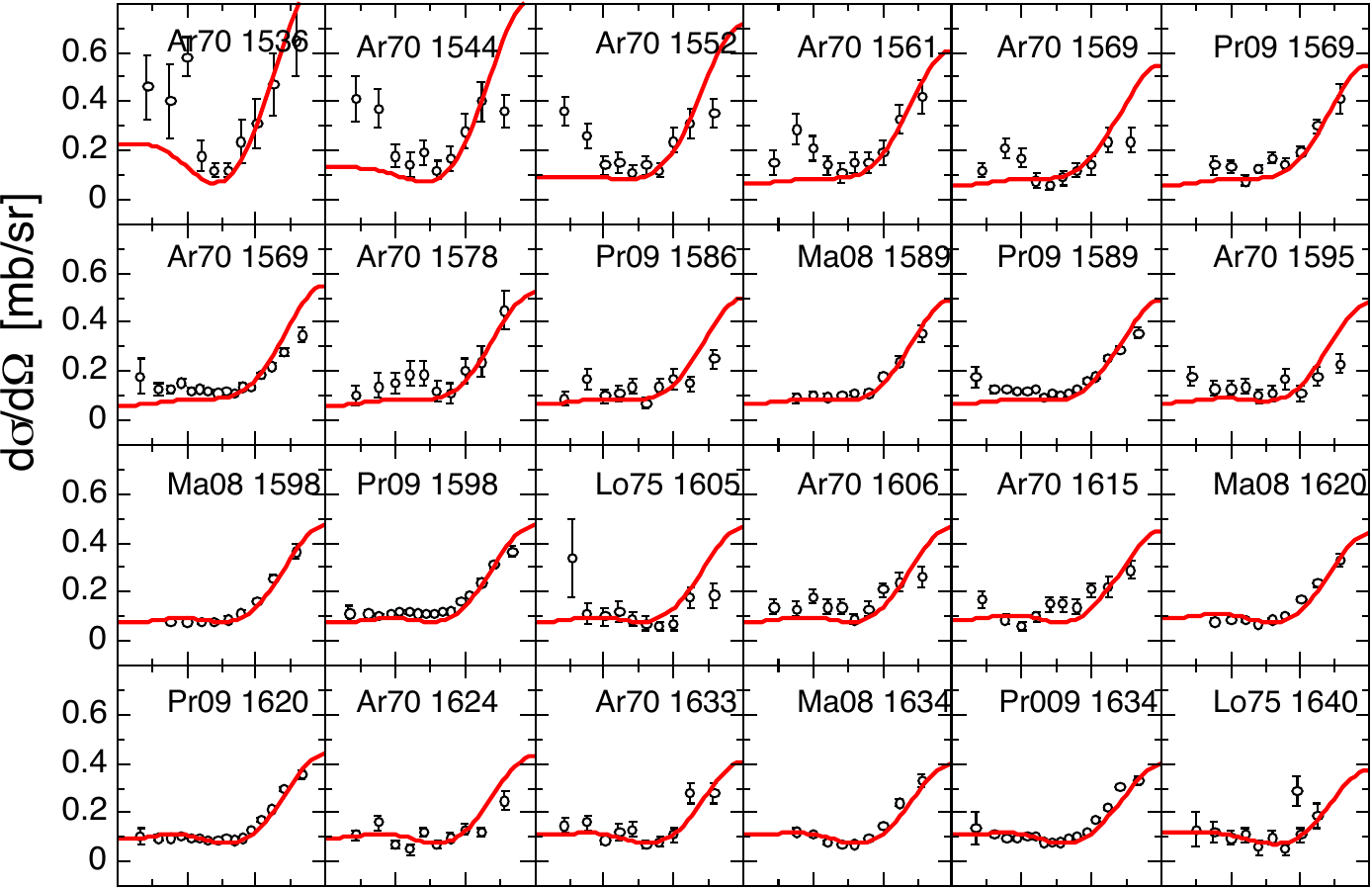}\\
\vspace*{-0.05cm}
\includegraphics[width=1\linewidth]{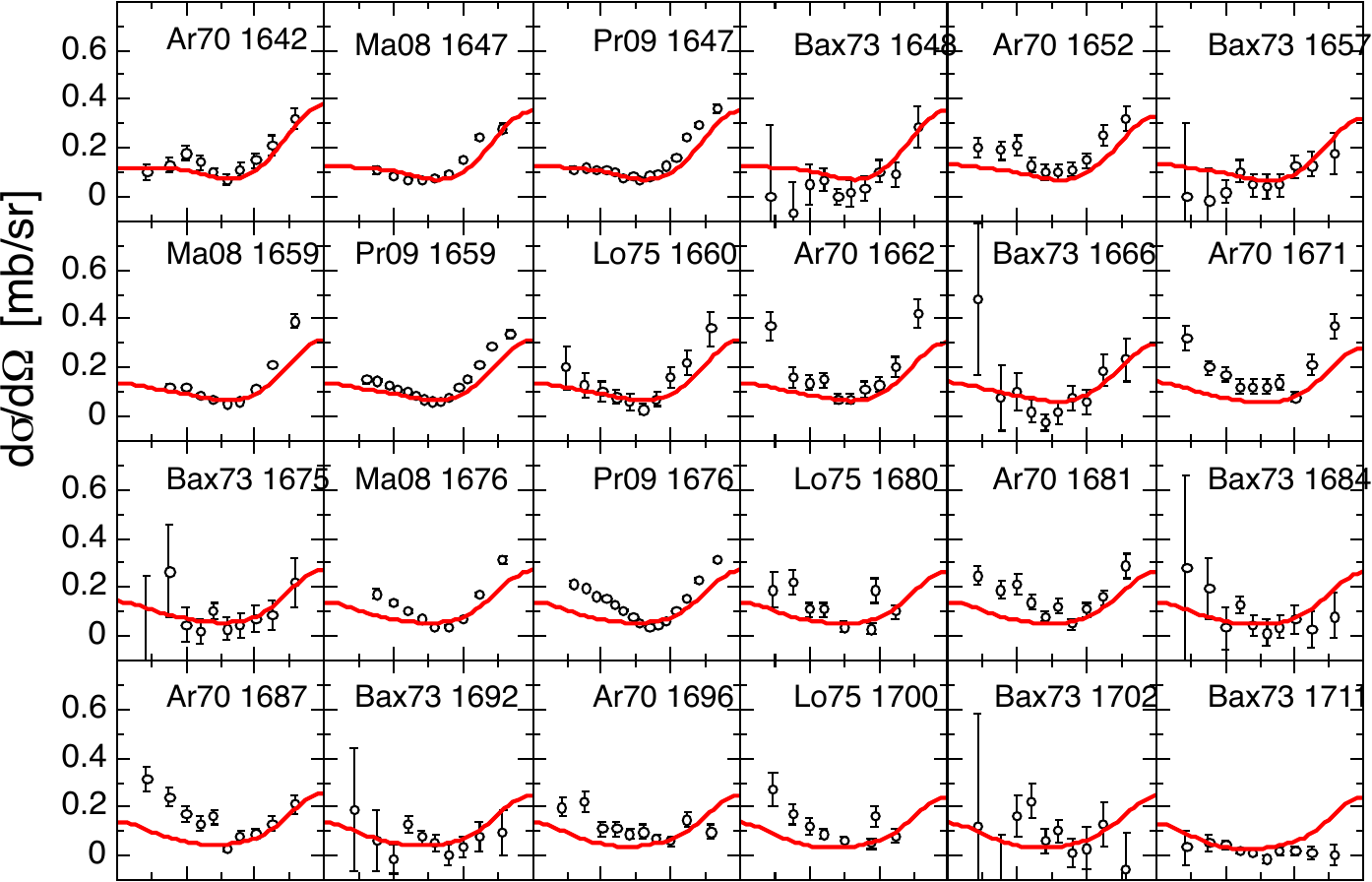}\\
\vspace*{-0.05cm}
\includegraphics[width=1\linewidth]{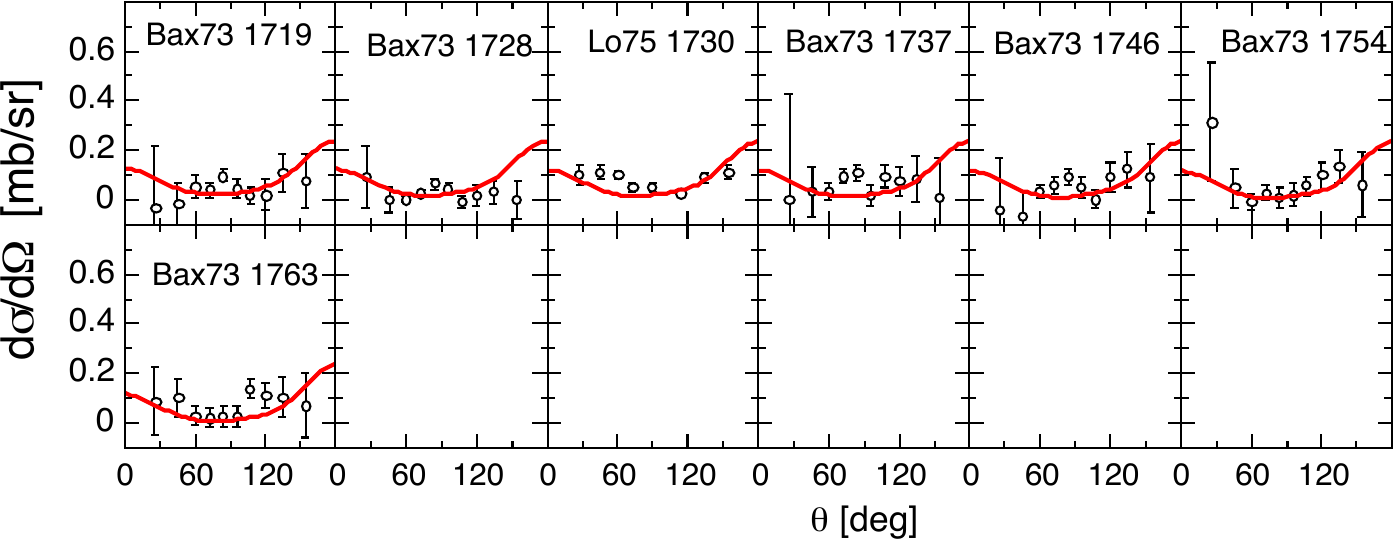}
\end{center}
\caption{Differential cross section for the reaction $K^-p\to \pi^0\Sigma^0$. The numbers in the individual plots denote the scattering energy $W$ in MeV. Data: Ar70~\cite{armenteros1970}, Ma08~\cite{manweiler2008}, Pr09~\cite{prakhov2009},  Lo75~\cite{london1975}, Bax73~\cite{baxter1973}.    }
\label{fig:difsigpi0s0}     
\end{figure}

\begin{figure}
\includegraphics[width=0.482\textwidth]{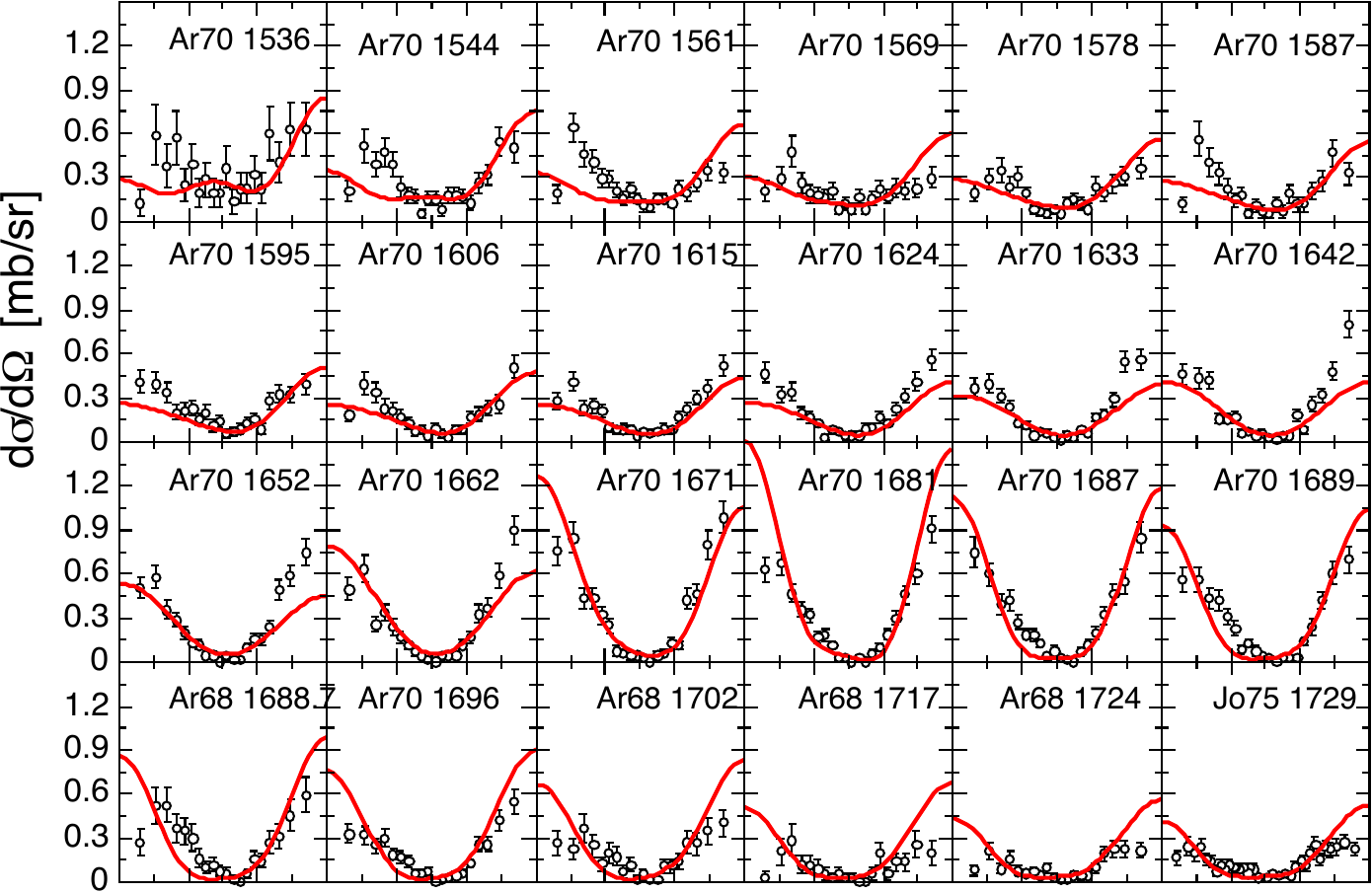}\\
\vspace*{-0.12cm}
\includegraphics[width=0.482\textwidth]{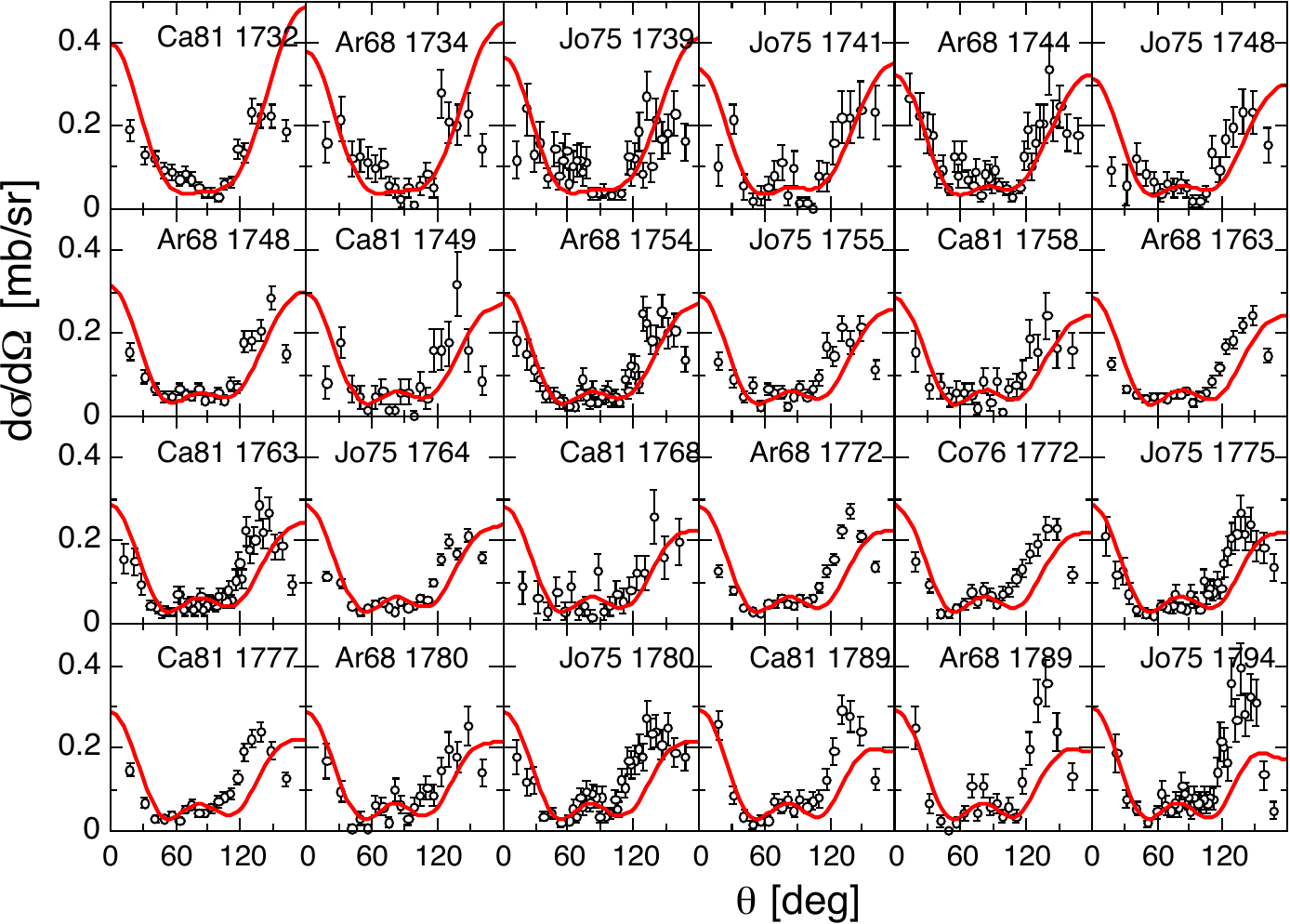}
\caption{Differential cross section for the reaction $K^-p\to \pi^+\Sigma^-$. The numbers in the individual plots denote the scattering energy $W$ in MeV.  Data: Ar70~\cite{armenteros1970}, Ar68~\cite{armenteros1968}, Jo75~\cite{jones1975}, Ca81~\cite{cameronNewHighStatistics1981}, Co76~\cite{confortoReactions096GeV1355GeV1976}, Gr75~\cite{griselin1975}, Ber70~\cite{berthon1970a},Be77~\cite{debellefon1977}.   }
\label{fig:difgsigpism1}     
\end{figure}

\begin{figure}
\hspace*{0.02cm}\includegraphics[width=0.48\textwidth]{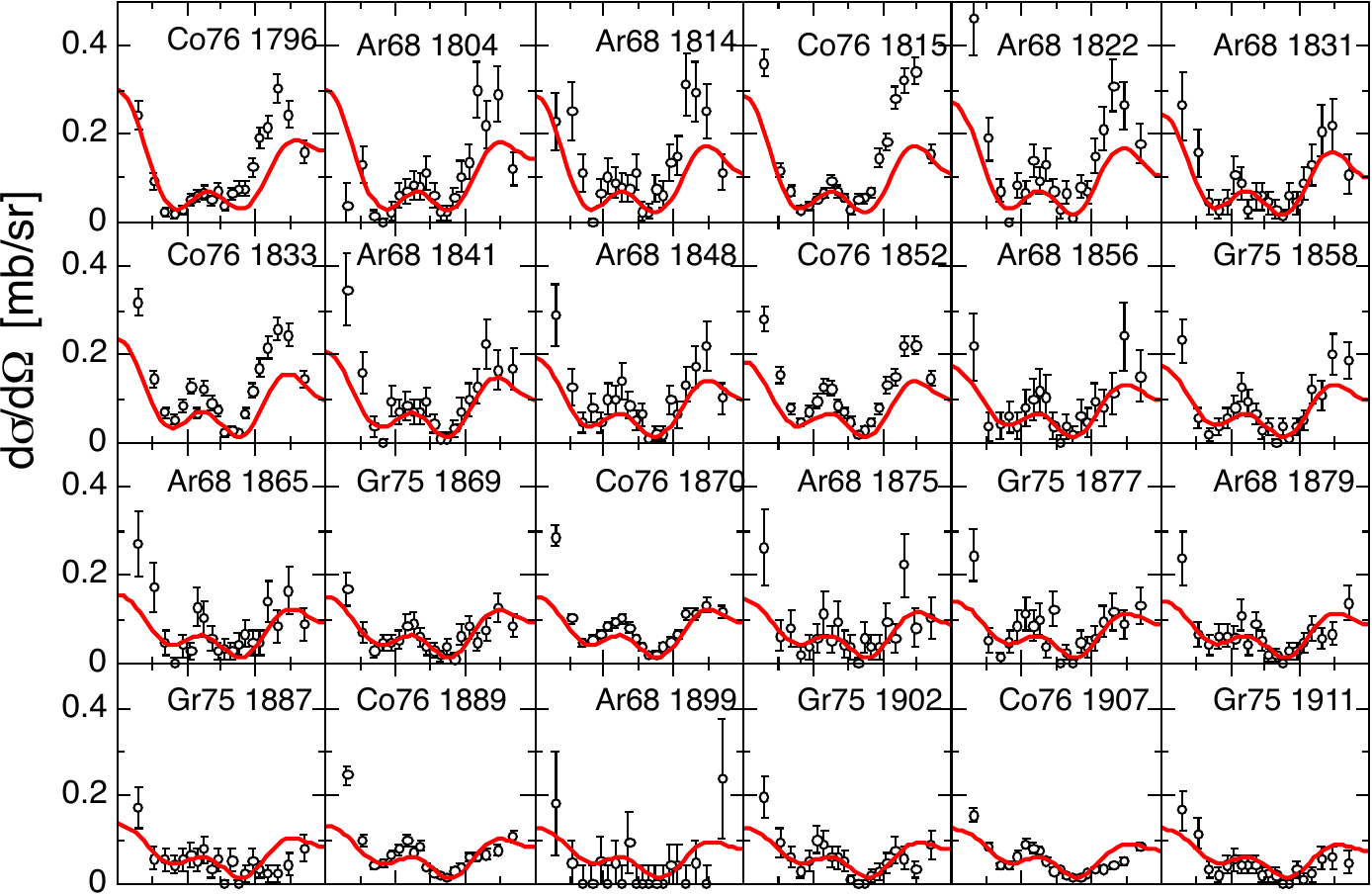}\\
\vspace*{-0.12cm}
\hspace*{0.02cm}\includegraphics[width=0.48\textwidth]{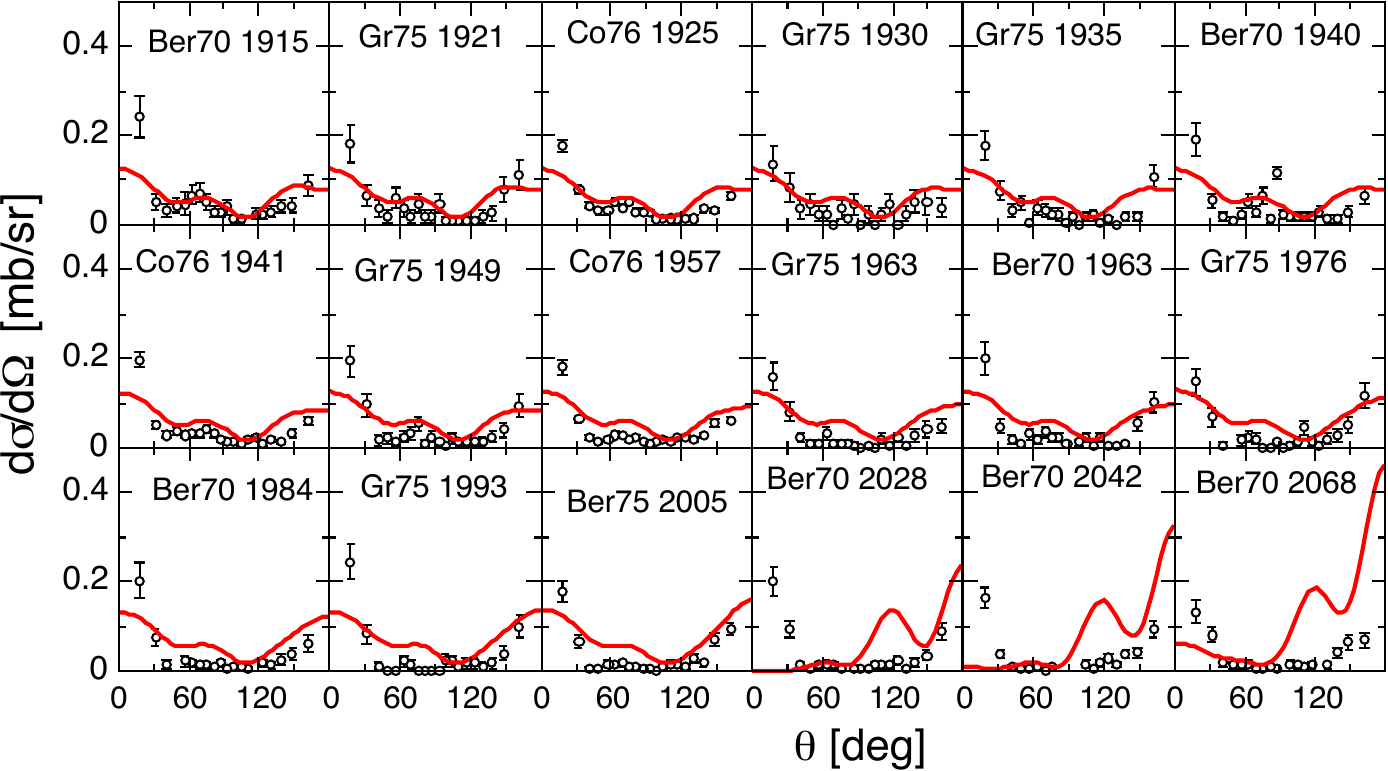}
\caption{Differential cross section for the reaction $K^-p\to \pi^+\Sigma^-$ cont. The numbers in the individual plots denote the scattering energy $W$ in MeV. Only data up to $W\leq 2$~GeV are included in the fit. Data: c.f. Fig.~\ref{fig:difgsigpism1}.   }
\label{fig:difgsigpism2}     
\end{figure}

\begin{figure}
\begin{center}
\includegraphics[width=1\linewidth]{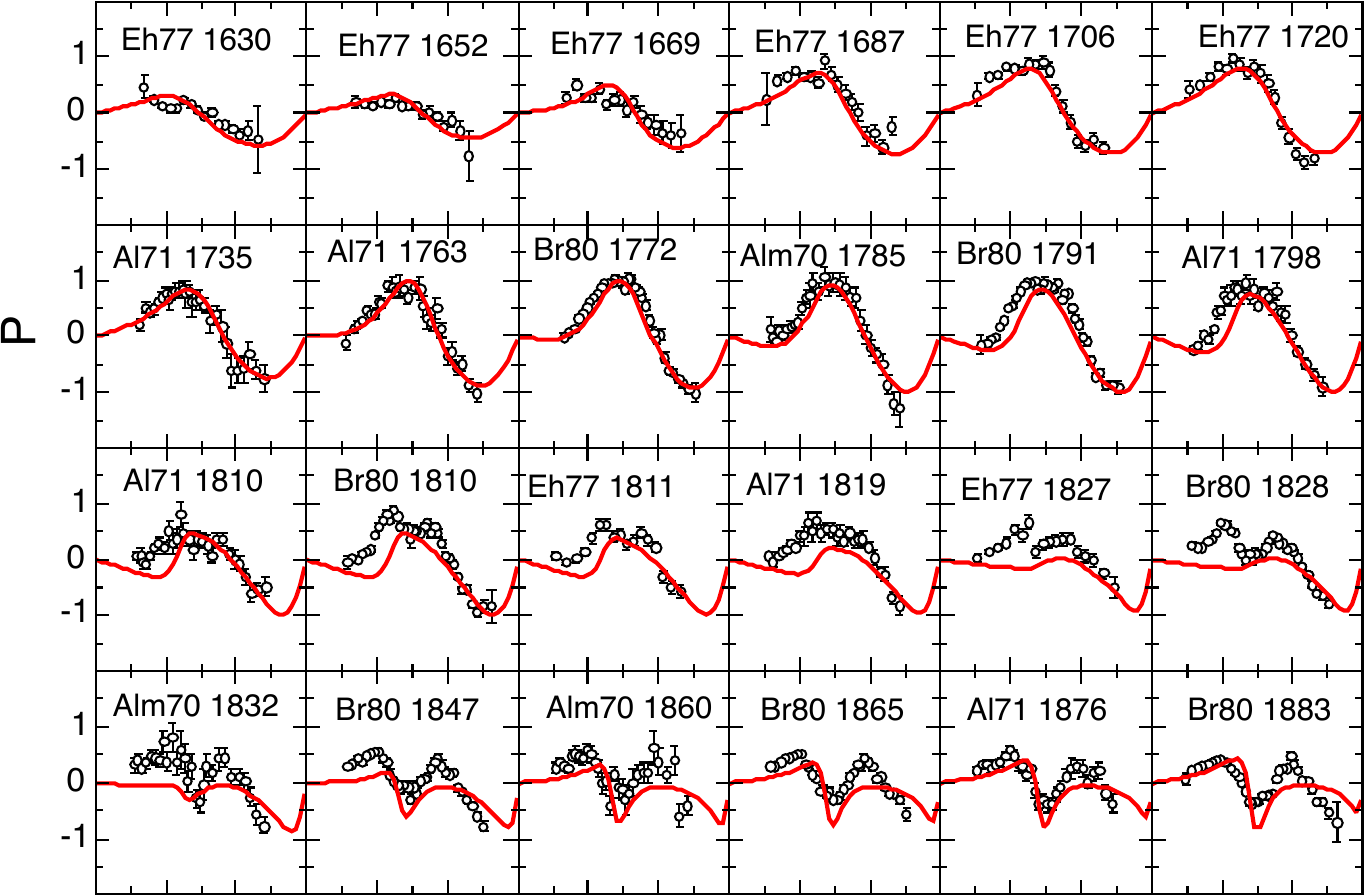}\\
\vspace*{-0.075cm}
\includegraphics[width=1\linewidth]{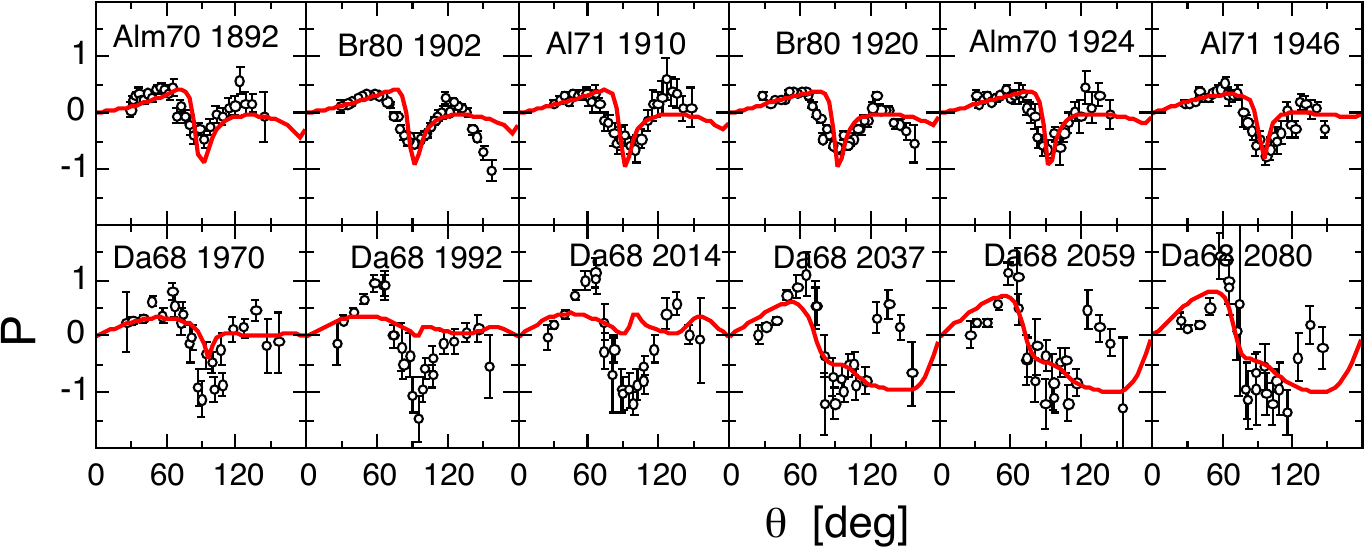}
\end{center}
\caption{Recoil polarization for  $K^-p\to K^-p$. Only data up to $W\leq 2$~GeV are included in the fit. Data: Eh77~\cite{ehrlich1977}, Al71~\cite{albrowElasticScatteringNegative1971}, Br80~\cite{bryant1980}, Alm70~\cite{andersson-almehed1970}, Da68~\cite{daum1968}.}
\label{fig:polakmpro}     
\end{figure}

\begin{figure}
\begin{center}
\includegraphics[width=1\linewidth]{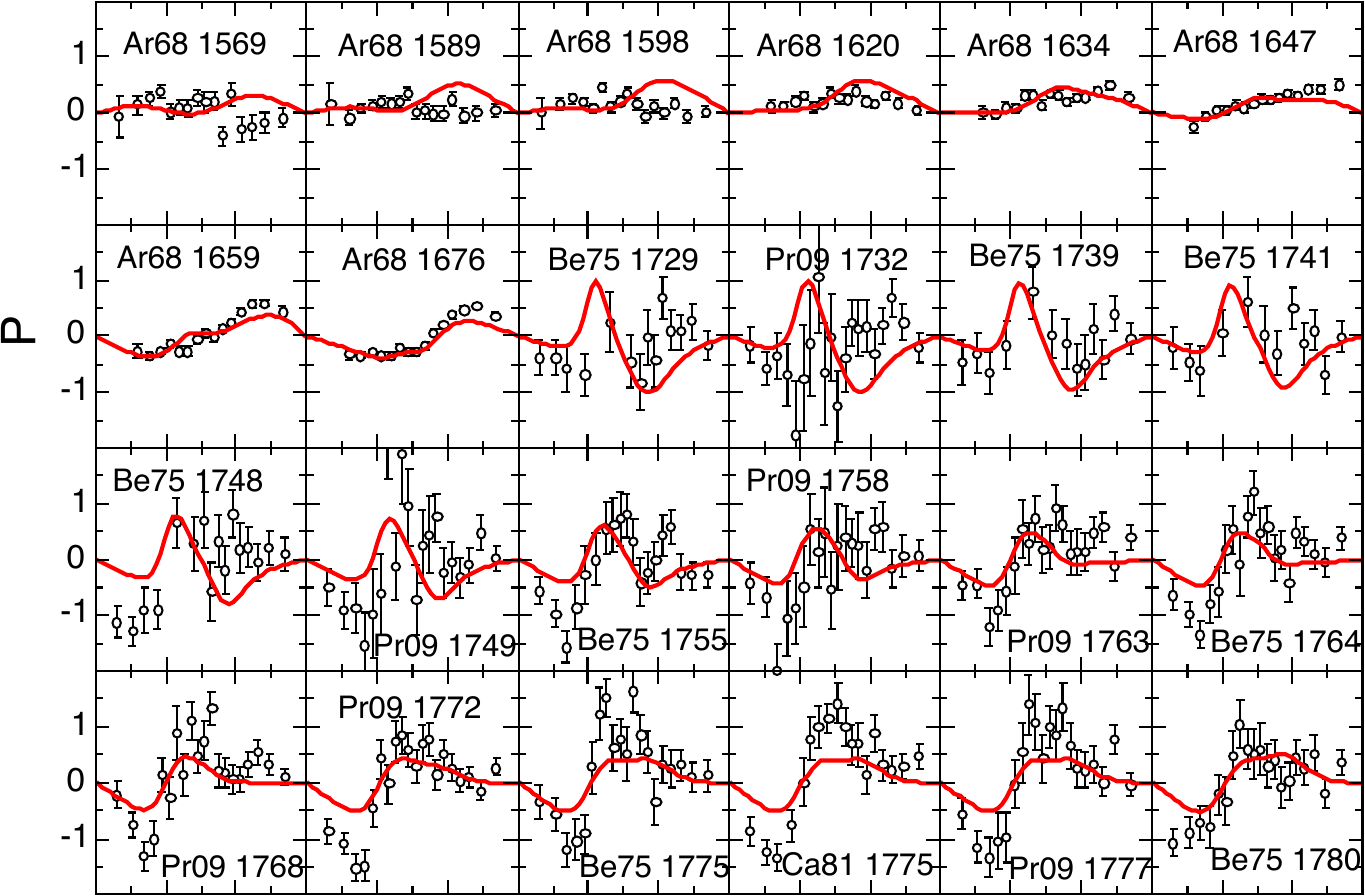}\\
\vspace*{-0.075cm}
\includegraphics[width=1\linewidth]{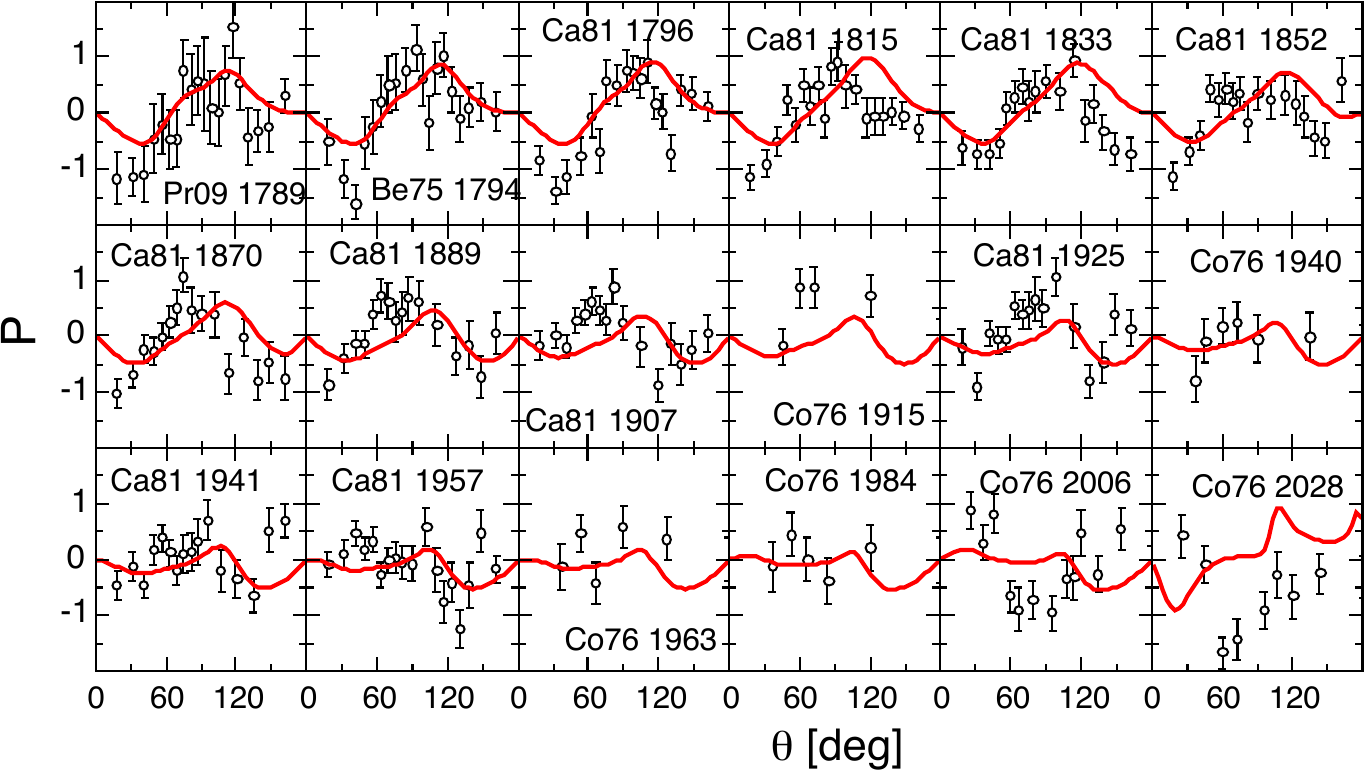}\\
\end{center}
\caption{Recoil polarization for $K^-p\to \pi^0\Lambda$. The numbers in the individual plots denote the scattering energy $W$ in MeV. Only data up to $W\leq 2$~GeV are included in the fit. Data: Ar68~\cite{armenteros1968}, Be75~\cite{debellefon1975}, Pr09~\cite{prakhov2009}, Ca81~\cite{cameronNewHighStatistics1981}, Co76~\cite{confortoReactions096GeV1355GeV1976}.}
\label{fig:polapi0l}     
\end{figure}

\begin{figure}
\begin{center}
\includegraphics[width=1\linewidth]{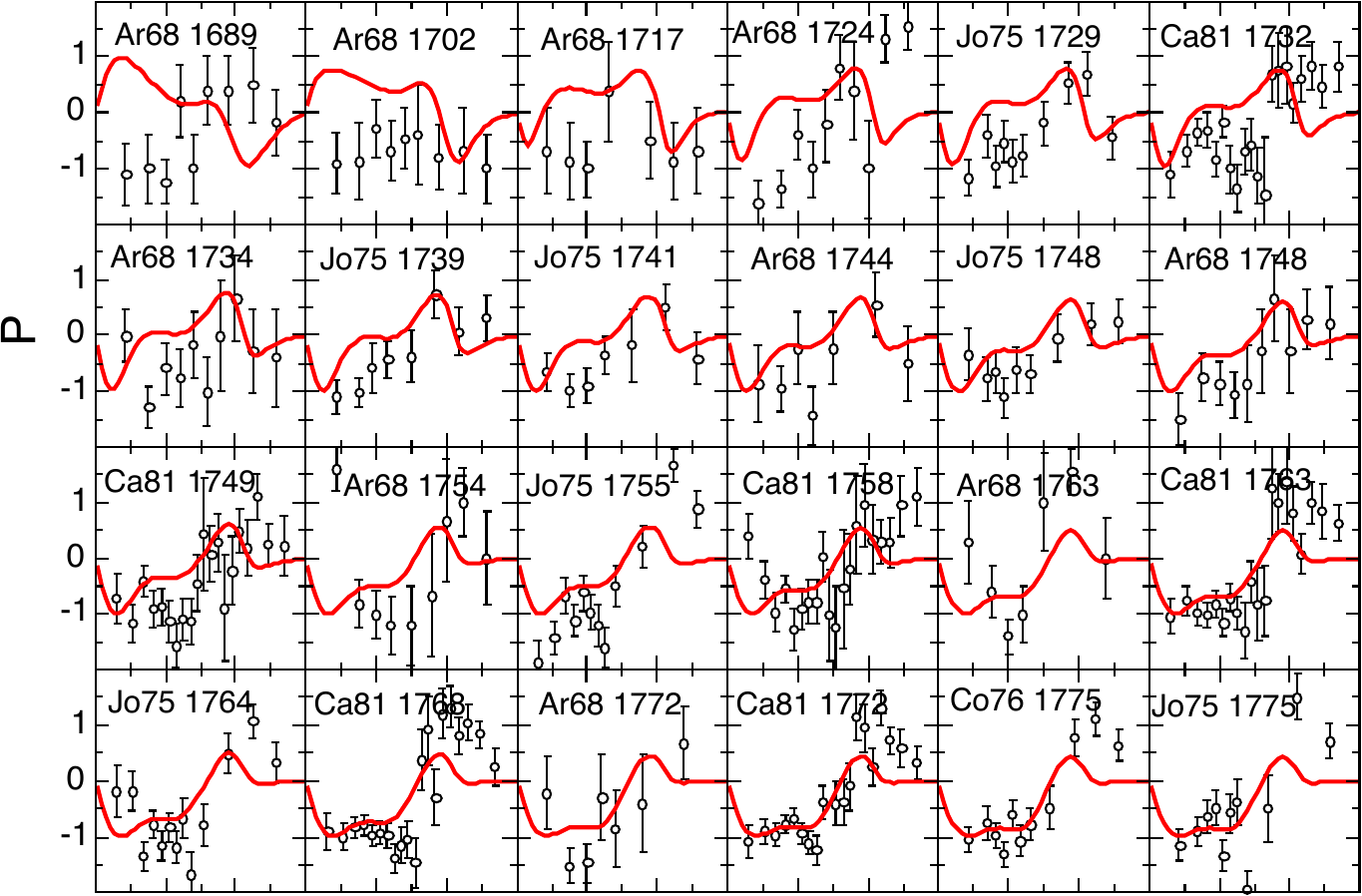}\\
\vspace*{-0.075cm}
\includegraphics[width=1\linewidth]{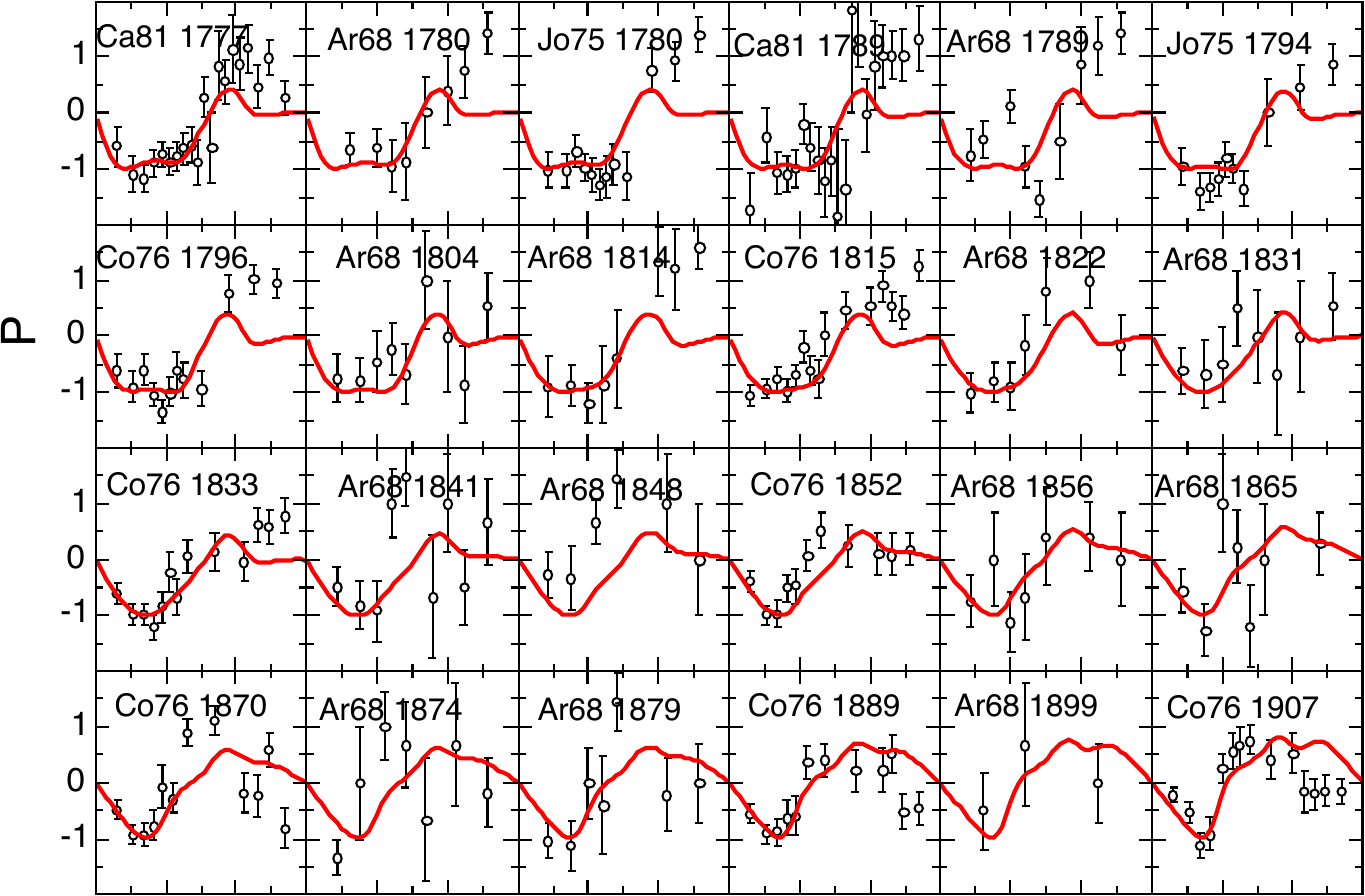}\\
\vspace*{-0.075cm}
\includegraphics[width=1\linewidth]{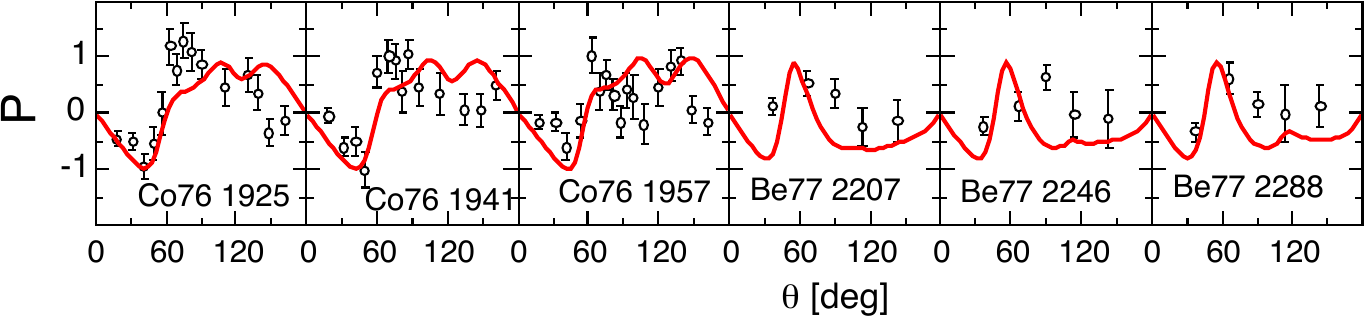}\\
\end{center}
\caption{Recoil polarization for $K^-p\to \pi^-\Sigma^+$. The numbers in the individual plots denote the scattering energy $W$ in MeV. Only data up to $W\leq 2$~GeV are included in the fit. Data: Ar68~\cite{armenteros1968}, Jo75~\cite{jones1975}, Ca81~\cite{cameronNewHighStatistics1981}, Co76~\cite{confortoReactions096GeV1355GeV1976}, Be77~\cite{debellefon1977}.}
\label{fig:polapimsp}     
\end{figure}

\begin{figure}
\begin{center}
\includegraphics[width=1\linewidth]{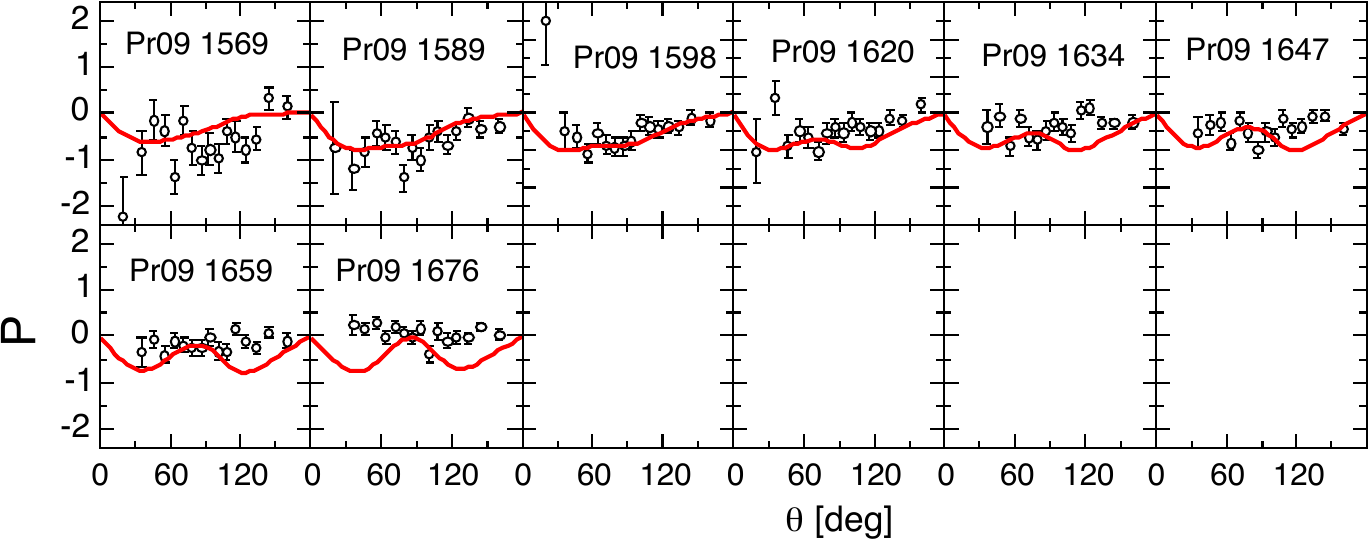}
\end{center}
\caption{Recoil polarization for the reaction $K^-p\to \pi^0\Sigma^0$. The numbers in the individual plots denote the scattering energy $W$ in MeV.  Data: Pr09~\cite{prakhov2009}.}
\label{fig:polapi0s0}     
\end{figure}

\begin{figure}
\begin{center}
\includegraphics[width=1\linewidth]{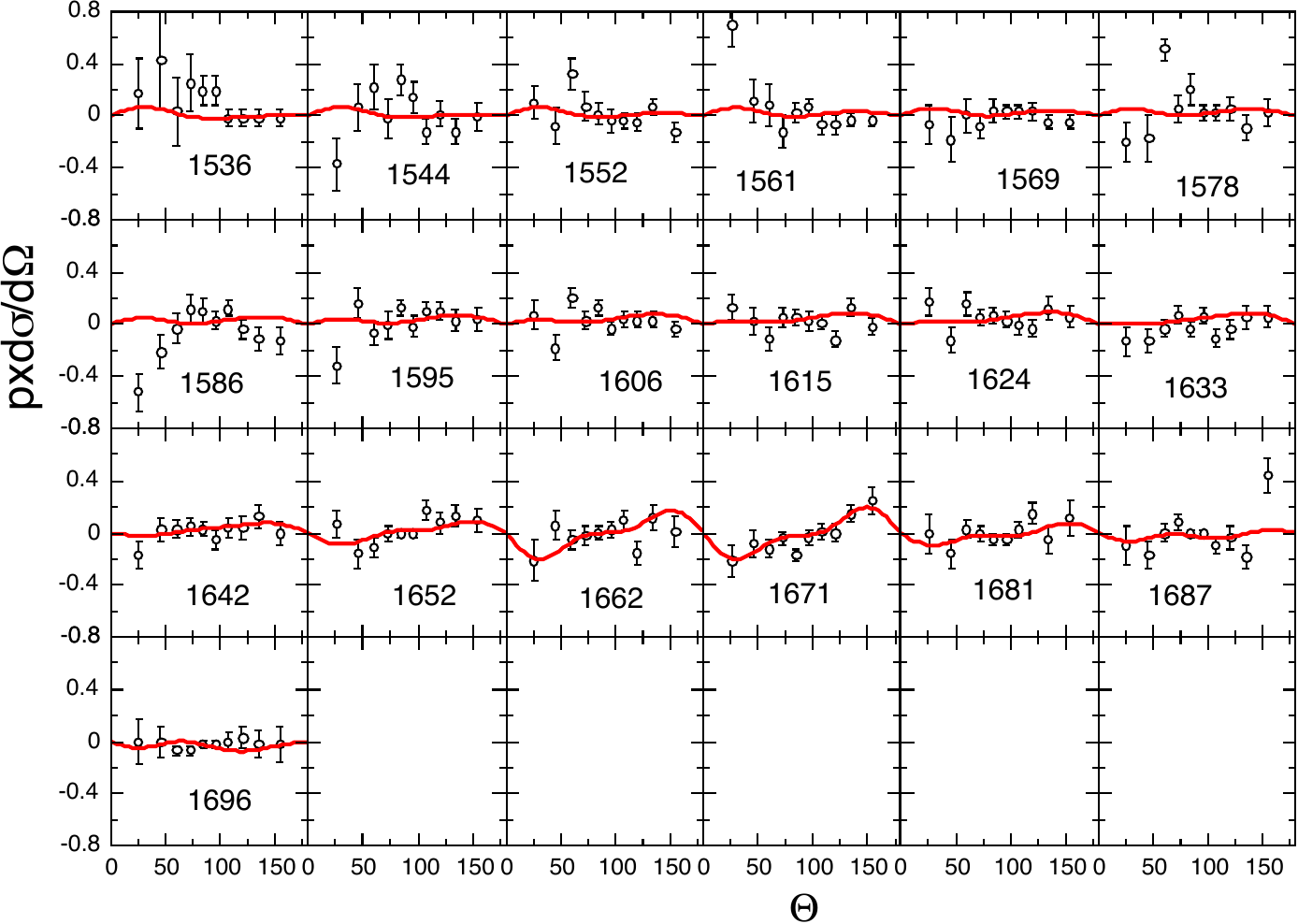}
\end{center}
\caption{$P\times d\sigma/d\Omega$ for $K^-p\to \pi^0\Lambda$. Data: Ref.~\cite{armenteros1970}.}
\label{fig:pdsdopi0lam}     
\end{figure}

\begin{figure}
\begin{center}
\includegraphics[width=1\linewidth]{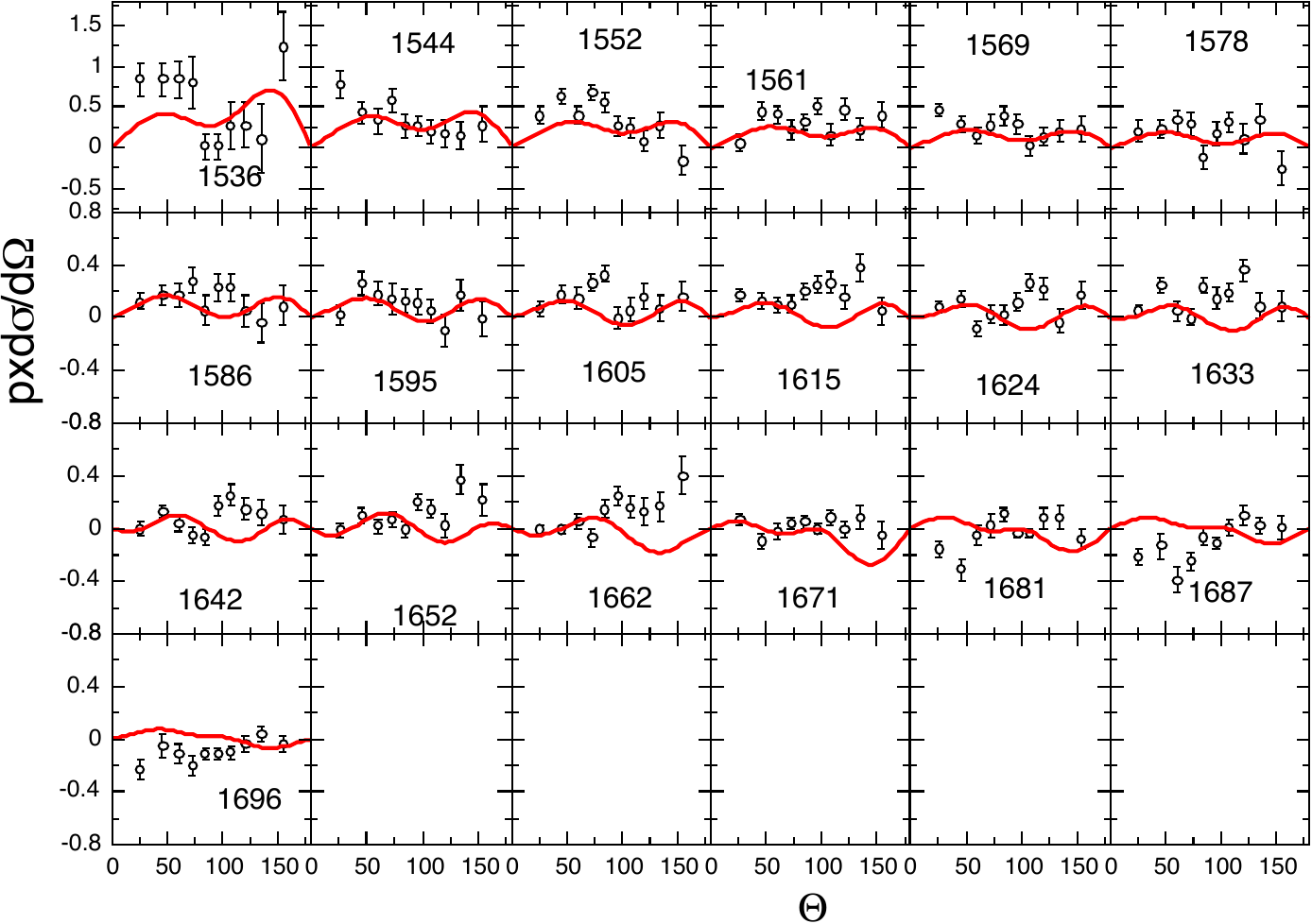}
\end{center}
\caption{$P\times d/\sigma/d\Omega$ for $K^-p\to \pi^-\Sigma^+$. Data: Ref.~\cite{armenteros1970}.}
\label{fig:pdsdopimsp}     
\end{figure}

\begin{figure}
\begin{center}
\includegraphics[width=1\linewidth]{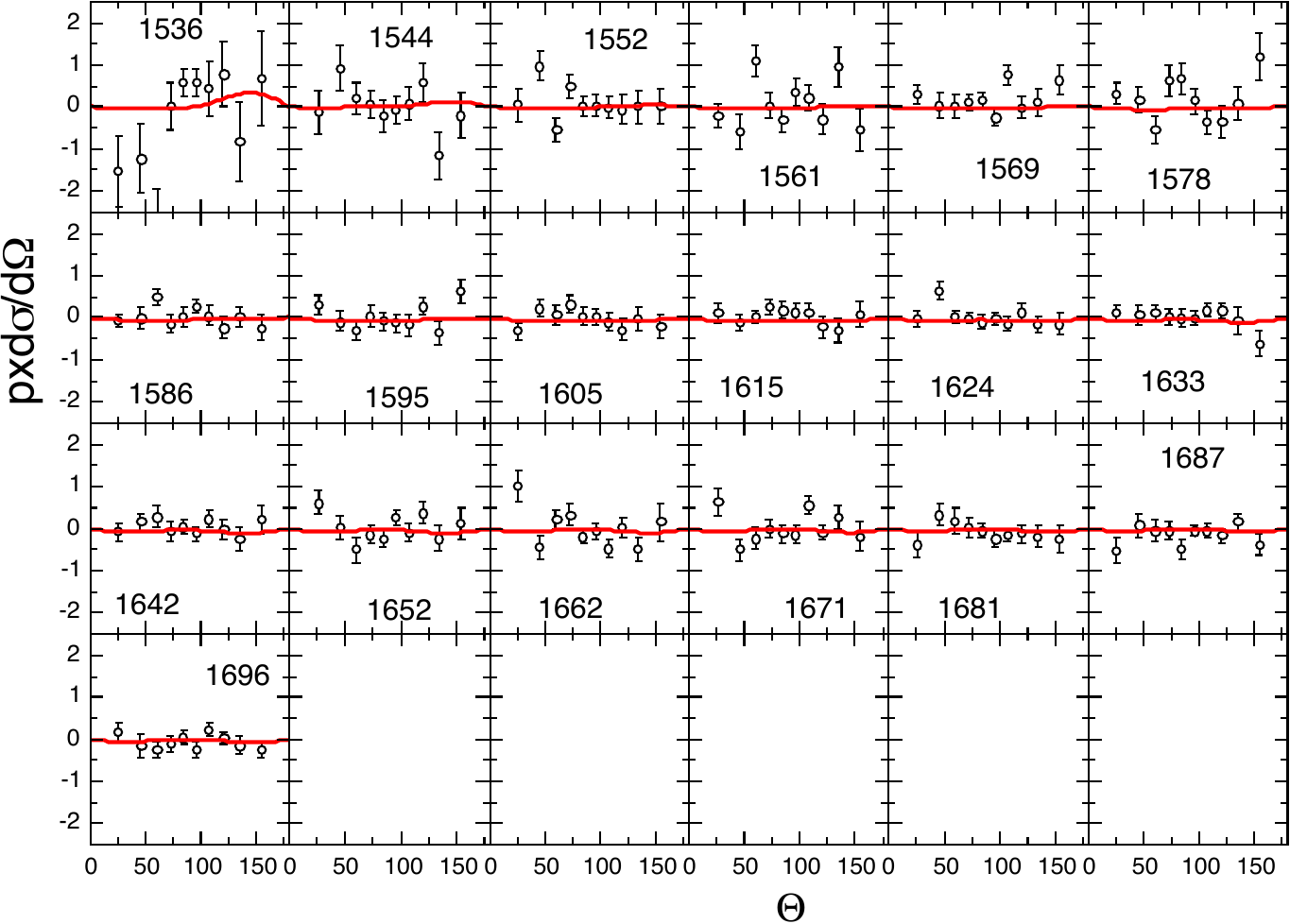}
\end{center}
\caption{$P\times d\sigma/d\Omega$ for $K^-p\to \pi^+\Sigma^-$. Data: Ref.~\cite{armenteros1970}.}
\label{fig:pdsdopipsm}     
\end{figure}

\begin{figure*}
\begin{center}
\includegraphics[width=0.34\linewidth]{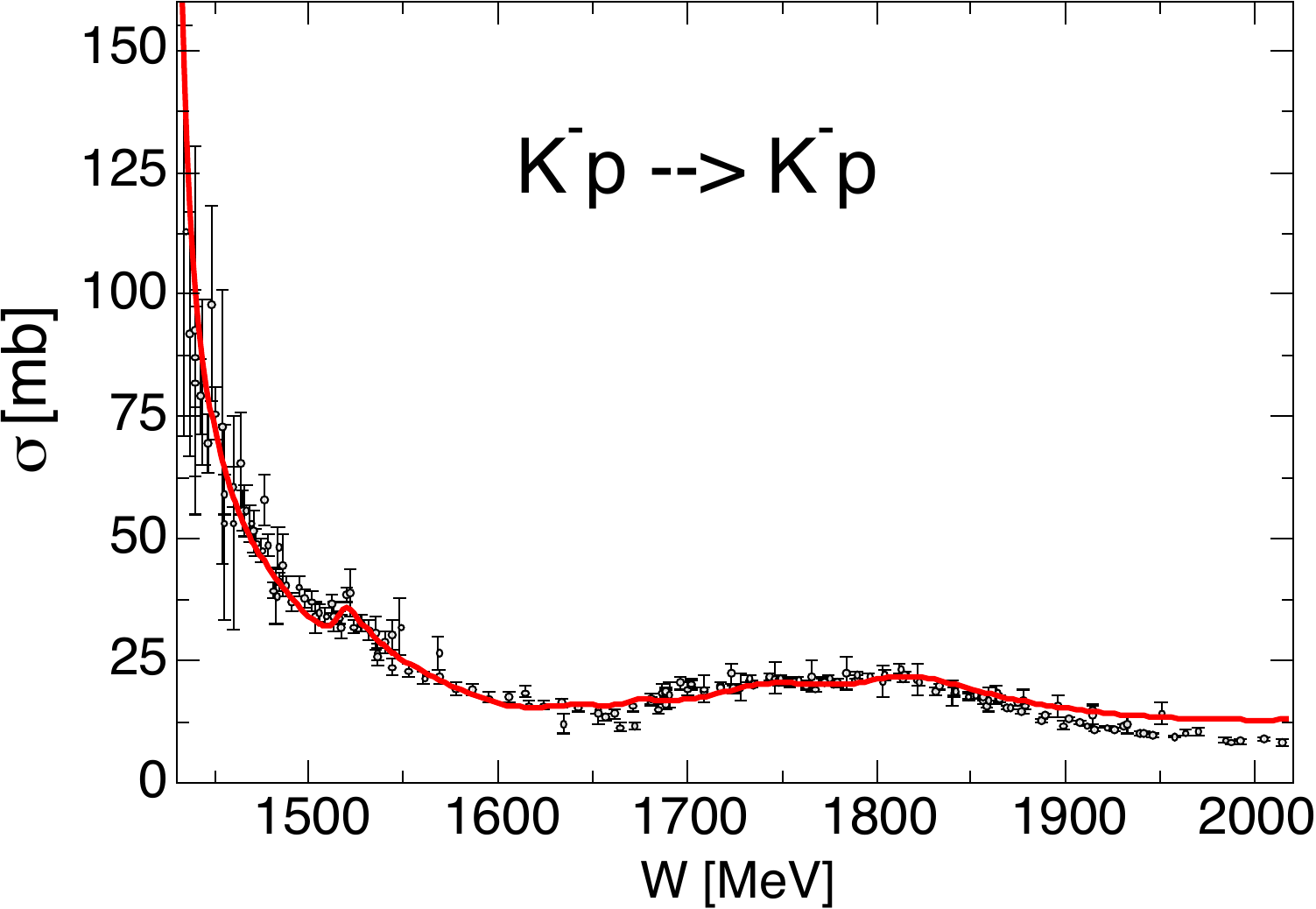}
\includegraphics[width=0.312\linewidth]{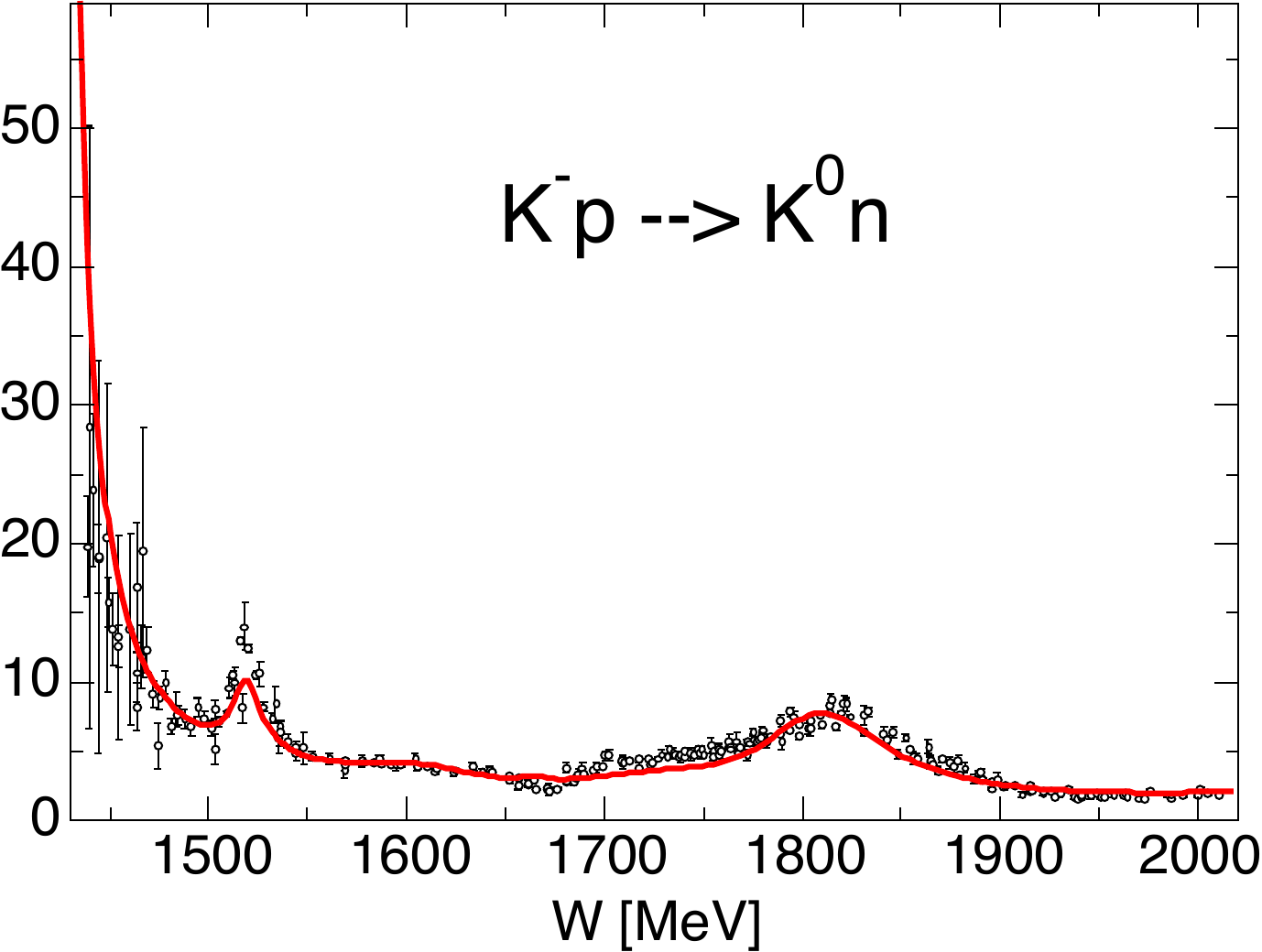}
\includegraphics[width=0.312\linewidth]{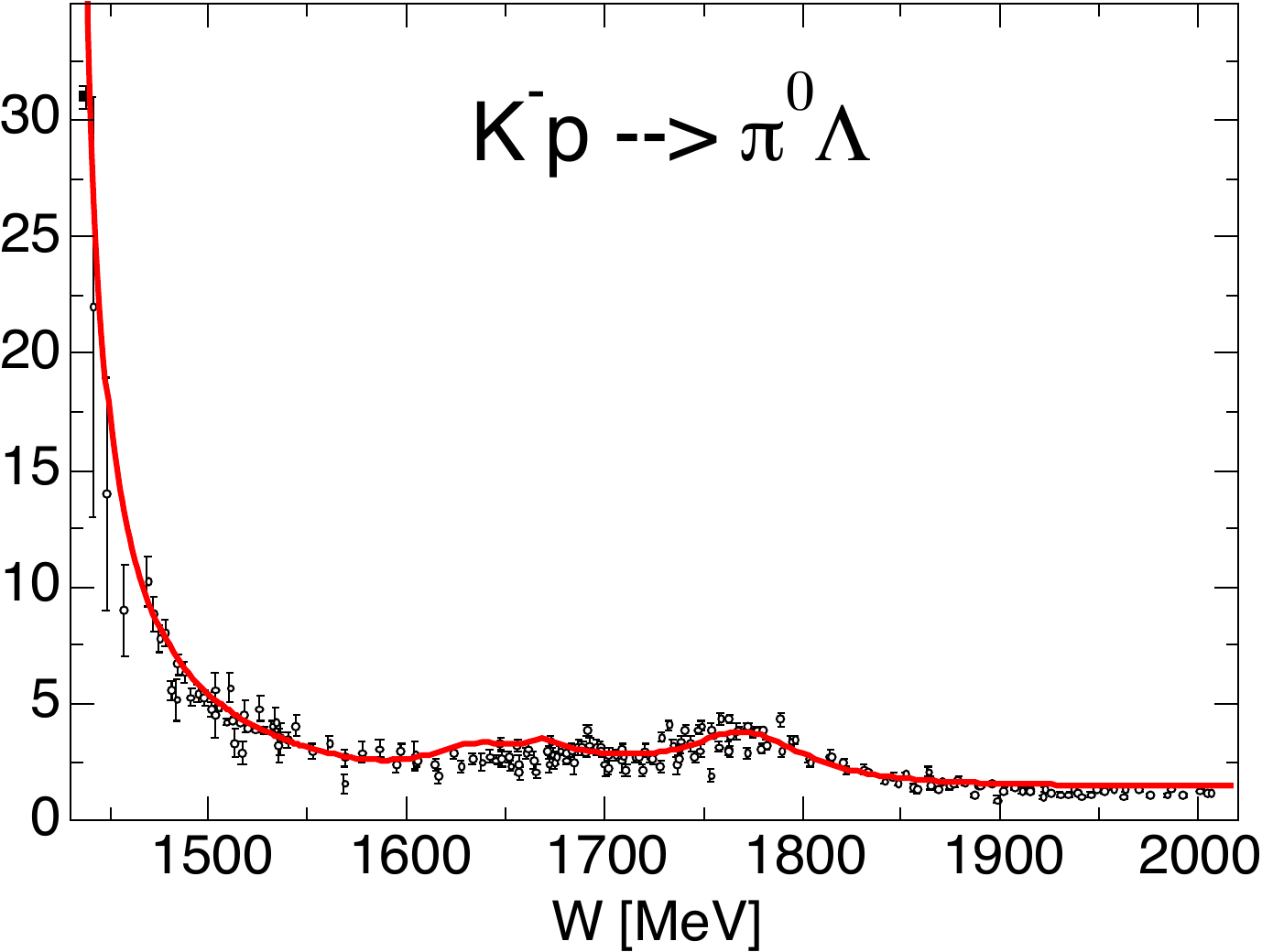}\\
\includegraphics[width=0.34\linewidth]{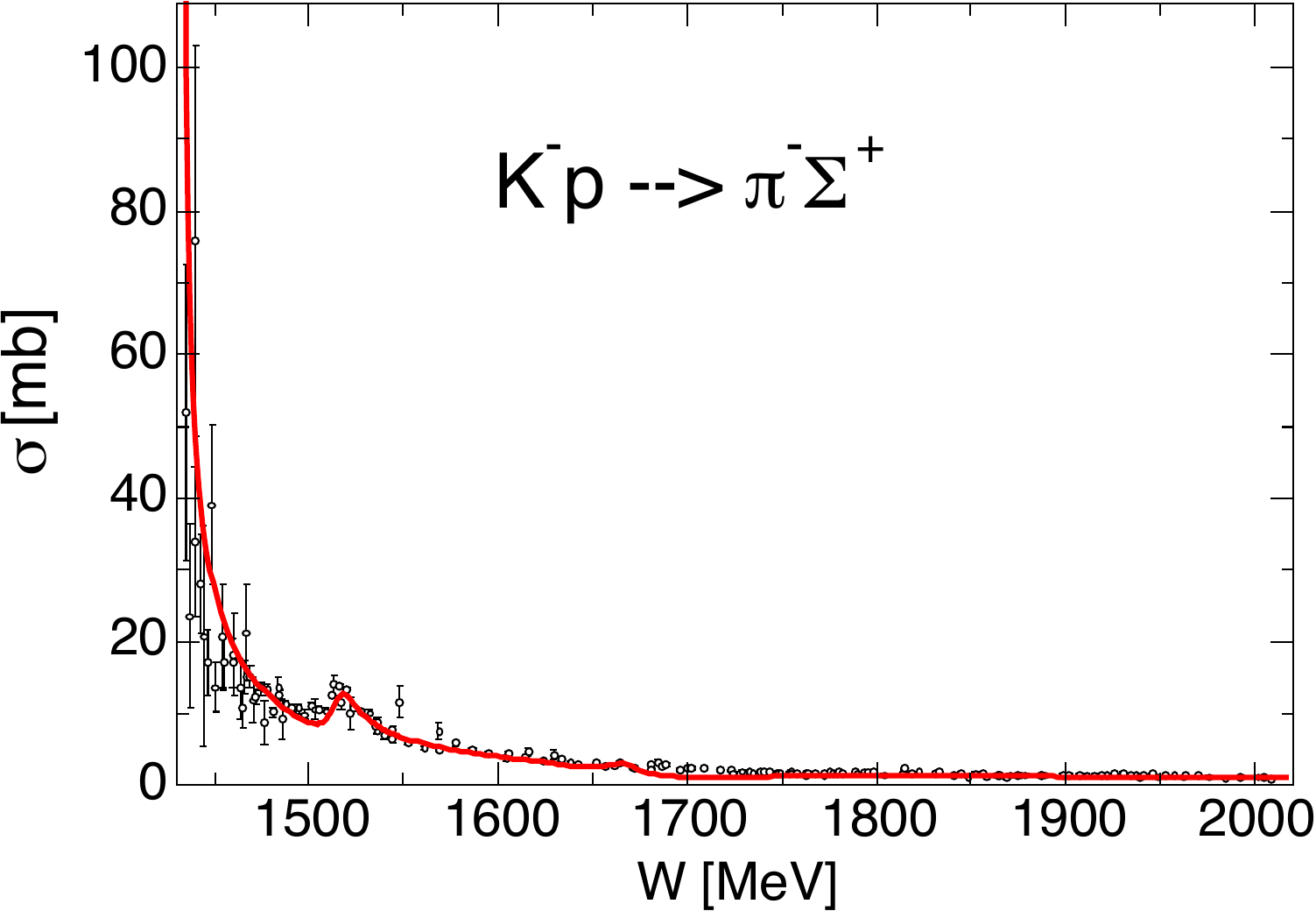}
\includegraphics[width=0.31\linewidth]{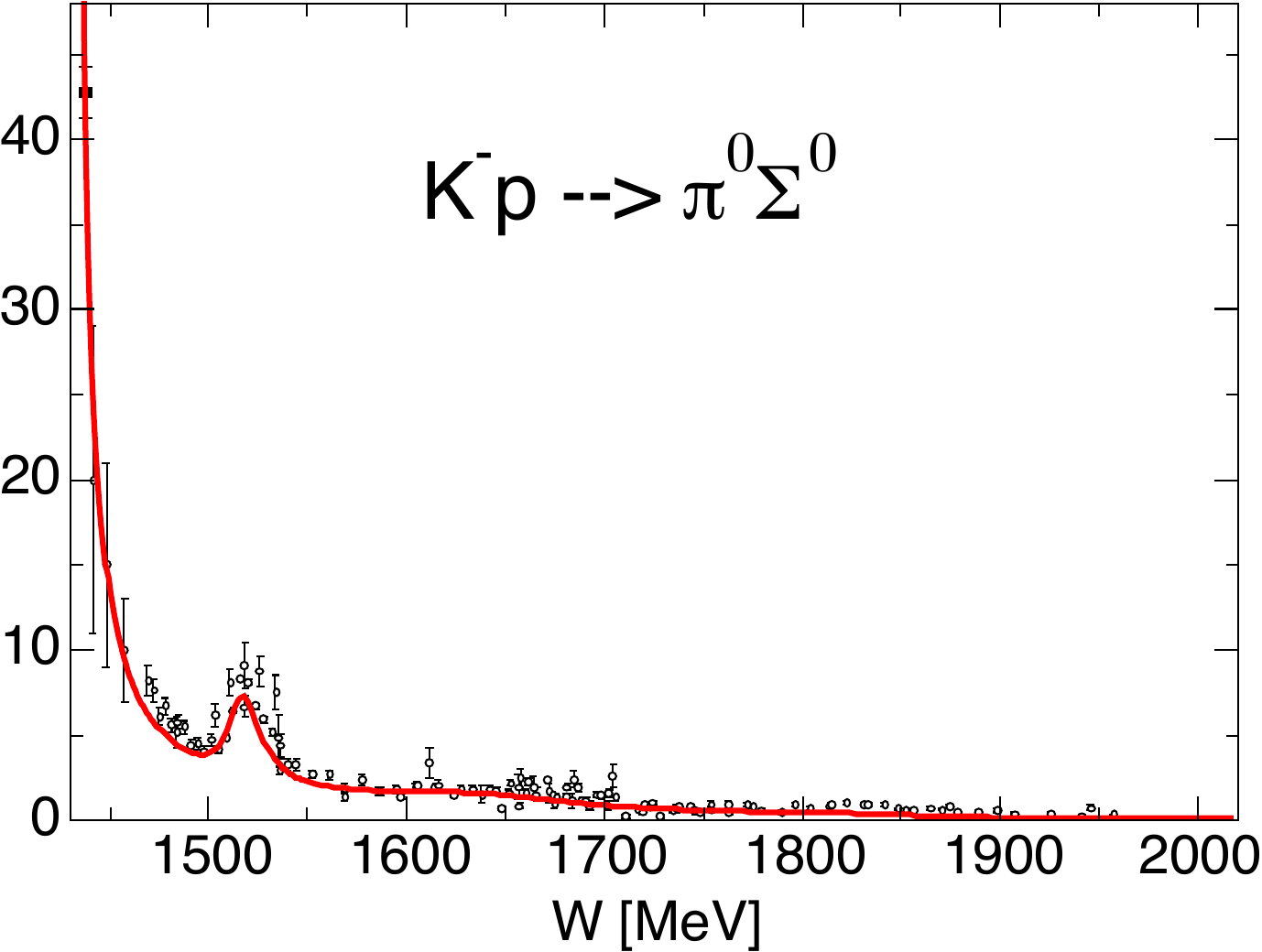}
\includegraphics[width=0.31\linewidth]{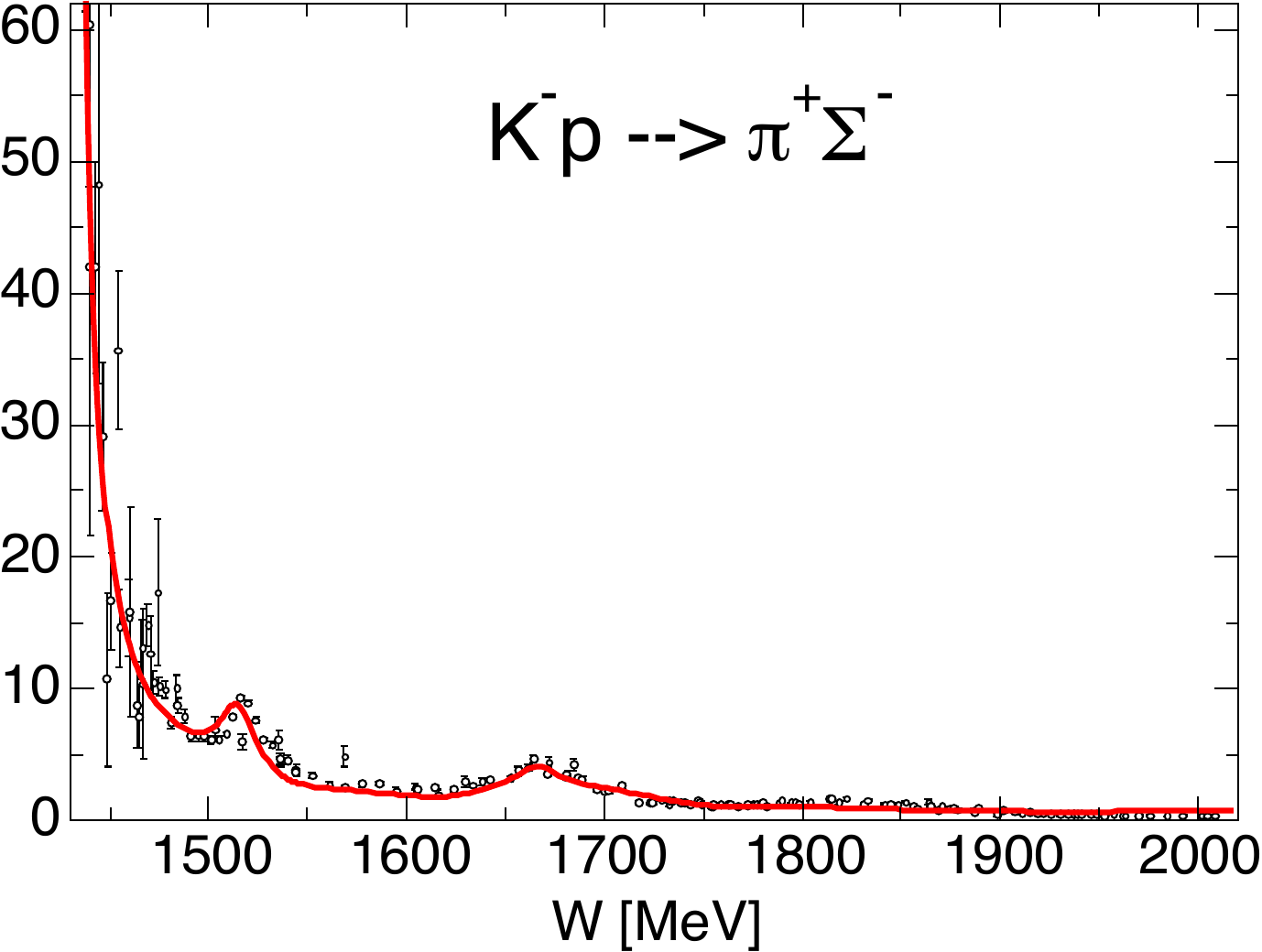}
\end{center}
\caption{$K^-p$ total cross sections. Data from Ref.~\cite{Schopper:1988vrx}, in case of $\pi^0\Lambda$, $\pi^0\Sigma^0$ additional data points from Ref.~\cite{piscicchia2023} (shown as squares at $W=1438$~MeV).}
\label{fig:totcskmpro}     
\end{figure*}

In Figs.~\ref{fig:difsigkmpro1} to \ref{fig:totcskmpro} we present the fit results for the differential cross section, recoil polarization and total cross section data for the reactions $K^-p\to K^-p$, $\bar K^0n$, $\pi^0\Lambda$, $\pi^-\Sigma^+$, , $\pi^0\Sigma^0$ and $\pi^+\Sigma^-$.

\begin{figure}
\includegraphics[width=0.482\textwidth]{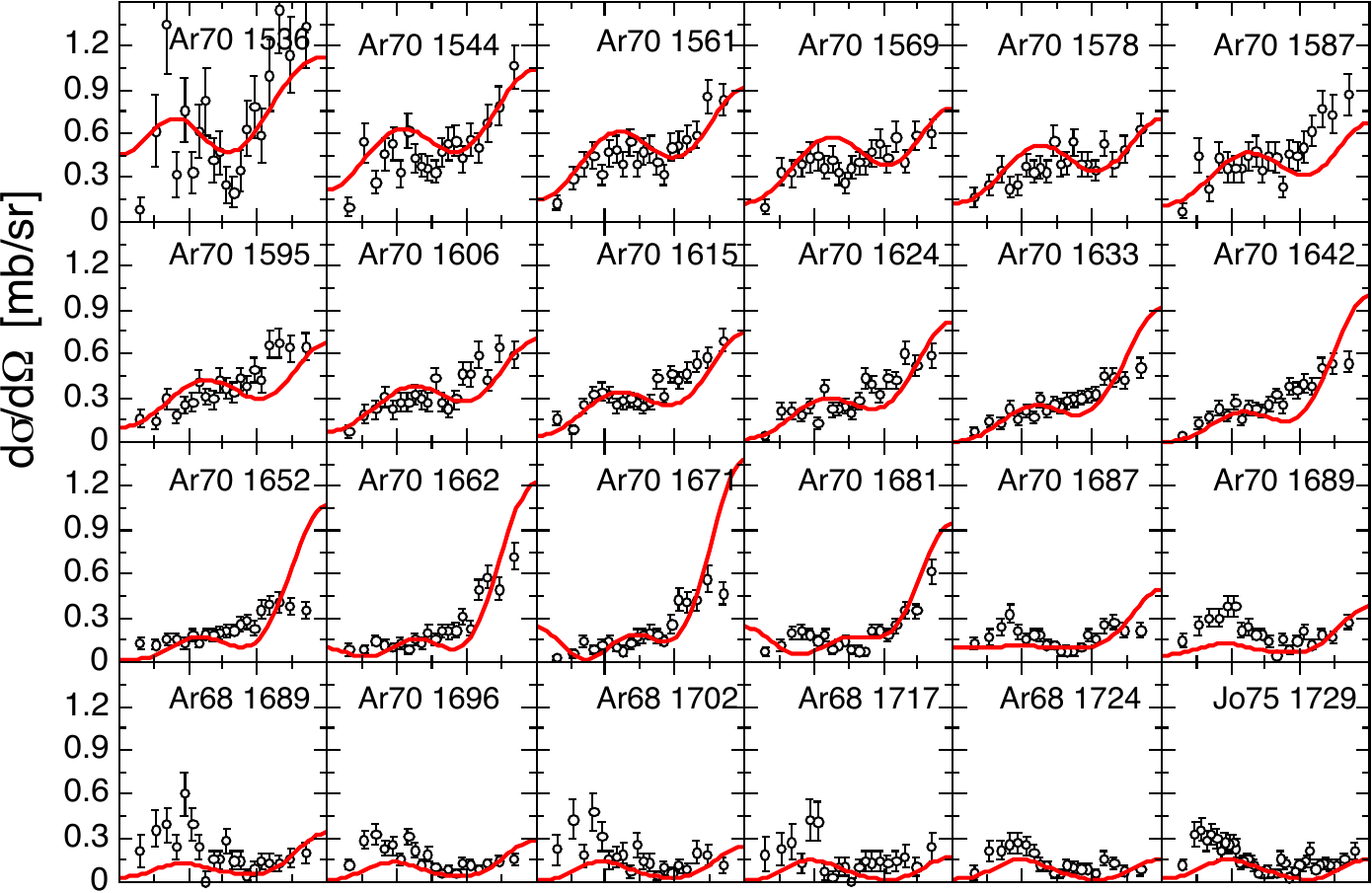}\\
\vspace*{-0.13cm}
\includegraphics[width=0.482\textwidth]{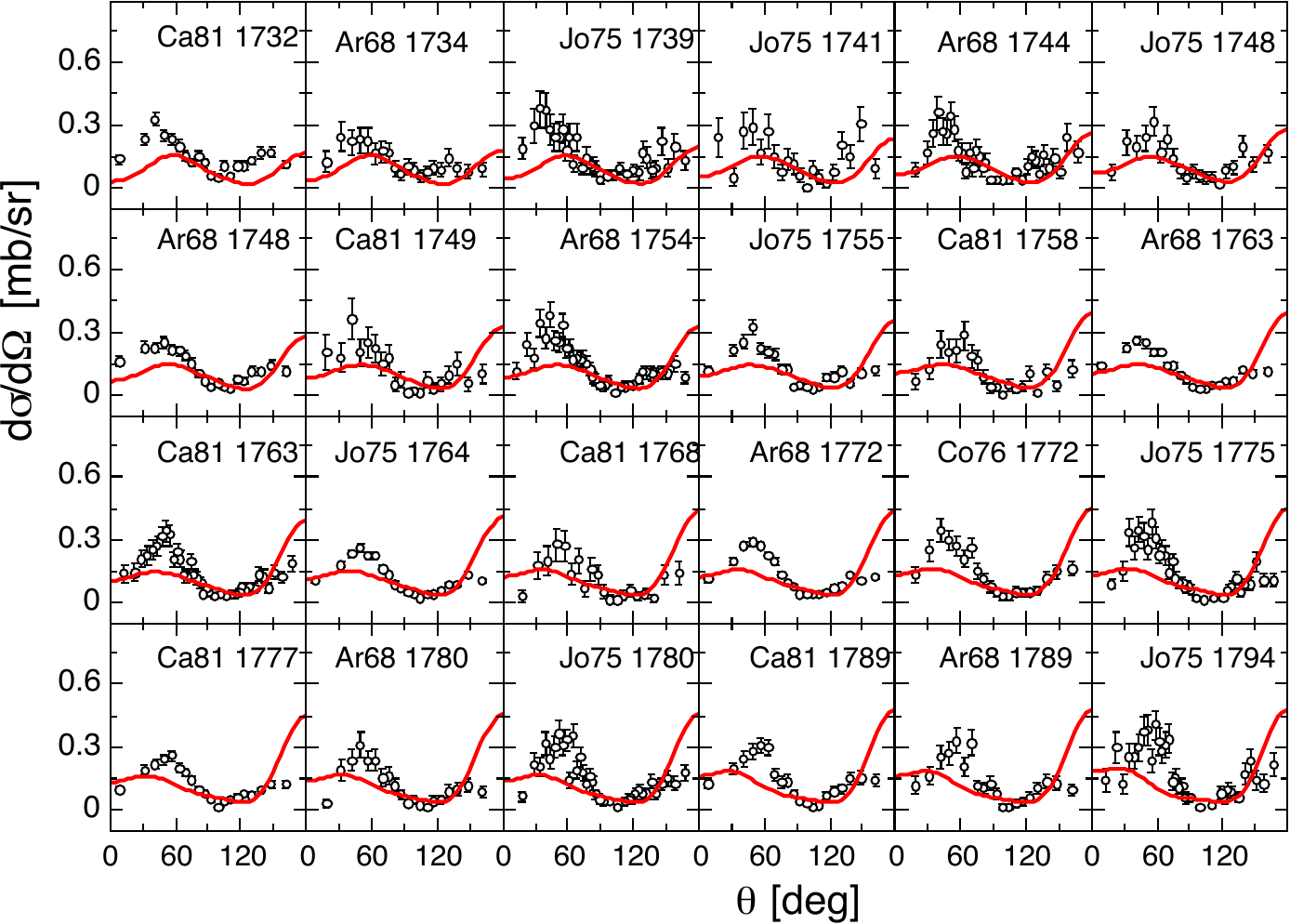}
\caption{Differential cross section for $K^-p\to \pi^-\Sigma^+$. The numbers in the individual plots denote the scattering energy $W$ in MeV. Data: Ar70~\cite{armenteros1970}, Ar68~\cite{armenteros1968}, Jo75~\cite{jones1975},  Ca81~\cite{cameronNewHighStatistics1981}, Co76~\cite{confortoReactions096GeV1355GeV1976}, Gr75~\cite{griselin1975}, Ber70~\cite{berthon1970a}, Be77~\cite{debellefon1977}.   }
\label{fig:difgsigpimsp}     
\end{figure}

\begin{figure}
\includegraphics[width=0.48\textwidth]{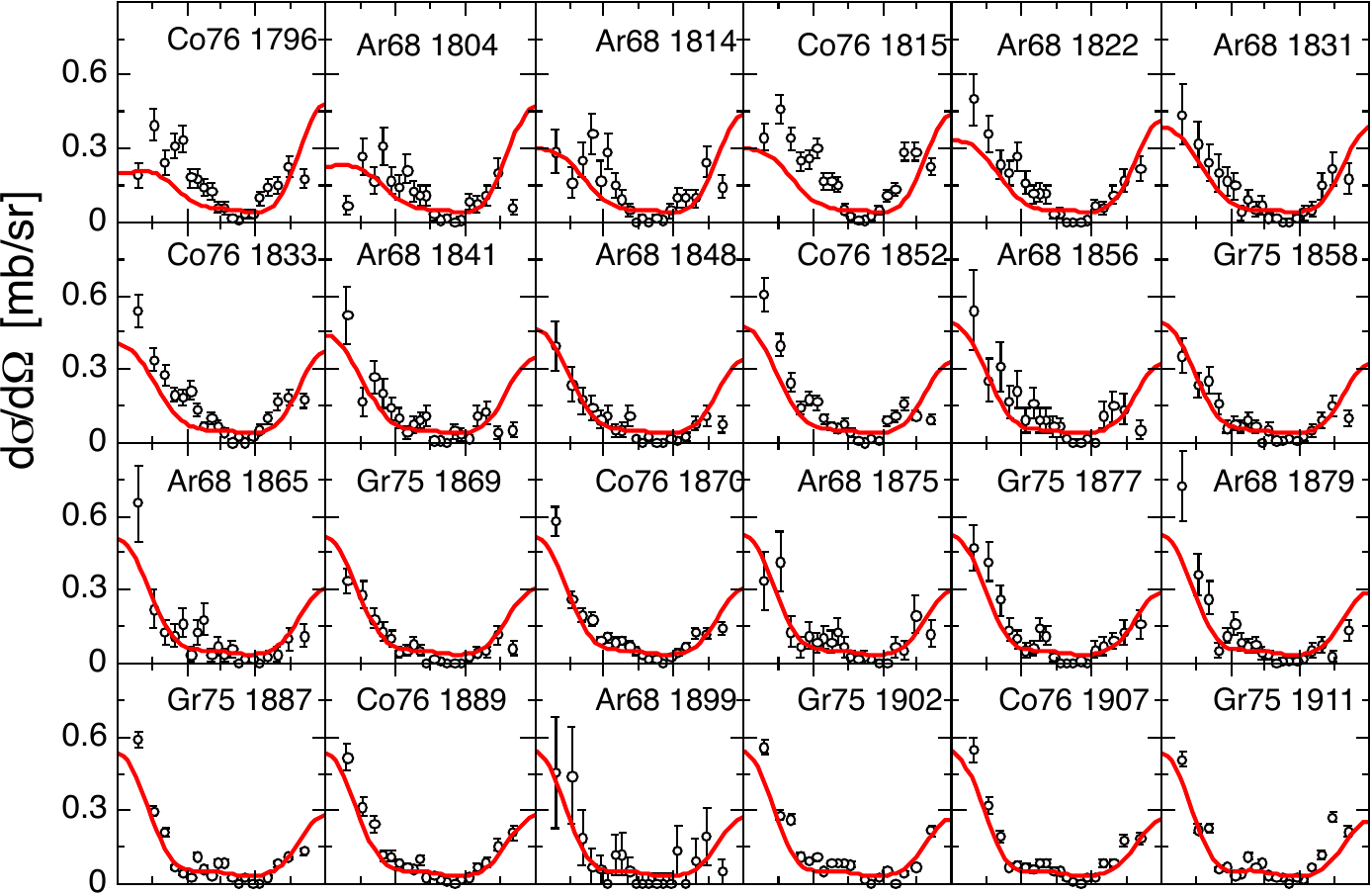}\\
\vspace*{-0.13cm}
\includegraphics[width=0.48\textwidth]{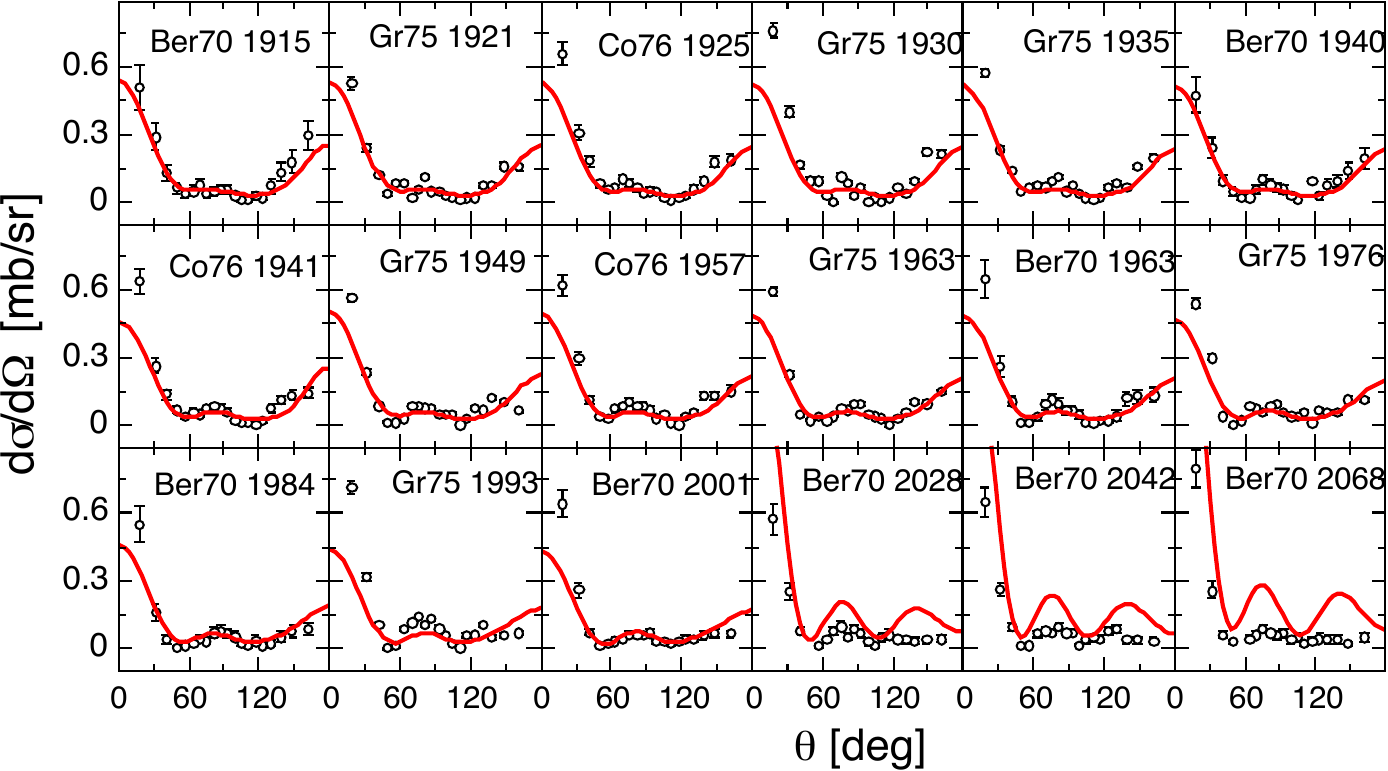}
\caption{Differential cross section for the reaction $K^-p\to \pi^-\Sigma^+$ cont.. The numbers in the individual plots denote the scattering energy $W$ in MeV. Only data up to $W\leq 2$~GeV are included in the fit. Data: Ar70~\cite{armenteros1970}, Ar68~\cite{armenteros1968}, Jo75~\cite{jones1975},  Ca81~\cite{cameronNewHighStatistics1981}, Co76~\cite{confortoReactions096GeV1355GeV1976}, Gr75~\cite{griselin1975}, Ber70~\cite{berthon1970a}, Be77~\cite{debellefon1977}.   }
\label{fig:difgsigpimsp}     
\end{figure}

\FloatBarrier
\section{Resonance vertex functions}
\label{app:resvertex}

Here we list explicit expressions for the partial wave projected bare resonance annihilation (a) and creation (c) vertices $\gamma^{a}=(\gamma^{c})^\dagger$ with

\begin{eqnarray}
\gamma^{a}=v\, F(k) IF \sqrt{\frac{E_B+m_B}{E \omega_N}}\;,
\end{eqnarray}

where $v$ is the partial wave projected vertex function as listed below. $k=|\vec{k}|$ denotes the center of mass (c.m.) meson-baryon momentum and $E_B$ and $\omega_m$ denote the baryon and meson on-shell c.m. energy
\begin{eqnarray}
E_B=\sqrt{\vec{p_i}\,^2+m_B^2}\;\; \textrm{ and}\;\; \omega_m=\sqrt{\vec{p_i}\,^2+m_m^2}
\label{eq:onshellE}
\end{eqnarray}
with the baryon and meson masses $m_B$ and $m_m$, respectively. Each vertex function is multiplied by an isospin factors $IF$ as given in Tab.~\ref{tab:isospin_res} and a form factor $F(k)$ with

\begin{eqnarray}
F(k)&=& \left(\frac{\Lambda^{4}+m_{R}^{4}}{\Lambda^{4}+(E(k)+\omega(k))^{4}} \right)^{n}
\label{fofa}
\end{eqnarray}
where $m_R$ is the nominal mass of the resonance.  $E(k)$ and $\omega(k)$ are the energies of the incoming or outgoing baryon and meson with center of mass (off-shell) momentum $k$.  The cut-off values $\Lambda$ are free parameters in principle but were set to 2~GeV for all resonances. For the power of the form factor we use $n=1$ in case of $J\le 3/2$ and $n=2$  in case of $J\ge 5/2$.

For resonances with total spin $J\le 3/2$ the $\gamma^a$ are derived from an effective Lagrangian~\cite{Doring:2010ap}. The resonance vertex functions with total spin $J\ge 5/2$ are constructed from the $J\le 3/2$ functions taking into account parity and the correct dependence on the orbital angular momentum $L$ (centrifugal barrier):

\begin{align}
(\gamma^{a,c})_{\frac{5}{2}^{-}}	 &=\frac{k}{m_B}\;(\gamma^{a,c})_{\frac{3}{2}^{+}}	  &	  
(\gamma^{a,c})_{\frac{5}{2}^{+}}	 &=\frac{k}{m_B}\;(\gamma^{a,c})_{\frac{3}{2}^{-}}	  \nonumber\\
(\gamma^{a,c})_{\frac{7}{2}^{+}}	 &=\frac{k^{2}}{m_B^{2}}\;(\gamma^{a,c})_{\frac{3}{2}^{+}}	& 
(\gamma^{a,c})_{\frac{7}{2}^{-}}	 &=\frac{k^{2}}{m_B^{2}}\;(\gamma^{a,c})_{\frac{3}{2}^{-}}  \nonumber\\
\label{eq:res_5h_higher}
\end{align}

\begin{table} \caption{Isospin factors $IF$ for resonance vertices.}
\begin{center}
\renewcommand{\arraystretch}{1.5}
\begin{tabular*}{\linewidth}{@{\extracolsep{\fill}}c|ccc}
\hline\hline
    &$\bar KN$ & $\pi\Lambda$ & $\pi\Sigma$ \\ \hline
I=0 & $-\sqrt{2}$ & 0 & $-2/\sqrt{3}$\\
I=1 & $\sqrt{2}$ & 1 & $1/\sqrt{2}$\\
 \hline\hline
\end{tabular*}
\end{center}
\label{tab:isospin_res}
\end{table}

In the following the resonance vertex functions $v$ for $J\le 3/2$ are listed for the meson-baryon channels $mB=\bar K N$, $\pi\Lambda$, $\pi\Sigma$.  The bare coupling constant $f_b$ is a free parameter of the model and fitted to data
\begin{itemize}
 \item $J^P=1/2^-$ ($S_{01}$,  $S_{11}$ wave):
 \begin{eqnarray}
 v=-i f_b\, \frac{1}{\sqrt{8}\pi} \left( \omega_{m} +E_B-m_B\right) 
\end{eqnarray}

 \item  $J^P=1/2^+$ ($P_{01}$, $P_{11}$ wave):
 \begin{eqnarray}
 v=i\,f_b\,\frac{1}{\sqrt{8}\,\pi}\,k\,\left(1 + \frac{\omega_m}{E_B
+ m_B}\right)
\end{eqnarray}

\item  $J^P=3/2^+$ ($P_{03}$, $P_{13}$ wave):
 \begin{eqnarray}
 v=\,i\,f_b\,\frac{1}{\sqrt{24}\,\pi}\,k 
 \end{eqnarray}

\item  $J^P=3/2^-$ ($D_{03}$, $D_{13}$ wave):
 \begin{eqnarray}
 v= f_b \,k^{2}\,\frac{1}{\sqrt{24}\,\pi}\left( 1 +\frac{\omega_{m}}{E_{B}+m_{B}}\right) 
\end{eqnarray}

\end{itemize} 

\section{Exchange potentials}
\label{app:expot}
\begin{figure}
\includegraphics[width=0.6\linewidth]{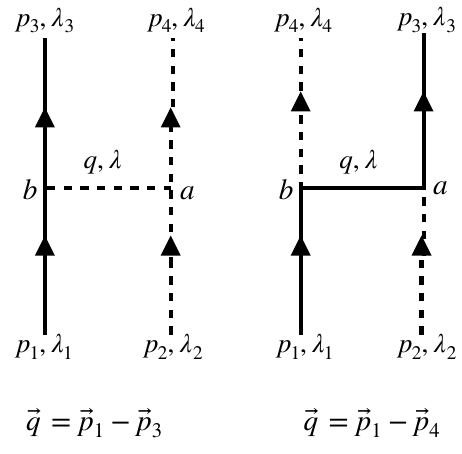}
\caption{$t$- and $u$-channel exchange processes. The labels $a$ and $b$ denote the vertices as used in Tab.~\ref{tab:t_u_ex}.}
\label{fig:tuchan}
\end{figure}

The non-pole part of the scattering amplitude $T^\npo$ (Eq.~(\ref{eq:tnpo})) is build from potentials $V^\npo$, which contain the exchanges of known mesons and baryons in the $t$- and $u$-channel. They are derived from interaction terms of the same effective Lagrangian as in the $\pi N$ JüBo model given in Tab.~12 of Ref.~\cite{Ronchen:2012eg}. Vertices not listed in this table are related to the ones in the table by SU(3) flavor symmetry, explicit formulas are given in Refs.~\cite{Ronchen:2012eg,Wang:2022osj}.
Fig.~\ref{fig:tuchan} specifies kinematical variables (momenta $p$, $q$ and helicities $\lambda$) and particle number labelling in the exchange processes. The on-shell energies for the incoming and outgoing baryons ($\vec p_1$, $\vec p_3$) and mesons ($\vec p_2$, $\vec p_4$) are given by Eq.~(\ref{eq:onshellE}). In Tab.~\ref{tab:t_u_ex}  we list all exchange processes included in the present study.

The non-pole potentials are of the general form
\be
V_{\lambda_1,\lambda_2,\lambda_3,\lambda_4}^{\vec p_1,\vec p_2,\vec p_3,\vec p_4}
=N\,F_a(\vec q)\,F_b(\vec q) \,({\rm IF})\,{\cal V} \ ,
\label{tu}
\ee
where $N$ is  a kinematic normalization factor
\begin{eqnarray}
 N=\frac{1}{(2\pi)^{3}}\frac{1}{2\sqrt{\omega_{2}\omega_{4}}} \ ,
\end{eqnarray}
and $F_a$, $F_b$ are form factors at the vertices $a$, $b$, which are quoted below. They include cut-off parameters $\Lambda$ that are fitted to the experimental data. The form factors depend on the momentum of the exchange particle $\vec q$ and its mass $m_{ex}$ according to
\begin{eqnarray}
 F_{a,b}(q)=\left(\frac{\Lambda_{a,b}^2-m_{ex}^2}{\Lambda_{a,b}^2+\vec{q}^{\,2}}\right)^n \ .
 \label{eq:ff_tu}
\end{eqnarray}
Following Ref.~\cite{Ronchen:2012eg}, we use $n=2$, i.e. a dipole form factor, for $\rho$, $\omega$, $K^*$,  $\Delta$ and $\Sigma^*$ exchange. All other diagrams feature a monopole form factor, i.e. $n=1$. 

In Eq.~(\ref{tu}), $IF$ denote standard isospin factors and are given in Tab.~\ref{tab:t_u_ex} for the individual exchange processes.

Below in Sec.~\ref{sec:explicit_exchanges}  we list the explicit forms of the pseudo-potentials $\cal V$ used in the present study in TOPT formalism. The same functional forms are used in the study of $\pi N$ reactions within the Jülich-Bonn model. Further details on notations and conventions used in the equations in Sec.~\ref{sec:explicit_exchanges} or the definition of spinors can be found in Ref.~\cite{Ronchen:2012eg} or in more detail in the supplementary material of Ref.~\cite{Wang:2022osj}.

In the Jülich-Bonn model, the coupling constants $g_a$ and $g_b$ at the vertices $a$ and $b$ of the various $t$- and $u$-channel exchange diagrams are related to known values of basic couplings by SU(3) flavor symmetry, if possible. Explicit expressions can again be found in the appendix of Ref.~\cite{Ronchen:2012eg} and in the supplementary material of Ref.~\cite{Wang:2022osj}.

The coupling constants involving scalar particles ($f_0$, $a_0$, $K^*_0$) are not fixed by SU(3) symmetry. Instead a parameter $g_S=g_{BBS}\times g_{PPS}$, where $B$ denotes a $J^P=1/2^+$ octet baryon, $P$ a pseudoscalar meson and $S$ a scalar particle, is treated as a free parameter in the fit. In the present study, we use the same value $g_s=0.5379$ for all diagrams with a scalar particle exchange. Note that the contribution of those diagrams in the individual channels is nonetheless of different strength since individual values for the cut offs $\Lambda_{BBS}$, $\Lambda_{PPS}$  in the form factors are obtained from the fit.
In a future study we plan to test modified exchange potentials for scalar particles. E.g. we will test using the same values as in the $\pi N$ JüBo model~\cite{Ronchen:2012eg} or determining individual values $g_a$, $g_b$ from a fit to the $\bar K N$ data. In addition, we plan to test the impact of a $\sigma(500)$ exchange in the $\pi\Lambda$, $\pi\Sigma\to \pi\Lambda$, $\pi\Sigma$ channels.

Tab.~\ref{tab:t_u_ex} also includes the values of the cut-offs $\Lambda_a$, $\Lambda_b$ in the form factors at vertices $a$, $b$. The values were determined in the fit. Note that we use the same value for vertices with the same particles and kinematics, e.g.,  $\Lambda_{\Lambda\Sigma\pi}$  has the same value for the $\Sigma$ exchange in $\pi\Lambda\to\pi\Lambda$ and  $\pi\Lambda\to\pi\Sigma$, but a different value in $\pi\Sigma\to\pi\Sigma$ for the $\Lambda$ exchange process.

\begin{table*}
\caption{
Couplings for the calculation of the $t$-and $u$-channel diagrams used in this study. The first two columns specify the diagram with the exchanged particle ({\it Ex}), cf. Fig.~\ref{fig:tuchan}. The third column specifies the diagram type according to the listing in Sec.~\ref{sec:explicit_exchanges}, the columns 4-6 show which coupling constants to be used in these expressions. The values of these couplings are quoted in the appendix of Ref.~\cite{Ronchen:2012eg} and in the supplementary material of Ref.~\cite{Wang:2022osj}. The final expressions for the $t$- and
$u$-channel diagrams, given by Eq.~(\ref{tu}), contain also the isospin factors (IF), shown here in columns 7 and 8. Columns 9 and 10 show the values for the cutoffs $\Lambda_{a,b}$ in Eq.~\ref{eq:ff_tu} obtained in the fit. Note that also the coupling $g_s$ is a free fit parameter.}
\begin{center} 
\renewcommand{\arraystretch}{1.44}
\setlength{\tabcolsep}{10pt}
\begin{tabular}[t]{lcclllrrcc}
\hline\hline
  Transition 			& Ex 		& Type	& $g_a$			&$g_b$	 		&$f_b$ 			&IF$(0)$ 	& IF$(1)$ & $\Lambda_a$ [MeV] & $\Lambda_b$ [MeV]  \bigstrut[b]\\
\hline
$\bar K N\rightarrow \bar K N$  	& $\rho$		& 4 	& $g_{KK\rho}$  		&$g_{NN\rho}$		& 	$f_{NN\rho}$		&$3 $ 			&$-1 $ & 769 & 987 \bigstrut[t]\\ 
						& $\omega$	&4	& $g_{KK\omega}$  		&$g_{NN\omega}$		& 	$f_{NN\omega}$		&$ 1$ 			&$1 $ & 1593 & 4632  \\ 						
						& $f_0$	&3	& \multicolumn{2}{c}{$g_s=0.5379$}		& 			& $ 1$  & $1 $ & 792 & 1484 \\ 
						& $a_0$	&3	& \multicolumn{2}{c}{$g_s=0.5379$}	& 			&$ 3$ 			&$-1 $  & 1338 & 1807 \\ 
						
$\bar K N\rightarrow \pi \Lambda$  	& $N$		& 1 	& $g_{\Lambda NK}$	&	$g_{NN\pi}$ 	& 		&$0 $ 			&$-\sqrt{2} $ & 3245 & 2361 \bigstrut[t]\\ 	
						& $K^*_0$	&3	&  \multicolumn{2}{c}{$g_s=0.5379$}		& 			&$ 0$ 			&$-\sqrt{2}  $ & 754 & 3998  \\ 
						& $K^*$	&4	& $g_{K \pi  K^*}$  		&$g_{\Lambda N K^*}$		& 	$f_{\Lambda N K^*}$		&$ 0$ &$-\sqrt{2} $ & 3546 & 1071 \\ 	
$\bar K N\rightarrow \pi \Sigma$  	& $N$		& 1 	&   $g_{\Sigma NK}$ &$g_{NN\pi}$		& 		&$\sqrt{6} $ 			&$-2 $ \bigstrut[t] & 2626 & 2361 \\ 
							& $\Delta$		& 2 	&   $g_{\Delta \Sigma K}$	& $g_{\Delta N\pi}$	& 		&$2\sqrt{\frac{2}{3}} $ &$\frac{2}{3} $  & 955 & 3077\\ 														& 						$K^*_0$ & 3&   \multicolumn{2}{c}{$g_s=0.5379$} & &$ \sqrt{6}$ &$ 2 $ &  754& 2175 \\
						& $K^*$	& 4 & $g_{K \pi K^*}$  		&$g_{N\Sigma K^*}$		& 	$f_{N\Sigma K^*}$		&$ \sqrt{6}$ &$ 2 $ &3546 & 3697 \\
$\pi\Lambda\rightarrow \pi \Lambda$  & $\Sigma$		& 1 	& $g_{\Lambda \Sigma\pi}$  		&$g_{\Lambda\Sigma\pi}$		& &$0 $ &$ 1$ & 1708 & 1708   \bigstrut[t]\\ 	
							& $\Sigma^*$		& 2 	& $g_{\Sigma^*\Lambda\pi}$  		&$g_{\Sigma^*\Lambda\pi}$		& &$0 $ &$ 1$ & 1008 & 1008 \\ 	
							& $f_0$	&3	&  \multicolumn{2}{c}{$g_s=0.5379$}		& 			& $ 0$  & $1 $ & 1460 & 1118  \\ 
$\pi\Sigma\rightarrow \pi \Sigma$  & $\Lambda$		& 1 	& $g_{\Lambda\Sigma\pi}$  		&$g_{\Lambda\Sigma\pi}$		& &$1 $ &$ -1$ & 1458 & 1458 \bigstrut[t]\\ 	
						    &	$\Sigma$		& 1 	& $g_{\Sigma\Sigma\pi}$  		&$g_{\Sigma\Sigma\pi}$		& &$-2 $ &$ 1$ & 1051 & 1051 \\ 	
							& $\Sigma^*$		& 2 	& $g_{\Sigma^*\Sigma\pi}$  		&$g_{\Sigma^*\Sigma\pi}$		& &$-2 $ &$ 1$ & 2702 & 2702 \\ 
							& $f_0$	&3	&  \multicolumn{2}{c}{$g_s=0.5379$}		& 			& $ 1$  & $1 $ & 1460 & 1089  \\ 
							& $\rho$		& 4 	& $g_{\pi\pi\rho}$  		&$g_{\Sigma\Sigma\rho }$		& 	$f_{\Sigma\Sigma\rho }$		&$ -2$ &$-1 $ & 2101 & 1215 \\	
$\pi\Lambda\rightarrow \pi \Sigma$  & $\Sigma$		& 1 	& $g_{\Sigma\Sigma\pi}$  		&$g_{\Lambda\Sigma\pi}$		& &$0 $ &$ -\sqrt{2}$ & 1051 & 1708 \bigstrut[t]\\ 	
							& $\Sigma^*$		& 2 	& $g_{\Sigma^*\Sigma\pi}$  		&$g_{\Sigma^*\Lambda\pi}$		& &$0 $ &$ -\sqrt{2}$ & 2702  & 1008 \\ 	
							& $\rho$		& 4 	&   $g_{\pi\pi\rho}$ & $g_{\Lambda\Sigma\rho}$ & $f_{\Lambda\Sigma\rho}$ &$0 $ &$ -\sqrt{2}$ & 2101 & 1846\\ 					
				  \bigstrut[b]\\
\hline
\hline 
\end{tabular}
\label{tab:t_u_ex}
\end{center}
\end{table*}


\subsection{Amplitudes for the exchange diagrams}
\label{sec:explicit_exchanges}

\begin{description}

\item[Type 1] $u$-exchange of an $J^P=1/2^+$ octet baryon

\begin{align}
{\cal V}=&\frac{g_{a}g_{b}}{M_{\pi}^{2}}\, \bar{u}(\vec{p}_{3},\lambda_{3})\gaf
\frac{\slashed{p}_{2}}{2E_{q}} \nonumber
\\
&\times\left(\frac{\slashed{q}+m_{ex}}{z-E_{q}-\omega_{2}-\omega_{4}}
+\frac{\tilde{\slashed{q}}+m_{ex}}{z-E_{q}-E_{1}-E_{3}}\right)\nonumber\\
&\times\gaf \slashed{p}_{4}
u(\vec{p}_{1},\lambda_{1}) 
\end{align}

\item[Type 2] $u$-exchange of a decuplet baryon

\begin{align}
{\cal V}=
&\frac{g_{a}g_{b}}{M_{\pi}^{2}}\bar{u}(\vec{p}_{3},\lambda_{3})\,\frac{p_{2_{\mu}}
P^{\mu\nu}(q_{B^*})
}{2E_{q}} \nonumber
\\
&\times\left(\frac{1}{z-E_{q}-\omega_{2}-\omega_{4}}+\frac{1}{z-E_{q}-E_{1}-E_{3}}
\right) \nonumber
\\
&
\times p_{4_{\nu}}\,u(\vec{p}_{1},\lambda_{1}) 
\end{align}

 \item[Type 3] $t$-exchange of a scalar meson (derivative coupling) 

\begin{align}
{\cal V}=
&\frac{g_a g_b}{2m_{\pi}} (-2 p_{2\mu}p^{\mu}_4)\frac{1}{2\omega_q} \nonumber
\\
&\times\left( \frac{1}{z-\omega_{q}-\omega_{2}-E_3}+\frac{1}{z-\omega_{q}-\omega_{4}-E_{1}} \right) \nonumber
\\
&\times \bar{u}(\vec{p}_{3},\lambda_{3})
u(\vec{p}_{1},\lambda_{1})
\end{align}

\item[Type 4] $t$-exchange of a vector meson 

\begin{align}
{\cal V}=
& - g_{a}\, \bar{u}(\vec{p}_{3},\lambda_{3}) \nonumber
\\
& \times 
\left(\frac{g_{b}\gamma^{\mu}-i\frac{f_{b}}{2m_{N}}\sigma^{\mu\nu}q_{\nu}}{z-\omega_{q}-E_{3}-\omega_{2}} 
+ \frac{g_{b}\gamma^{\mu}-i\frac{f_{b}}{2m_{N}}
\sigma^{\mu\nu}\tilde{q}_{\nu}}{z-\omega_{q}-E_{1}-\omega_{4}} \right) \nonumber
\\
& \times 
\, u(\vec{p}_{1},\lambda_{1})
\frac{(p_{2}+p_{4})_{\mu}}{2\omega_{q}} 
\end{align}



\end{description}